\documentclass[a4paper,11pt,reqno]{amsart}

\usepackage[top=1.85cm,bottom=1.85cm,left=2.95cm,right=2.95cm]{geometry}

\usepackage[T1]{fontenc}
\usepackage{stix2}               \usepackage[mathscr]{euscript}   \usepackage{microtype}           

\usepackage{xspace}       \usepackage{latexcolors}  \usepackage{transparent}  \usepackage{wrapfig}      \usepackage{spbmark}      

\usepackage{enumitem}
\setlist[1,enumerate]{label=\arabic*.}   

\usepackage{tikz}
\usetikzlibrary{
  arrows, automata, backgrounds, calc, decorations.pathreplacing, fit,
  hobby, matrix, patterns, positioning, shapes, trees
}

\usepackage{mathtools}
\newcommand{\beqref}[1]{\textup{\textbf{(\ref{#1})}}}

\makeatletter
\newdimen\widebarthickness \widebarthickness=0.8pt
\newdimen\widebargap       \widebargap=1.2pt
\newcommand{\widebar}[1]{\mathpalette\@widebar{#1}}
\newcommand{\@widebar}[2]{\mathord{\vbox{\hrule \@height\widebarthickness
  \kern\widebargap
  \hbox{$\m@th#1#2$}}}}
\makeatother

\newcommand{\overbar}[1]{\mkern 1.5mu\overline{\mkern-2mu#1\mkern-1.5mu}\mkern 2mu}

\let\mathbbm\mathbb

\makeatletter
\newdimen\ovlw   \newcommand{\ovl}[4]{\mathpalette{\ovl@{#1}{#2}{#3}}{#4}}
\newcommand{\ovl@}[5]{\sbox\z@{$\m@th#4#5$}\ovlw=\wd\z@
  \vbox{\offinterlineskip
    \hbox to \wd\z@{\hss\vrule width #1 height #2 depth \z@\hss}\kern #3\relax
    \box\z@}}
\makeatother
\NewDocumentCommand{\ovlx}{O{\ovlw} O{0.4pt} O{1pt} m}{\ovl{#1}{#2}{#3}{#4}}

\newcommand{\inv}{\ensuremath{^{-1}}}
\newcommand{\wh}[1]{\ensuremath{\widehat{#1}}\xspace}
\DeclareMathOperator{\uclos}{\uparrow}

\newcommand{\Bs}{\ensuremath{\mathscr{B}}\xspace}
\newcommand{\Cs}{\ensuremath{\mathscr{C}}\xspace}
\newcommand{\bCs}{\ensuremath{\text{\usefont{U}{eus}{b}{n}C}}\xspace}

\newcommand{\Ds}{\ensuremath{\mathscr{D}}\xspace}
\newcommand{\bDs}{\ensuremath{\text{\usefont{U}{eus}{b}{n}D}}\xspace}

\newcommand{\Gs}{\ensuremath{\mathscr{G}}\xspace}

\newcommand{\Hb}{\ensuremath{\mathbf{H}}\xspace}

\newcommand{\Kb}{\ensuremath{\mathbf{K}}\xspace}
\newcommand{\Lb}{\ensuremath{\mathbf{L}}\xspace}

\newcommand{\Ub}{\ensuremath{\mathbf{U}}\xspace}
\newcommand{\Vb}{\ensuremath{\mathbf{V}}\xspace}
\newcommand{\Wb}{\ensuremath{\mathbf{W}}\xspace}

\newcommand{\frI}{\ensuremath{\mathbbm{I}}\xspace}

\newcommand{\nat}{\mathbb{N}\xspace}

\newcommand{\veps}{\ensuremath{\varepsilon}\xspace}

\newcommand{\contmorph}{\ensuremath{\mathit{alph}}\xspace}       \newcommand{\cont}[1]{\ensuremath{\mathit{alph}(#1)}\xspace}

\newcommand{\fupp}[2]{\ensuremath{\lceil #1 \rceil_{#2}}\xspace}

\newcommand{\eupp}[1]{\fupp{#1}{\eta}}

\newcommand{\at}{\ensuremath{\textup{AT}}\xspace}
\newcommand{\stzer}{\ensuremath{\textup{ST}}\xspace}
\newcommand{\dotzer}{\ensuremath{\textup{DD}}\xspace}
\newcommand{\fo}{\ensuremath{\textup{FO}}\xspace}
\newcommand{\md}{\ensuremath{\textup{MOD}}\xspace}
\newcommand{\abg}{\ensuremath{\textup{AMT}}\xspace}
\newcommand{\grp}{\ensuremath{\textup{GR}}\xspace}

\newcommand{\Op}[1]{\ensuremath{\mathop{\textup{Op}(#1)}}}
\newcommand{\bool}[1]{\ensuremath{\textup{Bool}(#1)}\xspace}
\newcommand{\pol}[1]{\ensuremath{\textup{Pol}(#1)}\xspace}
\newcommand{\bpol}[1]{\ensuremath{\textup{BPol}(#1)}\xspace}

\newcommand{\Opo}{\ensuremath{\textup{Op}}\xspace}

\newcommand{\polo}{\ensuremath{\textup{Pol}}\xspace}
\newcommand{\bpolo}{\ensuremath{\textup{BPol}}\xspace}

\newcommand{\polp}[2]{\ensuremath{\textup{Pol}_{#1}(#2)}\xspace}
\newcommand{\copolp}[2]{\ensuremath{\textit{co\textup{-}}\!\textup{Pol}_{#1}(#2)}\xspace}
\newcommand{\capolp}[2]{\ensuremath{\polp{#1}{#2} \cap \copolp{#1}{#2}}\xspace}

\newcommand{\bpolp}[2]{\ensuremath{\textup{BPol}_{#1}(#2)}\xspace}

\newcommand{\sic}[1]{\ensuremath{\Sigma_{#1}}\xspace}
\newcommand{\bsc}[1]{\ensuremath{\Bs\Sigma_{#1}}\xspace}

\newcommand{\infsig}[1]{\ensuremath{\frI_{#1}}\xspace}
\newcommand{\infsigc}{\infsig{\Cs}}

\newcommand{\vari}{prevariety\xspace}
\newcommand{\Vari}{Prevariety\xspace}
\newcommand{\varis}{prevarieties\xspace}
\newcommand{\Varis}{Prevarieties\xspace}
\newcommand{\pvari}{positive prevariety\xspace}

\newcommand{\pvaris}{positive prevarieties\xspace}

\newcommand{\wsuit}{well-suited\xspace}

\newcommand{\mods}{\ensuremath{\textsf{Mod}}\xspace}
\newcommand{\amods}{\ensuremath{\textsf{AMod}}\xspace}

\newcommand{\Jrel}{\ensuremath{\mathrel{\mathscr{J}}}\xspace}
\newcommand{\bJrel}{\ensuremath{\mathrel{\text{\usefont{U}{eus}{b}{n}J}}}\xspace}

\newcommand{\Hrel}{\ensuremath{\mathrel{\mathscr{H}}}\xspace}
\newcommand{\Rrel}{\ensuremath{\mathrel{\mathscr{R}}}\xspace}
\newcommand{\Lrel}{\ensuremath{\mathrel{\mathscr{L}}}\xspace}

\newcommand{\Jord}{\ensuremath{\leqslant_{\mathscr{J}}}\xspace}
\newcommand{\Hord}{\ensuremath{\leqslant_{\mathscr{H}}}\xspace}
\newcommand{\Rord}{\ensuremath{\leqslant_{\mathscr{R}}}\xspace}
\newcommand{\Lord}{\ensuremath{\leqslant_{\mathscr{L}}}\xspace}

\newcommand{\Jords}{\ensuremath{<_{\mathscr{J}}}\xspace}
\newcommand{\Hords}{\ensuremath{<_{\mathscr{H}}}\xspace}
\newcommand{\Rords}{\ensuremath{<_{\mathscr{R}}}\xspace}
\newcommand{\Lords}{\ensuremath{<_{\mathscr{L}}}\xspace}

\tikzset{
  every state/.style={draw=dodgerblue!60!coolblack,thick,fill=dodgerblue!5, inner sep=1pt,minimum size=7mm},
  statesub/.style={state,minimum size=7mm,inner sep=1pt},
  lstate/.style={state,minimum size=0.5cm,inner sep=0.5pt},
  pattstate/.style={state,draw=red!50!yellow,line width=2pt,fill=red!50!yellow!20},
  pdotstate/.style={state,minimum size=0.75cm,inner sep=0.5pt,
                    draw=red!50!yellow,line width=2pt,dashed,fill=red!50!yellow!20},
}

\tikzset{
  trans/.style={shorten >= 1pt,thick,->},
  transclose/.style={shorten >= 0.75pt,thick,->,
                     every node/.append style={inner sep=1.75pt}},
}

\makeatletter
\tikzset{
  initial by arrow/.style={after node path={
    {
      [to path={
        [->,double=none,shorten >= 1pt,thick,every initial by arrow]
        ([shift=(\tikz@initial@angle:\tikz@initial@distance)]\tikztostart.\tikz@initial@angle)
        node [shape=coordinate,anchor=\tikz@initial@anchor,draw] {\tikz@initial@text}
        -- (\tikztostart)}]
      edge ()
    }
  }},
  accepting by arrow/.style={after node path={
    {
      [to path={
        [->,double=none,shorten >= 1pt,thick,every accepting by arrow]
        (\tikztostart) --
        ([shift=(\tikz@accepting@angle:\tikz@accepting@distance)]\tikztostart.\tikz@accepting@angle)
        node [shape=coordinate,anchor=\tikz@accepting@anchor,draw] {\tikz@accepting@text}}]
      edge ()
    }
  }},
}
\makeatother

\usepackage[pagebackref,bookmarksnumbered=true,colorlinks=true,
            citecolor=coolblack,linkcolor=coolblack,urlcolor=firebrick]{hyperref}
\hypersetup{hypertexnames=false}
\usepackage{xurl}                   \mathchardef\UrlBreakPenalty=100    \mathchardef\UrlBigBreakPenalty=100 \Urlmuskip=0mu plus 1mu                 
\renewcommand*{\backrefalt}[4]{\ifcase #1 \or {\tiny [#2]}\else {\tiny [#2]}\fi}

\makeatletter
\newcommand\AutoRefs[1]{\@first@ref#1,@}
\def\@throw@dot#1.#2@{#1}
\def\@throw@star#1*#2@{#1}
\def\@set@refname#1{\edef\@tmp{\getrefbykeydefault{#1}{anchor}{}}\xdef\@tmp{\expandafter\@throw@dot\@tmp.@}\xdef\@tmp{\expandafter\@throw@star\@tmp*@}\ltx@IfUndefined{\@tmp autorefnameplural}{\def\@refname{\@nameuse{\@tmp autorefname}s}}{\def\@refname{\@nameuse{\@tmp autorefnameplural}}}}
\def\@first@ref#1,#2{\ifx#2@\autoref{#1}\let\@nextref\@gobble
  \else \@set@refname{#1}\hyperref[#1]{\@refname}~\ref{#1}\let\@nextref\@next@ref
  \fi \@nextref#2}
\def\@next@ref#1,#2{\ifx#2@ and~\ref{#1}\let\@nextref\@gobble
  \else, \ref{#1}\fi \@nextref#2}
\makeatother

\usepackage{nowidow}   

\usepackage[overload,store-sets-label]{keytheorems}

\theoremstyle{plain}
\newtheorem{theorem}{Theorem}[section]
\newtheorem{corollary}[theorem]{Corollary}
\newtheorem{proposition}[theorem]{Proposition}
\newtheorem{lemma}[theorem]{Lemma}
\newtheorem{fact}[theorem]{Fact}
\newtheorem{remark}[theorem]{Remark}
\newtheorem{example}[theorem]{Example}

\def\equationautorefname~#1\null{Equation~(#1)\null}

\AtBeginDocument{}

\newcommand{\icite}[2][]{\textit{\if\relax\detokenize{#1}\relax\cite{#2}\else\cite[#1]{#2}\fi}}
 \usepackage{float}

\pdfinterwordspaceon

\newcommand{\tagBPone}{\texorpdfstring{\textsf{BP}$_{\textsf{1}}$\hspace*{-0.45pt}}{BP1}}
\newcommand{\tagBPonePrime}{\textsf{BP}$\super{\mathsf{'}}\sub[hmove=-1.1\llastwd]{\textsf{1}}$\hspace*{0.6pt}}

\newcommand{\tagBPtwo}{\texorpdfstring{\textsf{BP}$_{\textsf{2}}$}{BP2}}
\newcommand{\refBPtwo}{\texorpdfstring{\hyperref[eq:genswap]{(\tagBPtwo)}}{(BP2)}}

\newcommand{\tagBPthree}{\texorpdfstring{\textsf{BP}$_{\textsf{3}}$}{BP3}}
\newcommand{\refBPthree}{\texorpdfstring{\hyperref[eq:knastgen]{(\tagBPthree)}}{(BP3)}}

\newcommand{\tagBPNG}{\texorpdfstring{\textsf{BP}$_{\hspace*{-2.5pt}\textsf{ng}}$\hspace*{-0.5pt}}{BPng}}
\newcommand{\tagBPNGp}{\texorpdfstring{\textsf{BP'}$_{\hspace*{-5pt}\textsf{ng}}$\hspace*{-0.5pt}}{BPng'}}

\newcommand{\tagBPG}{\texorpdfstring{\textsf{BP}$_{\hspace*{-1.25pt}\textsf{G}}$\hspace*{-0.25pt}}{BPG}}
\newcommand{\tagBPGP}{\texorpdfstring{\textsf{BP}$_{\hspace*{-1.25pt}\mathsf{G^+}}$\hspace*{-0.25pt}}{BPGP}}
\newcommand{\tagLG}{\textsf{LocG}}
\newcommand{\tagBPATone}{\texorpdfstring{\textsf{BP}$\sub[hmove=-0.125\llastwd]{\textsf{AT1}}$\hspace*{0.9\llastwd}}{BPAT1}}
\newcommand{\tagBPATtwo}{\texorpdfstring{\textsf{BP}$\sub[hmove=-0.125\llastwd]{\textsf{AT2}}$\hspace*{0.9\llastwd}}{BPAT2}}

\newcommand{\Jindex}{$\Jrel$-depth\xspace}
\newcommand{\rank}{weight\xspace}
\newcommand{\Rank}{Weight\xspace}

\usepackage[electronic,notion,quotation]{knowledge}
\IfKnowledgePaperModeTF
{\knowledgestyle{notation}{color=black}
  \knowledgestyle{intro notation}{color=black}
  \knowledgestyle{definition}{color=black}
  \knowledgestyle{intro definition}{color=black,emphasize}
}{\knowledgestyle{notation}{color=coolblack!50!black}
  \knowledgestyle{intro notation}{color=coolblack!50!black}
  \knowledgestyle{definition}{color=coolblack!50!black}
  \knowledgestyle{intro definition}{color=coolblack!50!black,emphasize}
}

\knowledge{\Cs-morphism}[\grp-morphism|\Cs-morphisms|\pol\Cs-morphism|\bpol\md-morphism|\bpol\Cs-morphism|\pol\Cs-morphisms|\bpol\Cs-morphisms|\Gs-morphism|\Gs-morphisms]{notion,style=definition,intro style=definition}
\knowledge{\Cs-pair for $\alpha$}[\grp-pair|\bCs-pairs|\at-pairs|\at-pair|\Cs-pair|\Gs-pair|$\Gs^+$-pair|\Cs-pairs|\Gs-pairs|$\Gs^+$-pairs|\pol\Cs-pair|\pol\Cs-pairs]{notion,style=definition, intro style=intro definition}
\knowledge{\Cs-set}[\bCs-sets|\Gs-set|$\Gs^+$-set|\Cs-sets|\Gs-sets|$\Gs^+$-sets]{notion,style=definition, intro style=intro definition}
\knowledge{\Cs-strict}[\Gs-strict|$\Gs^+$-strict]{notion,style=definition, intro style=intro definition}
\knowledge{\Cs-swap}[\at-swaps|\bCs-swaps|\at-swap|\Gs-swap|$\Gs^+$-swap|\Cs-swaps|\Gs-swaps|$\Gs^+$-swaps]{notion,style=definition, intro style=intro definition}
\knowledge{\Jindex}{notion, style=definition, intro style=intro definition}
\knowledge{\eta-swap}[$\eta$-swap|$\eta$-swaps|$\eta$-swap for $\alpha$|$\eta$-swaps for $\alpha$]{notion,style=definition, intro style=intro definition}
\knowledge{\eta-pair}[$\gamma$-pair|$\gamma$-pairs|$\eta$-pair|$\eta$-pairs|$\eta$-pair for $\alpha$|$\eta$-pair for~$\alpha$|$\eta$-pairs for $\alpha$|$\eta_2$-pair|$\eta_2$-pairs]{notion,style=definition, intro style=intro definition}
\knowledge{\eta-set}[$\eta$-set|$\eta$-sets|\eta-set for $\alpha$|\eta-sets for $\alpha$|$\eta$-set for $\alpha$|$\eta$-sets for $\alpha$|$\eta_1$-set|$\eta_1$-sets|]{notion,style=definition, intro style=intro definition}
\knowledge{\pvari}[\pvaris|\Pvari|\Pvaris]{notion, style=definition, intro style=intro definition}
\knowledge{\rank}[\Rank]{notion, style=definition, intro style=intro definition}
\knowledge{\vari}[\varis|\Vari|\Varis]{notion, style=definition, intro style=intro definition}
\knowledge{\wsuit extension}[\wsuit extensions]{notion,style=definition, intro style=intro definition}
\knowledge{locally a group}{notion,style=definition, intro style=intro definition}
\knowledge{near-group}[near-groups|Near-group|Near-groups]{notion,style=definition, intro style=intro definition}
\knowledge{\Gs-kernel}{notion,style=definition, intro style=intro definition}
\knowledge{\at}{notion,style=notation, intro style=intro notation}

\NewCommandCopy\origintro\intro
\RenewDocumentCommand\intro{}{\AP\origintro}

\begin{document}

\title[A generic characterization of Boolean polynomial closure]{A generic characterization of Boolean polynomial closure and application to the dot-depth hierarchy}
\author{Thomas Place}
\address{Univ. Bordeaux, CNRS, Bordeaux INP, LaBRI, UMR 5800, F-33400 Talence, France}
\thanks{\noindent Work supported by the French Agence Nationale de la Recherche, project UnREAL ANR 24-CE48-1142}
\author{Marc Zeitoun}

\begin{abstract}
This paper studies \emph{concatenation hierarchies} of classes of regular languages. Each such hierarchy is determined by a single class, called its basis: level $n$ in the hierarchy is the class of languages obtained from the basis by iterating $n$ times the ``Boolean polynomial closure'' operator, \bpolo. A major long-standing open problem in automata theory is to decide whether a regular language belongs to a given level. For instance, for the historical ``dot-depth'' hierarchy, decidability of membership had been established only for levels \emph{one} and \emph{two}.

Our main contribution is a generic algebraic characterization of the \bpolo operator. This characterization implies that in every concatenation hierarchy, membership at level $n \geq 2$ reduces to the more general \emph{covering} problem at the previous level, $n-1$. Combined with earlier results on covering, this yields decidability of membership for dot-depth \emph{three} and for level \emph{two} of all prominent hierarchies in the literature,
namely the modulo, alphabetic modulo and group hierarchies and their well-suited extensions.
\end{abstract}

\maketitle

\section{Introduction}
\label{sec:intro}
\noindent\textbf{Context.}
This article addresses the ``dot-depth problem'', a fundamental question in automata theory that has been open for more than half a century. It arose from an algorithm by Schützenberger~\cite{schutzsf} that determines whether a regular language is \emph{star-free}. Star-free languages are those obtained by starting from finite languages and repeatedly applying three regularity-preserving operations: union, concatenation, and complement (but not the Kleene star).

\smallskip
Schützenberger's result initiated a line of research aimed at understanding subclasses of regular languages defined by high-level formalisms (such as restricted sets of regular expressions). It also suggested a natural way to measure the complexity of star-free languages, by counting the alternations between operations needed to define it.

\smallskip Cohen and Brzozowski~\cite{BrzoDot} formalized this measure as the \emph{dot-depth} hierarchy. Roughly speaking, the level of a language is the number of alternations between Boolean operations and concatenation needed to define it from basic languages. Brzozowski and Knast~\cite{BroKnaStrict} showed that the dot-depth hierarchy is strict. Interest in this hierarchy was further stimulated by Thomas's logical characterization~\cite{ThomEqu}, which connected it to quantifier alternation: level $n$ in the dot-depth hierarchy coincides with the class $\bsc{n}$ of all languages definable by Boolean combinations of first-order logic formulas whose prenex normal forms have at most $n$ alternating blocks of existential and universal~quantifiers, over an appropriate signature.

\smallskip
The dot-depth hierarchy inspired the more general notion of \mbox{\emph{concatenation hierarchies}}, introduced by Straubing~\cite{StrauConcat} and Pin~\cite{pin-survey83}. These form a family of hierarchies defined by a uniform construction, described in terms of \emph{operators}. An operator \Opo takes as input a class \Cs of regular languages and produces a larger class $\Op{\Cs}$. To build a concatenation hierarchy, two operators are required. The first is the \emph{polynomial closure} \pol\Cs of a class~\Cs, which consists of all finite unions of marked concatenation products:
\[
  L_0a_1L_1\cdots a_nL_n,
\]
where each $L_i$ belongs to \Cs and each $a_i$ is a letter. The second is the \emph{Boolean closure} \bool{\Cs}, the closure of \Cs under all Boolean operations. The \emph{Boolean polynomial closure}, denoted \bpolo, is the composition of these operators: $\bpol\Cs=\bool{\pol\Cs}$. Every concatenation hierarchy is built in the same way. It starts from a \emph{basis}, its level zero. Then, level $n+1$ is obtained from level $n$ by applying the \bpolo operator. Thus, the hierarchy is entirely determined by its basis. The basis is a Boolean algebra closed under quotients $L\mapsto w^{-1}L$ and $L\mapsto Lw^{-1}$ for any word $w$, and these closure properties are inherited at all levels. There are two kinds of standard bases.

\smallskip The first kind consists of bases containing only \emph{group languages}, those recognized by complete deterministic automata in which every letter induces a permutation on the states~\cite{permauto}. Such bases are motivated by Schützenberger's theorem. It implies that star-free languages are those whose minimal automaton is counter-free~\cite{mnpfosf}: no word induces a nontrivial permutation on any subset of the states. Since the \bpolo operator preserves star-freeness, going beyond star-free languages requires a basis containing languages whose minimal automata are not counter-free. Group languages, recognized by permutation automata, are the most natural candidates.

\smallskip

However, not all languages in the basis of the dot-depth hierarchy are group languages. This basis consists of four languages: the empty set $\emptyset$, the singleton $\{\varepsilon\}$ containing the empty word (which is not a group language), and their complements.\footnote{Although this is not the original definition of~\cite{BrzoDot}, it yields the same hierarchy from level one onwards.} This motivates a second kind of basis, of the form $\Gs^+$, where \Gs is a class of group languages. Here, $\Gs^+$, called the \emph{"\wsuit extension" of\/ \Gs}, consists of all languages of the form $L \setminus \{\varepsilon\}$ and $L \cup \{\varepsilon\}$, where $L \in \Gs$. If~\Gs is a Boolean algebra, $\Gs^+$ is the Boolean algebra generated by $\Gs\cup\{\{\varepsilon\}\}$. The basis of the dot-depth hierarchy is $\dotzer=\stzer^+=\{\emptyset,\{\varepsilon\},A^+,A^*\}$, where $\stzer=\{\emptyset,A^*\}$ (here, $A$ is the underlying alphabet). Note that \stzer is indeed a basis of group languages. The notation \stzer comes from the fact that the hierarchy with basis \stzer is known as the \emph{Straubing--Thérien hierarchy}~\cite{StrauConcat,TheConcat}.

\smallskip
There are three other standard bases of group languages, each giving rise to two hierarchies (one with basis \Gs, one with basis $\Gs^+$), for six more hierarchies in total. First, the basis of the \emph{modulo hierarchy}~\cite{ChaubardPS06} is the class \md of ``modulo languages'', those for which membership of a word is determined by its \emph{length} modulo some integer. Second, the basis of the \emph{alphabetic modulo hierarchy} is the class \abg of ``alphabetic modulo testable'' languages, for which membership of a word is determined by the number of occurrences of \emph{each letter} modulo some integer. Finally, the basis \grp of the \emph{group hierarchy}~\cite{MargolisP85} consists of \emph{all} group~languages.

\smallskip The logical characterization through quantifier alternation hierarchies is general: each concatenation hierarchy corresponds to a quantifier alternation hierarchy in first-order logic over a signature determined by its basis~\cite{PZ:generic18}. The Straubing--Thérien hierarchy~\cite{PPOrder} corresponds to the signature consisting of the strict linear order on positions and the unary alphabet predicates. To capture the dot-depth hierarchy, one must add the successor predicate to this signature~\cite{ThomEqu}. More generally, the hierarchy with basis $\Gs^+$ corresponds to the quantifier alternation hierarchy with the signature corresponding to~\Gs, augmented with the successor. The modulo and alphabetic modulo hierarchies correspond to natural signatures. For the modulo hierarchy, the signature consists of the linear order, the alphabet predicates, and the modular predicates, which test positions modulo an integer. For the alphabetic modulo hierarchy, the signature consists of the linear order, the alphabet predicates, and the alphabetic modular predicates, which test the number of occurrences of a letter before a position. By contrast, the signature for the class \grp has no equally simple logical interpretation.

\smallskip
In summary, the levels of concatenation hierarchies admit a dual characterization: through operators and through logic. This highlights that the minimum level containing a language is a robust parameter. Intuitively, it measures the complexity required to express a language. This intuition is also reflected in the computational complexity of first-order logic over finite words: the standard nonelementary lower bound for its satisfiability~\cite{stockphd,reinhardt01} arises from quantifier alternation. This has motivated researchers to tackle the membership problem, in the spirit of Schützenberger's theorem, for individual levels of concatenation hierarchies: given an input language, can we decide whether it belongs to a given level? If so, the level is said to have \emph{decidable} membership (one also says that the level itself is decidable).

\medskip\noindent\textbf{State of the art.} Since its introduction, the membership problem has attracted considerable attention (see~\cite{jep-dd45} for a survey). However, due to its inherent complexity, progress has been gradual. Initially, this problem was studied for \emph{specific levels} in the dot-depth and Straubing--Thérien hierarchies. Simon~\cite{simonphd,simonthm} proposed an algorithm for level~one in the Straubing--Thérien hierarchy. This influential result has since been proved in many different ways~\cite{pinvarbook,stbc1proof,almeidabc1proof,higginsbc1proof,klimabc1proof}. Knast~\cite{knast83} also studied level~one, but for the dot-depth hierarchy (see also~\cite{Therien88,MR1647225,KufleitnerL12} for alternative proofs). Straubing then established a key reduction~\cite{StrauVD} showing that level $n$ is decidable in the Straubing--Thérien hierarchy if and only if the corresponding level is decidable in the dot-depth hierarchy.\footnote{Straubing \cite{StrauVD} presents the hard reduction, see~\cite[Corollary 5.7]{PinWeilVD} for a short argument for the other~one.} In a different direction, level~one was shown to be decidable in the group hierarchy. This breakthrough was obtained in a purely algebraic setting~\cite{hmpr,krpgbg}, relying on a difficult result of Ash~\cite{Ash91} (see also \cite{pin:hal-00112613}, or \cite{jeppgbg} for a survey). Several results have also been obtained for the lower levels of the modulo hierarchy~\cite{ChaubardPS06,KufleitnerW15}.

\smallskip Despite these advances, the decidability of dot-depth \emph{two} remained open for decades. Partial results, conjectures, and overapproximations were proposed~\cite{StrauDD2Conf,StrauDD2,phdpw,Weil_1989,conjdd2-blanchet1,Straubing_1992,Cowan_1993,Weil_1993,conjdd2-blanchet2,pwdelta2,Pin_2001,AK2009,AK2010} until decidability was finally established~\cite{pzqalt,pzjacm19}. The algorithms of~\cite{pzqalt} and~\cite{pzjacm19} differ slightly, but both rely on an algorithm for the more general \emph{separation} problem for a suitable subclass of dot-depth two.

\smallskip
Separation for a class~\Cs is the problem that takes as input two regular languages and asks whether there exists a language in~\Cs containing the first language while being disjoint from the second. Since a language belongs to~\Cs if and only if it is \Cs-separable from its complement, membership for \Cs reduces to separation for \Cs. Intuitively, solving \Cs-separation for a class \Cs provides information that can be exploited to study classes built on top of~\Cs, typically through operators. A striking illustration of this principle is the \emph{generic} reduction~\cite{PZ:generic18} from \pol\Cs-\emph{membership} to \Cs-\emph{separation} when \Cs satisfies mild closure properties. This reduction is based on a uniform characterization of \pol\Cs using the \emph{syntactic ordered monoid} of the input language, a canonical algebraic recognizer computable from the input. The class \Cs induces a binary relation on this monoid, whose computation reduces to solving \Cs-separation instances. The characterization states that the input language belongs to \pol\Cs if and only if every pair in this relation satisfies a generic equation depending only on the \polo operator, and not on \Cs~(see \autoref{thm:polcar}). The objective of this paper is to obtain such a generic description for the \bpolo~operator.

\medskip\noindent\textbf{Contributions.} We investigate the \bpolo\ \emph{operator} itself, rather than focusing on \bpol\Cs for a specific class~\Cs. This perspective is desirable because it yields uniform results and makes it possible to identify the hypotheses on the input class \Cs that are sufficient for deciding \bpol\Cs-membership, thereby abstracting away from irrelevant particularities of~\Cs. This point of view is not new (see, for instance,~\cite{Pin_2001}). Our aim is to obtain a transfer result from \Cs-separation to \bpol\Cs-membership, similar to the one already known for the \polo operator. However, unlike \polo, the \bpolo operator is considerably harder to study. The reason is that classes that are closed under \emph{language concatenation} (such as \pol\Cs) are easier to tackle than those that are not (such as \bpol\Cs in general). \mbox{We present two main contributions.}

\smallskip
\noindent{\slshape First main contribution.} Our main contribution is a \emph{generic} algebraic characterization of the \bpolo~operator\ (for input classes satisfying mild closure properties). Its presentation is similar to the aforementioned characterization of the \polo operator. It consists of two equations on the syntactic monoid of the input language, which hold if and only if the language belongs to \bpol\Cs. Each equation is parameterized by a relation defined by the class~\Cs. The first of these relations is the one already used in the characterization of \pol\Cs: its computation reduces to \Cs-separation. Unfortunately, the second relation relies on a new \emph{ad hoc} problem for~\Cs, whose decidability is unclear in general. Consequently, our characterization does not immediately yield a generic procedure for deciding \bpol\Cs-membership. Still, it has \mbox{two important \mbox{corollaries.}}

\smallskip
First, when \Gs is a class consisting only of \emph{group languages} (satisfying mild hypotheses), we obtain two generic characterizations of the classes \bpol{\Gs} and \bpol{\Gs^+}, which are simpler than the general one. Each involves a single equation whose verification reduces to \emph{\Gs-separation}. It follows that if \Gs has decidable separation, then level~\emph{one} in the hierarchies with bases \Gs and~$\Gs^+$ has decidable \emph{membership}. This is particularly interesting because the bases considered in the literature are of this form and enjoy decidable separation~(\stzer, \md~\cite{pzgr}, \abg~\cite{abelianp} and \grp~\cite{Ash91}). This transfer result was already known, and a stronger result was established in~\cite{pzconcagroup,PlaceZ22}: under the same hypothesis, level~one has decidable \emph{separation}  (and, more generally, decidable \emph{covering}). The generic characterizations of \bpol{\Gs} and \bpol{\Gs^+} were also presented in~\cite{pzcsr22}. In this paper, we reprove them  as simple consequences of the main~result.

\smallskip The second corollary of the characterization of \bpolo is a new effective equational description of level~\emph{two} in the Straubing--Thérien hierarchy. Such a description was already known~\cite{pzjacm19}, but the new one is much simpler. Its equations are closely related to those defining an upper bound proposed by Almeida and Klíma~\cite{AK2010}, which we discuss in \autoref{rem:ak}. Combined with Straubing's transfer theorem~\cite{StrauVD}, it yields a new proof that dot-depth~\emph{two} is decidable.

\smallskip
\noindent{\slshape Second main contribution.}
We give a specialized characterization of~\bpol\Cs when $\Cs=\bpol{\Ds}$, for some other class~\Ds. Equivalently, \Cs is level $n\geq1$ of a concatenation hierarchy. In this setting, we are able to reformulate the second equation in our generic characterization. The resulting equation is parameterized by a relation, whose computation reduces to the \Cs-\emph{covering} problem, a generalization of separation to an arbitrary finite number of input languages. As a consequence, \bpol{\bpol{\Ds}}-\emph{membership} reduces to \bpol{\Ds}-\emph{covering}. Since the latter problem has already been shown to be decidable for several important classes, this yields new decidability results for higher levels of prominent concatenation hierarchies.

\smallskip\noindent\textbf{Applications.} When \Gs contains only \emph{group languages} and has decidable \emph{separation}, it is known~\cite{pzconcagroup,PlaceZ22} that level~\emph{one} in the hierarchies with bases \Gs and $\Gs^+$ has decidable \emph{covering}. Combined with the second contribution above, this implies that level~\emph{two} in such hierarchies has decidable \emph{membership}. As mentioned above, most bases considered in the literature are of this form. The basis \stzer of the \emph{Straubing--Thérien} hierarchy clearly has decidable separation. This is also the case for the bases of the \emph{modulo hierarchy}~\cite{pzgr}, the \emph{alphabetic modulo hierarchy}~\cite{abelianp} and the \emph{group hierarchy}~\cite{Ash91}. Thus, level~\emph{two} has decidable membership in the hierarchies with bases \stzer, \md, \abg and \grp, as well as in those with the corresponding "\wsuit extensions" (namely $\stzer^+$, $\md^+$, $\abg^+$, and $\grp^+$). This was already known for the hierarchies with bases \stzer and $\stzer^+$, but is new for the others.

Our last applications concern the Straubing--Thérien and the dot-depth hierarchies. It was shown in~\cite[Corollaries~3.11, 3.12]{pzbpolcj} that level~\emph{two} has decidable \emph{covering} in these hierarchies. Combining this result with our specialized characterization of \bpolo (our second contribution), we obtain decidable membership for level \emph{three} in both of these~hierarchies.

\smallskip\noindent\textbf{Organization.} \autoref{sec:prelims} gives background and sets up the notation. Concatenation hierarchies are presented in \autoref{sec:hiera}. \autoref{sec:pairs} defines relations on monoids associated with a class of languages, which we use heavily. In \autoref{sec:overview}, we present the main result that characterizes \bpolo, and connect it to the other contributions (see~\autoref{fig:results} for an overview of these connections). In \autoref{sec:mainthm}, we establish the necessity of the conditions in our main result. In \autoref{sec:outline}, we give some intuition for the harder direction: the fact that these conditions are \emph{sufficient}. In \autoref{sec:polcov}, we present a key construction, which shows how to cover a given language by ``fine enough'' languages belonging to the polynomial closure of a given class. \autoref{sec:bpolgen} contains the proof of the difficult direction itself. The remaining sections, devoted to corollaries of the main result, are mutually independent. In \autoref{sec:bpolg}, we present the simpler characterizations of the classes \bpol{\Gs} and \bpol{\Gs^+} when \Gs consists only of group languages. In \autoref{sec:st2}, we derive the specialized characterization of level~two in the Straubing--Thérien hierarchy. Finally, \autoref{sec:uptwo} is devoted to the characterization of the classes \bpol\Cs when \Cs is itself of the form \bpol{\Ds}.

\smallskip\noindent\textbf{Related papers.} This paper combines results of~\cite{pzdot3} and~\cite{pzcsr22}. Compared to these conference papers, it contains full, reworked proofs (like the ``sufficiency'' direction of the main result) and a generalization to "near-group" languages. We also added intuition and~examples.

\section{Preliminaries}
\label{sec:prelims}
\subsection{Words, classes and regular languages}

We fix a nonempty finite alphabet $A$ for the whole paper. As usual, $A^*$ denotes the set of all words over $A$, including the empty word~\veps. We let $A^{+}=A^{*}\setminus\{\veps\}$. For $u,v \in A^*$, we let $uv$ be the word obtained by concatenating $u$ and~$v$. For every word $u \in A^*$, we write $|u| \in \nat$ for the length of $u$, that is, the number of letters in $u$.

A \emph{language} is a subset of $A^*$. Abusing notation, we write $u$ for the singleton $\{u\}$. We lift concatenation to languages: given $K,L\subseteq A^*$, we let $KL=\{uv \mid u \in K \text{\;and\;} v \in L\}$. Additionally, we consider \emph{marked concatenation}. Given $K,L \subseteq A^*$, a marked concatenation of $K$ with $L$ is a language of the form $KaL$ for some letter $a \in A$.

A \emph{class of languages} \Cs is a set of languages. We say that \Cs is a \emph{lattice} when it is closed under union and intersection, $\emptyset \in \Cs$ and $A^* \in \Cs$. A \emph{Boolean algebra} is a lattice closed under complement. Finally, if for all $L \in \Cs$ and $w \in A^*$, the languages $w\inv L =  \{u \in A^* \mid wu \in L\}$ and $Lw\inv =  \{u \in A^* \mid uw \in L\}$ both belong to~\Cs, we say that \Cs is closed under  \emph{quotients}.

A \intro{\pvari} (resp.\ \intro{\vari}) is a lattice (resp.\ Boolean algebra) closed under quotients and containing only \emph{regular languages}. Regular languages can be defined equivalently by finite automata or finite monoids. We use the latter definition.

\smallskip
\noindent {\bf Monoids.} A \emph{semigroup} is a set $S$ endowed with an associative multiplication $(s,t)\mapsto st$. A \emph{monoid} is a semigroup $M$ with an identity, \emph{i.e.}, an element $1_M$ such that ${1_M} s=s {1_M}=s$ for all~$s \in M$. A \emph{group} is a monoid $G$ in which each element $g$ of $G$ has an inverse $g\inv\in G$, that is, an element satisfying $gg\inv =g\inv g = 1_G$.

An \emph{idempotent} of a semigroup $S$ is an element $e \in S$ such that $ee = e$. For every subset $S' \subseteq S$, we write $E(S')$ for the set consisting of all idempotents in $S'$. It is folklore (see~\cite{pinvarbook}) that for every \emph{finite} semigroup~$S$, there exists an integer $\omega(S)\geq 1$, denoted by $\omega$ when $S$ is understood, such that for every $s \in S$, the element $s^\omega$ is an idempotent.

An \emph{ordered monoid} is a pair $(M,\leq)$ where $M$ is a monoid and $\leq$ is a partial order on $M$, compatible with multiplication: for all $s,s',t,t' \in M$, if $s \leq t$ and $s' \leq t'$, then $ss'\leq tt'$. A subset $F \subseteq M$ is an \emph{upper set} (for~$\leq$) if it is upward closed for $\leq$: for all $s,t\in M$, if $s \in F$ and $s \leq t$, then $t \in F$.   By convention, we view every \emph{unordered} monoid $M$ as the ordered one $(M,=)$, whose ordering is \emph{equality}. In this case, \emph{all} subsets of $M$ are upper sets. Thus, a definition for ordered monoids also makes sense for unordered ones.

Finally, we use Green's relations~\cite{green} defined on monoids. We briefly recall them. Given a monoid $M$ and $s,t \in M$, we write:
\[
  \begin{array}{ll@{\ }l}
    s \Jord t & \text{when} & \text{there exist $x,y\in M$ such that $s=xty$}, \\
    s \Lord t & \text{when} & \text{there exists $x \in M$ such that $s = xt$}, \\
    s \Rord t & \text{when} & \text{there exists $y \in M$ such that $s = ty$}, \\
    s \Hord t & \text{when} & \text{$s \Lord t$ and $s \Rord t$}.
  \end{array}
\]
These relations are preorders (\emph{i.e.}, reflexive and transitive). We write
\Jords, \Lords, \Rords and \Hords for their strict variants (\emph{e.g.},
$s \Jords t$ when $s \Jord t$ but $t \not\Jord s$). We write \Jrel, \Lrel, \Rrel
and \Hrel for the associated equivalences (\emph{e.g.}, $s \Jrel t$ when
$s \Jord t$ and $t \Jord s$). The following lemmas are standard (see,
\emph{e.g.}, \cite[Proposition~1.4 and Corollary~1.7]{pinvarbook} and \cite{pingoodref}).

\begin{lemma}\label{lem:jlr}
  Let $M$ be a finite monoid and $s,t \in M$ such that $t \Jord s$. If $s \Rord t$, then $s \Rrel t$ and if $s \Lord t$, then $s \Lrel t$.
\end{lemma}

\begin{lemma}\label{lem:htogroup}
  Let $M$ be a finite monoid, $e \in E(M)$ and $s \in M$. If $e \Hrel s$, then $s^\omega = e$.
\end{lemma}

The relation \Jord induces a partial order on the \Jrel-classes. From the equalities $s=s1_M=1_Ms$, we obtain $s\Hord1_M$ for all $s\in M$, so that the \Jrel-class of $1_M$ is $\Jord$-maximal. Moreover, the relation $s\Hord1_M$ and \autoref{lem:jlr} imply that the \Jrel-class of $1_M$ is an \Hrel-class. \autoref{lem:htogroup} then implies that $s^\omega=1_M$ if $s\Jrel1_M$. Finally, we use the following notation for $X\subseteq M$: we write $X\Jords t$ (resp.\ $X\Jord t$) if $s\Jords t$ (resp.\ $s\Jord t$) for all $s\in X$. We define $t\Jords X$ and $t\Jord X$ analogously.

\smallskip\noindent
{\bf Regular languages.} Note that $A^*$ is a monoid: its multiplication is the concatenation and its identity is the empty word \veps. We consider morphisms $\alpha: A^* \to (M,\leq)$ where $(M,\leq)$ is an arbitrary ordered monoid. That is, $\alpha:A^*\to M$ is a map such that $\alpha(\varepsilon)=1_M$ and $\alpha(uv)=\alpha(u)\alpha(v)$ for all $u,v\in A^*$. We say that $L \subseteq A^*$ is \emph{recognized} by the morphism $\alpha$ when there exists an \emph{upper set} $F \subseteq M$ for $\leq$ such that $L= \alpha\inv(F)$.

\begin{remark} \label{rem:convequ}
  Recall that we view any unordered monoid $M$ as the ordered one $(M,=)$. Thus, a language $L \subseteq A^*$ is recognized by a morphism $\alpha: A^* \to M$ if there exists an \emph{arbitrary} set $F \subseteq M$ such that $L = \alpha\inv(F)$ (since all subsets are upper sets for ``$=$'').
\end{remark}

We say that a language is \emph{regular} if it is recognized by a morphism into a \emph{finite} monoid.

\begin{remark} \label{rem:finmono}
  The only infinite monoids  we consider are of the form~$X^*$ or $2^{X^*}$, with $X$ a finite alphabet. We shall implicitly assume that every other monoid $M,N,\dots$ is finite.
\end{remark}

\begin{remark}
  In this paper, we provide several examples of surjective morphisms. We represent them using Cayley graphs. Consider a surjective morphism $\alpha: A^* \to M$. The (right) \emph{Cayley graph} of $\alpha$ is a directed graph with $A$-labeled edges. It is defined as follows:
  \begin{itemize}[leftmargin=*]
    \item Its set of nodes is $M$. We label each node $s \in M$ with an arbitrary preimage of~$s$ in $A^*$ under~$\alpha$.
    \item Given $s,t \in M$ and $a \in A$, there is an edge $s \xrightarrow{a} t$ if~$s\alpha(a) = t$. This fully determines the multiplication of $M$ since $\alpha(A)$  generates~$M$.
  \end{itemize}
\end{remark}

\begin{example}\label{exa:cayley}
    Let $A = \{a,b\}$ and let $M = \{1,a,b,ba\}$, whose multiplication table is as follows (one can check that the multiplication is associative):
  \[
    \begin{array}{lll}
      a\cdot a & = & a \\
      a \cdot b & = & a \\
      a \cdot ba & = & a \\
    \end{array}\qquad
    \begin{array}{lll}
      b\cdot a & = & ba \\
      b \cdot b & = & b \\
      b \cdot ba & = & ba \\
    \end{array}\qquad
    \begin{array}{lll}
      ba\cdot a & = & ba \\
      ba \cdot b & = & ba \\
      ba \cdot ba & = & ba \\
    \end{array}
  \]
  The morphism $\alpha: A^* \to M$ given by $\alpha(a)=a$, $\alpha(b)=b$ is encoded by the Cayley~graph:
  
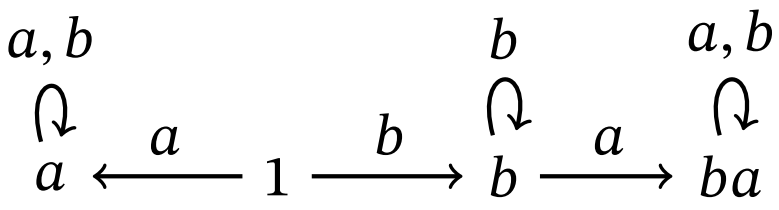
\begin{center}
    \begin{tikzpicture}

      \node[] (n0) at (0,0) {$1$};
      \node[] (n1) at (-1.5,0) {$a$};
      \node[] (n2) at (1.5,0) {$b$};
      \node[] (n3) at (3,0) {$ba$};
      \draw[trans] (n3) to [loop above] node[above] {$a,b$} (n3);
      \draw[trans] (n2) to [out=0,in=180] node[above] {$a$} (n3);
      \draw[trans] (n2) to [loop above] node[above] {$b$} (n2);
      \draw[trans] (n1) to [loop above] node[above] {$a,b$} (n1);
      \draw[trans] (n0) to [out=0,in=180] node[above] {$b$} (n2);
      \draw[trans] (n0) to [out=180,in=0] node[above] {$a$} (n1);

    \end{tikzpicture}
  \end{center}
\end{example}
\subsection{Membership, separation and covering}

We now define three decision problems. Each of them depends on an arbitrary fixed class~\Cs and takes regular languages as input. We use them as mathematical tools for investigating~\Cs.

\medskip
\noindent
\textbf{Membership.} For every class \Cs, the \emph{\Cs-membership problem} takes as input a regular language $L$ and asks whether $L$ belongs to \Cs.

\medskip
\noindent
\textbf{Separation.} Consider two languages $L_0 \subseteq A^*$ and $L_1 \subseteq A^*$. We say that a third language $K \subseteq A^*$ \emph{separates $L_0$ from $L_1$} if $L_0 \subseteq K$ and $L_1 \cap K = \emptyset$. For every class \Cs, we say that $L_0$  is \emph{\Cs-separable} from $L_1$ when there exists $K \in \Cs$ that separates $L_0$ from $L_1$.

For every class \Cs, the \emph{\Cs-separation problem} takes as input two regular languages $L_0$ and $L_1$ and asks whether $L_0$  is \Cs-separable from $L_1$.

\begin{remark} \label{rem:sepgenmemb}
  Separation generalizes membership. Indeed, for every regular language $L$, we have $L \in \Cs$ if and only if
  $L$ is \Cs-separable from $A^* \setminus L$ (which is also regular).
\end{remark}

\noindent
\textbf{Covering.} Consider a language $L \subseteq A^*$. A \emph{cover} of $L$ is a \emph{finite} set of languages \Kb such that $L \subseteq \bigcup_{K \in \Kb} K$. A cover \Kb of $L$ is \emph{tight} if it additionally satisfies $K \subseteq L$ for every $K \in \Kb$ (so that we have $L = \bigcup_{K \in \Kb} K$ if \Kb is a tight cover of~$L$). Finally, if \Cs is a class, a \Cs-cover (resp. tight \Cs-cover) of $L$ is a cover (resp. tight cover)~\Kb of $L$ such that $K \in \Cs$ for all $K \in \Kb$.

Consider a single language $L_0$ and a finite set of languages $\Lb_1$. Given a class \Cs, we say that the pair $(L_0,\Lb_1)$ is \emph{\Cs-coverable} when there exists a \Cs-cover \Kb of $L_0$ such that for every $K \in \Kb$, there exists $L_1 \in \Lb_1$ such that $K \cap L_1 = \emptyset$.

For every class \Cs, the \emph{\Cs-covering problem} takes as input a regular language $L_0$ and a finite set of regular languages $\Lb_1$ and asks whether the pair $(L_0,\Lb_1)$  is \Cs-coverable.

\begin{remark}\label{rem:covgensep}
  When \Cs is closed under union, covering generalizes separation. Indeed,~$L_0$ is \Cs-separable from $L_1$ if and only if $(L_0,\{L_1\})$ is \Cs-coverable.
\end{remark}

The definition of \Cs-covering can be simplified when~\Cs is a \emph{Boolean algebra}. Given a finite set of languages~\Lb, we say that \Lb is \emph{\Cs-coverable} to mean that $(A^*,\Lb)$ is \Cs-coverable. The following simple lemma is proved in~\cite[Proposition~3.7]{pzcovering2}.

\begin{lemma}\label{lem:covbopl}
  Let \Cs be a Boolean algebra, $L_0 \subseteq A^*$ be a language and $\Lb_1$ be a finite set of languages. Then, $(L_0,\Lb_1)$ is \Cs-coverable if and only if $\{L_0\} \cup \Lb_1$ is \Cs-coverable.
\end{lemma}

\subsection{\texorpdfstring{\bCs-morphisms}{C-morphisms}}

We now introduce a simple, but central, mathematical tool. Consider a "\pvari" \Cs. We say that a morphism $\eta: A^*\to (N,\leq)$ into a finite ordered monoid is a \intro{\Cs-morphism} if it is \emph{surjective} and all languages recognized by $\eta$ belong to \Cs (that is, $\eta\inv(F) \in \Cs$ for every subset $F \subseteq N$ that is an upper set for $\leq$).

When \Cs is a "\vari" (\emph{i.e.}, \Cs is also closed under complement), it suffices to consider morphisms into  \emph{unordered} monoids (by convention, we view them as ordered by equality). Indeed, we have the following basic lemma (see~\cite[Lemma~2.10]{pzupol2} for a proof).

\begin{lemma} \label{lem:cmorphbool}
  Let \Cs be a "\vari" and let $\eta: A^* \to (N,\leq)$ be a morphism. The following two conditions are equivalent:
  \begin{enumerate}[nosep]
    \item $\eta: A^* \to (N,\leq)$ is a "\Cs-morphism".
    \item $\eta: A^* \to (N,=)$ is a "\Cs-morphism".
  \end{enumerate}
\end{lemma}

\begin{remark} \label{rem:cmbool}
  Another formulation of \autoref{lem:cmorphbool} is that when \Cs is a "\vari", whether a morphism $\eta: A^* \to (N,\leq)$ is a \kl{\Cs-morphism} does not depend on the ordering $\leq$. Thus, we shall implicitly use \autoref{lem:cmorphbool} and drop the ordering when dealing with "\varis".
\end{remark}

We use "\Cs-morphism"s as mathematical tools. In particular, we need the following simple yet fundamental result (see~\cite[Proposition~2.13]{pzupol2} for a proof).

\begin{proposition}\label{prop:genocm}
  Let \Cs be a "\pvari" and let $L_1,\dots,L_k \in \Cs$. There exists a "\Cs-morphism" $\eta: A^* \to (N,\leq)$ recognizing $L_1,\dots,L_k$.
\end{proposition}

We also use "\Cs-morphism"s to tackle membership. It is well-known that every regular language is~recognized by a canonical morphism called its \emph{syntactic morphism}. We briefly recall its definition. Given a language $L$, we associate with it a preorder~$\preceq_L$: the \emph{syntactic precongruence of~$L$}. Given $u,v \in A^*$, we write:
\[
  \text{$u \preceq_L v$ when $xuy \in L \Rightarrow xvy \in L$ for all $x,y \in A^*$}.
\]
It is straightforward to check that ``$\preceq_L$'' is indeed a precongruence: it is reflexive and transitive, and for all $u,u',v,v' \in A^*$, if $u \preceq_L v$ and $u' \preceq_L v'$, then $uu' \preceq_L vv'$. We denote by $\equiv_L$ the associated equivalence ($u \equiv_L v$ if $u \preceq_L v$ and $v \preceq_L u$). The equivalence~$\equiv_L$ is called the \emph{syntactic congruence of~$L$}. The set of equivalence classes $M_L = {A^*}/{\equiv_L}$ is a monoid and $\preceq_L$ defines an ordering $\leq_L$ on $M_L$. This makes $(M_L,\leq_L)$ an ordered monoid, called the \emph{syntactic ordered monoid of $L$}. The map $\alpha_L : A^* \to (M_L,\leq_L)$  sending each word to its equivalence class is a morphism recognizing~$L$, called the \emph{syntactic morphism of~$L$}. Another characterization of the regular languages is that $L$ is regular if and only if $M_L$ is finite: this is Myhill's theorem~\cite{myhill:1957:a} (see also~\cite{rabinscott}.) In this case, one can compute the syntactic morphism $\alpha_L: A^* \to (M_L,\leq_L)$ from any representation of $L$. We have the following standard proposition (see for instance \cite[Proposition~2.12]{pzupol2} for a proof).

\begin{proposition}\label{prop:synmemb}
  Let \Cs be a "\pvari". A regular language belongs to \Cs if and only if its syntactic morphism $\alpha_L: A^*  \to (M_L,\leq_L)$ is a "\Cs-morphism".
\end{proposition}

In view of \autoref{prop:synmemb}, \Cs-membership reduces to deciding whether an input morphism $\alpha: A^* \to (M,\leq)$ is a "\Cs-morphism". This is the approach we take in this paper.

\section{Concatenation hierarchies}
\label{sec:hiera}
Concatenation hierarchies are hierarchies of classes of regular languages. Their uniform construction involves two operators, which we first present.

\subsection{Polynomial closure and Boolean closure}

The \emph{polynomial closure of a class \Cs} is the class \pol\Cs consisting of all \emph{finite unions} of \emph{marked products} $L_0a_1L_1 \cdots a_nL_n$ where $n \in \nat$, $a_1,\dots,a_n \in A$ and $L_0,\dots,L_n \in \Cs$. Note that $n=0$ is allowed, yielding the inclusion $\Cs\subseteq\pol\Cs$. It is not clear from the definition whether the class \pol\Cs has closure properties, even when \Cs does. Arfi~\cite{arfi87,arfi91} showed that if~\Cs is a "\vari", then \pol\Cs is a "\pvari". This result was later strengthened by Pin~\cite{jep-intersectPOL}: if \Cs is a "\pvari", then so is \pol\Cs (see also~\cite[Theorem~29]{PZ:generic18} for another~proof).

\begin{theorem}\label{thm:polc}
  Let \Cs be a "\pvari". Then, \pol\Cs is a "\pvari" closed under language concatenation.
\end{theorem}

In general, \pol\Cs is \emph{not} closed under complement (otherwise, all concatenation hierarchies would collapse at level one).
Hence, it is natural to combine polynomial closure with another operator. Given a class \Ds, the \emph{Boolean closure} of \Ds, written \bool{\Ds}, is the \emph{least} Boolean algebra containing~\Ds. For each input class \Cs, we write \bpol\Cs for \bool{\pol\Cs}. Since quotients commute with Boolean operations, we have the following corollary of \autoref{thm:polc}.

\begin{corollary}\label{cor:bpolc}
  Let \Cs be a "\pvari". Then, \bpol\Cs is a "\vari".
\end{corollary}

By definition, a language in \bool{\Cs} is built from finitely many languages in \Cs. One can exploit this property to show that \bool{\Cs}-morphisms factor through "\Cs-morphism"s.

\begin{lemma} \label{lem:bpolm}
  Let \Cs be a "\pvari" and $\alpha: A^* \to M$ be a \bool{\Cs}-morphism.  There exist a morphism $\beta: Q \to M$  and a "\Cs-morphism" $\gamma: A^* \to (Q,\leq)$ such that~$\alpha = \beta \circ \gamma$.
\end{lemma}

\begin{proof}
  By hypothesis on $\alpha$, there exists a finite set \Lb of languages in \Cs such that every language recognized by $\alpha$ is a Boolean combination of languages in \Lb. Since \Cs is a "\pvari", \autoref{prop:genocm} yields a "\Cs-morphism" $\gamma: A^* \to (Q,\leq)$ recognizing every language $L \in \Lb$. It remains to construct $\beta: Q \to M$. For every $q \in Q$, we fix $w_q \in \gamma\inv(q)$ and define $\beta(q) = \alpha(w_q)$.  We first observe that $\beta(q)$ does not depend on the choice of $w_q$. Indeed, let $u,v \in \gamma\inv(q)$, that is, such that $\gamma(u) = \gamma(v)$, and let us prove that $\alpha(u) = \alpha(v)$. Since $\gamma$ recognizes every language $L\in\Lb$, we have $u \in L \Leftrightarrow v \in L$ for all $L \in \Lb$. Hence, for every Boolean combination $H$ of languages of \Lb, we have $u \in H \Leftrightarrow v \in H$. Since every language recognized by $\alpha$ is such a Boolean combination, we obtain $\alpha(u) = \alpha(v)$.

  We now show that $\beta$ is a morphism. We use what we just proved: $\gamma(u) = \gamma(v)$ implies $ \alpha(u) = \alpha(v)$ for all $u,v\in A^*$. Since $\gamma(w_{1_Q}) = 1_Q = \gamma(\veps)$, we obtain $\alpha(w_{1_Q}) = \alpha(\veps)$, so $\beta(1_Q) = 1_M$. Similarly, if $q,r \in Q$, we have $\gamma(w_{qr}) = qr = \gamma(w_qw_r)$ so $\alpha(w_{qr}) = \alpha(w_qw_r)$, which yields $\beta(qr) =   \beta(q)\beta(r)$. It remains to prove that $\alpha=\beta\circ\gamma$. Let $w\in A^*$ and $q=\gamma(w)$. We have $\gamma(w)=\gamma(w_q)$, hence $\alpha(w)=\alpha(w_q)=\beta(q)=\beta(\gamma(w))$, as desired.
\end{proof}

The classes \bpol\Cs, which are central to this paper, are difficult to handle. One of the reasons is that they are \emph{not} closed under concatenation in general. This makes it hard to specify and construct languages in \bpol\Cs.  Nonetheless, we shall use the following weak concatenation principle based on \bpol\Cs-covers, proved in~\cite[Lemma~3.4]{pzbpolcj}.

\begin{lemma}\label{lem:bpconcat}
  Let \Cs be a "\vari" and $L_0,\dots,L_n \in \pol\Cs$. For $i \leq n$, let $\Kb_i$ be a \bpol\Cs-cover of\/ $L_i$. Then, there exists a \bpol\Cs-cover \Hb of\/ $L_0 \cdots L_n$ such that for every $H \in \Hb$, there exists $K_i \in \Kb_i$ for all $i \leq n$, such that $H \subseteq K_0 \cdots K_n$.
\end{lemma}

We shall also need the following variant of \autoref{lem:bpconcat}, which considers \emph{marked} concatenation. It is presented in~\cite[Lemma~3.6]{pzbpolcj}.

\begin{lemma}\label{lem:bpconcatm}
  Let \Cs be a "\vari", $L_0,\dots,L_n \in \pol\Cs$ and let $a_1,\dots,a_n \in A$. For $i \leq n$, let $\Kb_i$ be a \bpol\Cs-cover of\/ $L_i$. Then, there is a \bpol\Cs-cover \Hb of\/ $L_0a_1L_1 \cdots a_nL_n$ such that for every $H \in \Hb$, there exists $K_i \in \Kb_i$ for all $i \leq n$, such that $H \subseteq K_0a_1K_1 \cdots a_nK_n$.
\end{lemma}

\AutoRefs{lem:bpconcat,lem:bpconcatm} only apply to very specific languages to be covered: such a language must be a concatenation of languages in \pol\Cs that are themselves already \bpol\Cs-covered. We shall build them using another result, which we will present in \autoref{sec:polcov}.

\subsection{Concatenation hierarchies}

Let \Cs be a "\vari". For each $n \in \nat$, we define two classes, denoted \polp{n}{\Cs} and \bpolp{n}{\Cs}, inductively as follows:
\begin{itemize}[nosep]
  \item $\polp{0}{\Cs} = \bpolp{0}{\Cs} = \Cs$.
  \item For every $n \geq 1$,
  $
  \polp{n}{\Cs} = \pol{\bpolp{n-1}{\Cs}} \text{ and } \bpolp{n}{\Cs} = \bool{\polp{n}{\Cs}}.
  $
\end{itemize}
Note that $\bpolp{n}{\Cs} =  \bpol{\bpolp{n-1}{\Cs}}$.
The class \bpolp{n}{\Cs} is called \emph{level $n$ in the concatenation hierarchy with basis \Cs}. Observe that, by definition, we have:
\[
  \bpolp{n}{\Cs} \subseteq \polp{n+1}{\Cs} \subseteq \bpolp{n+1}{\Cs}.
\]

\begin{remark} \label{rem:halflevels}
  We are mainly interested in ``full'' levels \bpolp{n}{\Cs}. Nevertheless, the classes \polp{n}{\Cs} play an essential role throughout the paper.
\end{remark}

\noindent
The first concatenation hierarchy in the literature is the dot-depth hierarchy (Cohen, Brzozowski~\cite{BrzoDot}) with basis $\dotzer = \{\emptyset,\{\veps\},A^+,A^*\}$. Thomas~\cite{ThomEqu} proved that the dot-depth hierarchy corresponds exactly to the \emph{quantifier alternation hierarchy} of first-order logic with the linear order and the successor relation, $\fo(<,+1)$. More precisely, $\polp{n}{\dotzer}= \sic{n}(<,+1)$ and $\bpolp{n}{\dotzer} = \bsc{n}(<,+1)$ for all $n \in \nat$ (one allows two constants in the logic to denote dummy leftmost and rightmost positions). This logical characterization extends to arbitrary concatenation hierarchies~\cite{PZ:generic18}: for every "\vari"~\Cs, there exists a set \infsigc of first-order predicates such that $\polp{n}{\Cs}= \sic{n}(\infsigc)$ and $\bpolp{n}{\Cs} = \bsc{n}(\infsigc)$ for all $n \in \nat$.

\medskip
\noindent {\bf Group-based hierarchies.} The most prominent bases in the literature are those consisting of group languages. A \emph{group language} is a language that can be recognized by a morphism into a finite \emph{group}. Moreover, a \emph{group "\vari"} is a "\vari" \Gs that contains only group languages. We use bases that are group "\varis" as well as slight extensions thereof. For each class \Gs, the \intro{\wsuit extension} of \Gs is the class $\Gs^+$ consisting of languages $L\cup\{\veps\}$ and $L\setminus\{\veps\}$ for $L \in \Gs$. The following fact is proved in~\cite[Lemma~2.8]{pzupol2}.

\begin{fact} \label{fct:wsuit}
  If \Gs is a "\vari", then $\Gs^+$ is a "\vari" containing $\{\veps\}$ and $A^+$.
\end{fact}

We now present four important examples of group "\varis". First,  $\stzer = \{\emptyset,A^*\}$ is a group "\vari". Indeed, $\emptyset$ and $A^*$ are both recognized by the same morphism $\alpha: A^* \to G$ where $G = \{1_G\}$ is the trivial group. The concatenation hierarchy with basis \stzer was introduced independently by Straubing~\cite{StrauConcat} and Thérien~\cite{TheConcat} (hence the notation). Perrin and Pin~\cite{PPOrder} proved that it corresponds to the alternation hierarchy of first-order logic with the linear ordering: $\polp{n}{\stzer} = \sic{n}(<)$ and $\bpolp{n}{\stzer} = \bsc{n}(<)$ for all $n \in \nat$. The "\wsuit extension" of \stzer is the class $\stzer^+ = \dotzer = \{\emptyset,\{\veps\}, A^+,A^*\}$. Thus, the hierarchy with basis $\stzer^+$ is exactly the \emph{dot-depth hierarchy} defined above.

Our second example is the class \md of modulo languages. It consists of all finite unions of languages $\{w \in A^* \mid |w| \equiv r \bmod q\}$ where $q,r\in \nat$ satisfy $r<q$. It is folklore that \md is a group "\vari", and that, more precisely, a language belongs to \md if and only if it is recognized by a morphism $\alpha: A^*\to G$ into a finite group $G$ such that $\alpha(a) =\alpha(b)$ for every $a,b \in A$. From a logical standpoint, using the basis \md means enriching the signature with \emph{modular predicates} (see, \emph{e.g.}, \cite{ChaubardPS06}). More precisely, for all $q,r \in \nat$ such that $r < q$, the set \mods of modular predicates contains a unary predicate $M_{r,q}(x)$ selecting all positions congruent to $r$ modulo $q$. For $n \in \nat$, we have:
\[
  \begin{array}{lllllll}
    \polp{n}{\md} &=& \sic{n}(<,\mods), && \bpolp{n}{\md} &=& \bsc{n}(<,\mods),\\
    \polp{n}{\md^+} &=& \sic{n}(<,+1,\mods), && \bpolp{n}{\md^+} &=& \bsc{n}(<,+1,\mods).
  \end{array}
\]
We now consider the class \abg of alphabetic modulo testable languages. It consists of all Boolean combinations of languages $\{w \in A^* \mid |w|_a \equiv r \bmod q\}$ where $q,r \in \nat$ satisfy $r < q$, $a \in A$ and $|w|_a$ denotes the number of occurrences of the letter $a$ in~$w$.  It is also folklore that \abg is a group~"\vari". More precisely, a language belongs to \abg if and only if it is recognized by a finite \emph{commutative} group. In terms of logic, the basis \abg extends the available predicates with the \emph{alphabetic modular predicates}. For all $q,r \in \nat$ such that $r<q$ and all $a \in A$, the set \amods of alphabetic modular predicates contains a unary predicate $M^a_{r,q}(x)$ selecting all positions such that the number of copies of the letter ``$a$'' preceding this position is congruent to $r$ modulo~$q$. For all $n \in \nat$, we have:
\[
  \begin{array}{l@{\;}l@{\;}lll@{\;}l@{\;}l}
    \polp{n}{\abg} &=& \sic{n}(<,\amods), && \bpolp{n}{\abg} &=& \bsc{n}(<,\amods),\\
    \polp{n}{\abg^+} &=& \sic{n}(<,+1,\amods), && \bpolp{n}{\abg^+} &=& \bsc{n}(<,+1,\amods).
  \end{array}
\]
Finally, the "\vari" \grp of \emph{all} group languages is a standard basis. The corresponding concatenation hierarchy was introduced by Margolis and Pin~\cite{MargolisP85} who called it the \emph{group hierarchy}. It is famous mainly because of the elegant algebraic characterizations established for its first levels~\cite{hmpr,jeppgbg,pin:hal-00112613}. On the other hand, from a logical perspective, the predicates generated by the basis \grp are arguably \emph{ad hoc}.

There are many papers investigating membership, separation and covering for particular group-based hierarchies (see, \emph{e.g.}, \cite{simonthm,knast83,hmpr,jeppgbg,pwdelta2,ChaubardPS06,cmmptsep,Zetzsche18,pzjacm19}). Yet, proving decidability for all levels remains a long-standing open question in automata theory.

\section{\texorpdfstring{"\Cs-pairs", "\Cs-sets" and "\Cs-swaps"}{C-pairs, C-sets and C-swaps}}
\label{sec:pairs}
We now present the main technical tools used in our characterization. Given a class~\Cs and a morphism $\alpha: A^* \to M$, we associate three notions with them:
\begin{itemize}[nosep,topsep=0.7ex,itemsep=0.5ex]
  \item the "\Cs-pairs" for $\alpha$, a subset of $M^2$,
  \item  the "\Cs-sets" for $\alpha$,  a subset of $2^M$,
  \item  the "\Cs-swaps" for $\alpha$, a subset of $M^6$.
\end{itemize}

\subsection{\texorpdfstring{The "\bCs-pairs" associated with a morphism}{The C-pairs associated to a morphism}}

Let \Cs be  a class and  $\alpha: A^* \to M$ be a morphism. We say that $(s,t) \in M^2$ is a \intro{\Cs-pair for $\alpha$} when $\alpha\inv(s)$ is \emph{not} \Cs-separable from $\alpha\inv(t)$. When $\alpha$ is understood, we simply say that $(s,t)$ is a "\Cs-pair".  Since the set of "\Cs-pairs" is a subset of~$M^2$, it is finite. A \Cs-separation algorithm suffices to compute all "\Cs-pairs" associated with a given~morphism.

\begin{lemma} \label{lem:septopairs}
  Let \Cs be a class with decidable separation. Given a morphism $\alpha: A^*\to M$, one can compute all "\Cs-pairs" for $\alpha$.
\end{lemma}

The "\Cs-pairs" for $\alpha$ define a \emph{binary relation} on $M$. It is clearly reflexive when $\alpha$ is surjective (this is always the case in this paper). It is symmetric when \Cs is closed under complement. On the other hand, the "\Cs-pairs" relation is \emph{not} transitive in~general (see~\cite[Example~5.10]{pzupol2}).

We turn to a simple but crucial lemma. When \Cs is a \emph{\pvari}, it characterizes the "\Cs-pairs" in terms of "\Cs-morphism"s. Let $\eta: A^* \to (N,\leq)$ and $\alpha: A^* \to M$ be two morphisms. We say that $(s,t) \in M^2$ is an \intro{$\eta$-pair for~$\alpha$} when there exist $u, v \in A^*$ such that \mbox{$\eta(u) \leq \eta(v)$}, $s = \alpha(u)$ and $t = \alpha(v)$. The following statement, proved in \cite[Lemma~5.11]{pzupol2}, shows that  for every "\Cs-morphism" $\eta$, the "\Cs-pair" relation is finer than the "$\eta$-pair" relation, but that for a \emph{specific} "\Cs -morphism" $\eta$, it coincides with the "$\eta$-pair" relation.

\begin{lemma}\label{lem:pairmor}
  Let \Cs be a "\pvari" and $\alpha: A^* \to M$ be a morphism. For every "\Cs-morphism" $\eta: A^* \to (N,\leq)$, each "\Cs-pair" for $\alpha$ is also an "$\eta$-pair". Moreover, there exists a "\Cs-morphism" $\eta: A^* \to (N,\leq)$ such that the "\Cs-pairs" for $\alpha$ are exactly the "$\eta$-pairs".
\end{lemma}

We say that a morphism that satisfies the last property of \autoref{lem:pairmor} \emph{computes} the "\Cs-pairs" for~$\alpha$.
We have the following key corollary of \autoref{lem:pairmor}:  the "\Cs-pair" relation is compatible with multiplication, as shown in \cite[Lemma~5.12]{pzupol2}.

\begin{corollary} \label{cor:pairmult}
  Let \Cs be a "\pvari" and $\alpha: A^* \to M$ be a morphism. Consider two "\Cs-pairs" $(s_1,t_1), (s_2,t_2) \in M^2$. Then,  $(s_1s_2,t_1t_2)$ is also a "\Cs-pair".
\end{corollary}

In the literature, the "\Cs-pairs" are involved in several generic characterizations of operators. This includes the characterization of \bpolo presented in this paper. One central proof ingredient is the following characterization of \polo, proved in~\cite[Theorem~54]{PZ:generic18}.

\begin{theorem}\label{thm:polcar}
  Let \Cs be a "\pvari" and $\alpha: A^* \to (M,\leq)$ a surjective morphism. Then, $\alpha$ is a \pol\Cs-morphism if and only if the following property holds:
  \begin{equation}\label{eq:polcar}
    s^{\omega+1} \leq s^\omega t s^\omega \text{ for all "\Cs-pairs" $(s,t) \in M^2$ for $\alpha$}.\tag{\textsf{P}}
  \end{equation}
\end{theorem}

Recall that by \autoref{lem:septopairs}, the "\Cs-pairs" can be computed when \Cs has decidable separation. Hence, the condition stated in \autoref{eq:polcar} can be decided in this case. In view of \autoref{prop:synmemb}, \autoref{thm:polcar} implies that \pol\Cs has decidable membership when \Cs has decidable separation.  We will use the following corollary of \autoref{thm:polcar}.

\begin{corollary} \label{cor:polcpairs}
  Let \Cs be a "\pvari" and $\alpha: A^* \to M$ be a morphism. For every $e \in E(M)$ and $s \in M$, if $(e,s)$ is a "\Cs-pair" for $\alpha$, then $(e,ese)$ is a\/ \pol\Cs-pair for $\alpha$.
\end{corollary}

\begin{proof}
  By \autoref{thm:polc}, \pol\Cs is a "\pvari". Hence, \autoref{lem:pairmor} yields a "\pol\Cs-morphism" $\gamma: A^* \to (Q,\leq)$ such that the \pol\Cs-pairs for $\alpha$ are exactly the "$\gamma$-pairs" for~$\alpha$. Furthermore, we also obtain by \autoref{lem:pairmor} a "\Cs-morphism" $\eta: A^* \to (N,\leq)$ such that the "\Cs-pairs" for $\gamma$ are exactly the "$\eta$-pairs" for $\gamma$.

  Since $(e,s)$ is a "\Cs-pair" for $\alpha$ and $\eta$ is a "\Cs-morphism", applying \autoref{lem:pairmor} again yields $u,v \in A^*$ such that $\eta(u) \leq \eta(v)$, $\alpha(u) = e$ and $\alpha(v) = s$. Let $q = \gamma(u)$ and $r = \gamma(v)$. By definition, $(q,r) \in Q^2$ is an "$\eta$-pair" for $\gamma$, which means that it is a "\Cs-pair" by definition of $\eta$. Since $\gamma$ is a \pol\Cs-morphism, \autoref{thm:polcar} yields $q^{\omega+1} \leq q^\omega r q^\omega$, \emph{i.e.}, $\gamma(u^{k+1}) \leq \gamma(u^kvu^k)$ for $k = \omega(Q)$. By definition of $\gamma$, it follows that $(\alpha(u^{k+1}),\alpha(u^kvu ^k))$ is a \pol\Cs-pair. Since $e \in E(M)$, this says exactly that $(e,ese)$ is a \pol\Cs-pair for $\alpha$, which concludes the argument.
\end{proof}

\subsection{\texorpdfstring{The "\bCs-sets" associated with a morphism}{The C-sets associated to a morphism}}

Roughly speaking, "\Cs-sets" generalize "\Cs-pairs" to the setting of covering. We only use "\Cs-sets" when \Cs is a \emph{Boolean algebra}. By \autoref{lem:covbopl}, we may then assume that the language to be covered is $A^*$.

Consider a class \Cs and a morphism $\alpha: A^* \to M$. We say that a subset $T \subseteq M$ is a \intro{\Cs-set} for $\alpha$ if and only if the set $\{\alpha\inv(t) \mid t \in T\}$ is \emph{not} \Cs-coverable. As for "\Cs-pairs", the set of all "\Cs-sets" for~$\alpha$ is finite, since it is a subset of $2^M$. Furthermore, having a \Cs-covering algorithm in hand is clearly enough to compute all "\Cs-sets" for an input morphism~$\alpha$.

\begin{lemma}\label{lem:covtosets}
  Let \Cs be a class with decidable covering. Given a morphism $\alpha: A^*\to M$, one can compute all "\Cs-sets" for~$\alpha$.
\end{lemma}

We now present some properties of "\Cs-sets", starting with the following immediate fact.

\begin{fact}\label{fct:setinc}
  Let \Cs be a class, $\alpha: A^* \to M$ be a morphism and $T \subseteq M$ be a "\Cs-set" for $\alpha$. Then, every $S \subseteq T$ is also a "\Cs-set" for $\alpha$.
\end{fact}

When \Cs is a "\vari", a single "\Cs-morphism" suffices to characterize the "\Cs-sets" associated with a morphism, similarly to the case of separation stated in \autoref{lem:pairmor}. Consider two morphisms $\eta: A^* \to N$ and $\alpha: A^* \to M$. We say that $T \subseteq M$ is an \intro{$\eta$-set} for $\alpha$ when there exists $F  \subseteq  A^*$ such that $\eta(w) = \eta(w')$ for every $w,w' \in F$ and $T = \alpha(F)$. 

\begin{lemma} \label{lem:setmor}
  Let \Cs be a "\vari"  and $\alpha: A^* \to M$ be a morphism. For every "\Cs-morphism" $\eta: A^* \to N$, every "\Cs-set" for $\alpha$ is also an "$\eta$-set" for $\alpha$. Moreover, there exists a "\Cs-morphism" $\eta: A^* \to N$ such that the "\Cs-sets" for $\alpha$ are exactly the "$\eta$-sets" for $\alpha$.
\end{lemma}

\begin{proof}
  For the first assertion, fix a "\Cs-set" $T \subseteq M$ and a "\Cs-morphism" $\eta: A^* \to N$. We show that~$T$ is an "$\eta$-set". Let $\Kb=\{\eta\inv(r) \mid r \in N\}$. Since $\eta$ is a "\Cs-morphism", \Kb is a \Cs-cover of~$A^*$. Since $T$ is a "\Cs-set" for $\alpha$, the set $\{\alpha\inv(t) \mid t \in T\}$ is \emph{not} \Cs-coverable. Therefore, there exists $K\in\Kb$ such that $K \cap \alpha\inv(t) \neq \emptyset$ for every $t \in T$. Thus, for each $t \in T$, we get $w_t \in K \cap \alpha\inv(t)$. Let $F=\{w_t\mid t\in T\}$. By choice of $w_t$, we have $T=\alpha(F)$. By definition of \Kb, we have $K= \eta\inv(r)$ for some $r\in N$. Hence, $\eta(w) = r$ for every $w \in F$, which shows that $T$ is an "$\eta$-set" for $\alpha$. 

  For the second assertion, we introduce some terminology: given two sets of languages \Kb and \Lb, we say that \Kb is \emph{separating} for \Lb when for every $K\in\Kb$, there exists $L\in\Lb$ such that $K\cap L=\emptyset$. Note that, by definition, \Lb is \Cs-coverable if and only if there exists a \Cs-cover of $A^*$ that is separating for~\Lb.
Let now $P \subseteq 2^M$ be the set of all subsets $T$ of $M$ that are \emph{not} "\Cs-sets". By definition, for every $T \in P$, there exists a \Cs-cover $\Kb_{T}$ of $A^*$ that is separating for $\{\alpha\inv(t) \mid t \in T\}$. Since \Cs is a "\vari", \autoref{prop:genocm} yields a "\Cs-morphism" $\eta: A^* \to N$ recognizing all languages $K\in \Kb_{T}$, for $T \in P$. We prove that if $T \subseteq M$ is an "$\eta$-set" for $\alpha$, then it is a "\Cs-set" for $\alpha$ (the converse implication is immediate from the first assertion).

  By contradiction, assume that $T$ is an "$\eta$-set" for $\alpha$ but is \emph{not} a "\Cs-set", \emph{i.e.}, that $T \in P$. By definition, $T \in P$ means that there exists a \Cs-cover $\Kb_{T}$ of $A^*$ that is separating for $\{\alpha\inv(t) \mid t \in T\}$. Note that this implies that $T\neq\emptyset$. Moreover, since $T$ is an "$\eta$-set", we get $F\subseteq A^*$ such that $\eta(w)=\eta(w')$ for every $w,w'\in F$ and $T=\alpha(F)$. Since $T\neq\emptyset$, we have $F \neq \emptyset$ as well. Since $\Kb_{T}$ is a cover of $A^*$, we get $K \in \Kb_{T}$ such that $K \cap F \neq \emptyset$. Thus, since $K$ is recognized by $\eta$ and $\eta(w) = \eta(w')$ for every $w,w' \in F$, it follows that $F \subseteq K$. Since $T = \alpha(F)$, we obtain $K \cap \alpha\inv(t) \neq \emptyset$ for every $t \in T$. It follows that $\Kb_{T}$ is \emph{not} separating for $\{\alpha\inv(t) \mid t \in T\}$, contradicting our hypothesis.
\end{proof}

\subsection{\texorpdfstring{The "\bCs-swaps" associated with a morphism}{The C-swaps associated to a morphism}}

We define a third relation on monoids. It depends again on a "\vari"~\Cs. Unlike the "\Cs-pair" and "\Cs-set" relations, it is \emph{ad~hoc}. Its definition relies on "\Cs-morphism"s, not on decision problems (like separation or covering).

Consider a morphism $\alpha: A^* \to M$. For every morphism $\eta: A^* \to N$, we associate tuples $(q,r,s,t,e,f) \in M^6$ called the "$\eta$-swaps for $\alpha$" (in the definition of "\Cs-swaps", $\eta$ will be a "\Cs-morphism"). When using these objects later, the elements $e,f\in M$ will be idempotents (hence the notation). However, this is not required for the definition. We say that $(q,r,s,t,e,f) \in M^6$ is an \intro{$\eta$-swap for $\alpha$} if there exist words $u_q \in \alpha\inv(q)$, $u_r \in \alpha\inv(r)$, $u_s \in \alpha\inv(s)$, $u_t \in \alpha\inv(t)$, $u_e \in \alpha\inv(e)$ and $u_f \in \alpha\inv(f)$ satisfying the following conditions:
\begin{enumerate}[nosep,topsep=0.7ex,itemsep=0.5ex]
  \item The elements $\eta(u_e)$ and $\eta(u_f)$ are idempotents of $N$ and,
  \item We have $\eta(u_ru_eu_s) = \eta(u_f)$ and $\eta(u_qu_fu_t) = \eta(u_e)$.
\end{enumerate}
A \intro{\Cs-swap} for $\alpha$ is a tuple $(q,r,s,t,e,f) \in M^6$ that is a "$\eta$-swap" for \emph{every "\Cs-morphism" $\eta: A^* \to N$}.

\smallskip
Note that, in view of \autoref{lem:pairmor}, a "\Cs-swap" $(q,r,s,t,e,f)$ gives two "\Cs-pairs" $(e,qft)$ and $(f,res)$. Conversely, however, two "\Cs-pairs" $(e,qft)$ and $(f,res)$ do not obviously yield a "\Cs-swap", since the "\Cs-pairs" coming from a "\Cs-swap" must be witnessed by the same words (namely $u_e$ and $u_f$). This explains why computing "\Cs-swaps" does not, \emph{a priori}, reduce to solving separation or covering.

One can view a "\Cs-swap" as a solution, for every "\Cs-morphism", of the equation system $z_e=z_e^2$, $z_f=z_{\smash f}^2$, $z_rz_ez_s=z_f$, $z_qz_fz_t=z_e$. To solve this system, each unknown $z_p$, for $p\in\{q,r,s,t,e,f\}$, has to be replaced by a word $u_p$ from the regular language $\alpha\inv(p)$, in such a way that applying any "\Cs-morphism" to both members of each equation yields an equality. This kind of problem, solving equation systems modulo a class \Cs with regular constraints $\alpha\inv(p)$, has already been formulated and studied in an algebraic context, leading to the notion of hyperdecidability~\cite{Almeida1999Hyperdecidable}.
We end this section with a result similar to \AutoRefs{lem:pairmor,lem:setmor}.
\begin{lemma}\label{lem:witness}
  Let \Cs be a "\vari" and let $\alpha: A^* \to M$ be a morphism. Then, there exists a "\Cs-morphism" $\eta$ that computes the "\Cs-pairs" and the "\Cs-swaps" for $\alpha$, meaning that the "\Cs-pairs" for $\alpha$ are exactly the "$\eta$-pairs" for $\alpha$ and the "\Cs-swaps" for $\alpha$ are exactly the "$\eta$-swaps" for $\alpha$.
\end{lemma}

\begin{proof}
  Let $\{\overbar{p}_1,\dots,\overbar{p}_k\} \subseteq M^6$ be the set of all tuples that are \emph{not} "\Cs-swaps". By definition of a "\Cs-swap", for each $i \leq k$, there exists a "\Cs-morphism" $\eta_i: A^* \to N_i$ such that $\overbar{p}_i \in M^6$ is not an $\eta_i$-swap. Moreover, \autoref{lem:pairmor} yields a "\Cs-morphism" $\gamma: A^* \to Q$ computing the "\Cs-pairs" for $\alpha$. Consider the monoid $N_1 \times \cdots \times N_k \times Q$ equipped with the componentwise multiplication. Let now $\beta: A^* \to N_1 \times \cdots \times N_k \times Q$ be the morphism defined by $\beta(w)= (\eta_1(w),\dots,\eta_k(w),\gamma(w))$ for $w \in A^*$. Finally, let $\eta: A^* \to N$ be the surjective restriction of $\beta$.

  We check that $\eta$ satisfies the desired properties. First, $\eta$ is a "\Cs-morphism". Indeed, it is surjective by definition. Moreover, for every $F\subseteq N$, the language $\eta^{-1}(F)$ is the finite union, over all $(t_1,\dots,t_k,t)\in F$, of the languages $\eta_1^{-1}(t_1)\cap\cdots\cap\eta_k^{-1}(t_k)\cap\gamma^{-1}(t)$. These belong to \Cs, since $\eta_1,\dots,\eta_k,\gamma$ are "\Cs-morphisms" and \Cs is a lattice.

  We now consider the "\Cs-pairs". Since $\eta$ is a "\Cs-morphism", \autoref{lem:pairmor} implies that every "\Cs-pair" for $\alpha$ is an "$\eta$-pair". Conversely, if $(s,t)$ is an "$\eta$-pair" for $\alpha$, there exist $u\in\alpha^{-1}(s)$ and $v\in\alpha^{-1}(t)$ such that $\eta(u)=\eta(v)$. Projecting on the last component yields $\gamma(u)=\gamma(v)$, so that $(s,t)$ is a $\gamma$-pair, hence a "\Cs-pair" by choice of $\gamma$.

  Finally, consider the "\Cs-swaps". Since $\eta$ is a "\Cs-morphism", every "\Cs-swap" for $\alpha$ is an "$\eta$-swap" by definition. Conversely, let $\overline p=(q,r,s,t,e,f)\in M^6$ be an "$\eta$-swap" for $\alpha$, and let $u_q,u_r,u_s,u_t,u_e,u_f$ be words witnessing this. Projecting on the $i$-th component, for $1\le i\le k$, shows that $\eta_i(u_e)$ and $\eta_i(u_f)$ are idempotents of $N_i$, that $\eta_i(u_ru_eu_s)=\eta_i(u_f)$ and that $\eta_i(u_qu_fu_t)=\eta_i(u_e)$. Hence, $(q,r,s,t,e,f)$ is an $\eta_i$-swap for every $i\le k$, so $\overline p\neq \overline p_i$ by definition of $\eta_i$. Thus, $\overline p$ is a "\Cs-swap".
\end{proof}

\section{Main result and overview}
\label{sec:overview}
\begin{figure}[H]
  \scalebox{0.9425}{
    \begin{tikzpicture}[
      xscale=1.115,
      yscale=1.3125,
      every edge/.style={
        draw=coolblack!40,
        line width=0.75pt,
        ->},
      every node/.style={
        fill=capri!10,
        rounded corners=1mm,
        inner sep=1pt,
        inner xsep=-1pt,
        inner ysep=2pt,
        draw=coolblack!40,
        line width=0.75pt}
      ]
      {
        \transparent{0.45}
        \node[fill=black!10] (polc) at (-1.75,0.1) {
          \begin{tabular}{c}
            \small\emph{\autoref{thm:polcar}~\icite{PZ:generic18}}\\
            \small  \emph{\let\upshape\itshape Characterization of \pol\Cs}
          \end{tabular}
        };
      }
      \node [fill=white] (polccov) at (2.65,0.1) {
        \begin{tabular}{c}
          \small\autoref{prop:polcov:core} and \autoref{cor:polcov:covmaxj}\\
          \small Construction of \emph{fine} \pol\Cs covers
        \end{tabular}
      };
      {
        \transparent{0.45}
        \node [fill=black!10] (concat) at (7.5,0.1) {
          \begin{tabular}{c}
            \small\emph{\AutoRefs{lem:bpconcat,lem:bpconcatm}~\icite{pzbpolcj}}\\
            \small \emph{\let\upshape\itshape Concatenation principles for \bpolo}
          \end{tabular}
        };
      }
      \node[fill=jazzberryjam!10,inner sep=5pt,draw=jazzberryjam!40,line width=0.9pt] (main) at (3,-1) {\small\autoref{thm:cargen}: $\alpha$ is a "\bpol\Cs-morphism" $\iff$ $\alpha$ satisfies \eqref{eq:bpolcapol} and \eqref{eq:genswap}
      };
      \node [fill=electricyellow!10, inner xsep = -3pt] (neargroup) at (-2.45,-2.35) {
        \begin{tabular}{c}
          \small\autoref{thm:cbpol:ngcar}\\
          \small Simplified equations when\\
          \small \Cs is a "near-group" "\vari"\\
        \end{tabular}
      };
      \node [inner xsep = -3pt] (at) at (1.05,-2.35) {
        \begin{tabular}{c}
          \small\autoref{thm:bpolat}\\
          \small Simplified equations\\
          \small when $\Cs=\at$\\
        \end{tabular}
      };
      {
        \transparent{0.45}
        \node [fill=black!10, inner xsep=-3pt, inner ysep=8.485pt] (bpolat) at (4.225,-2.35) {
          \begin{tabular}{c}
            \small\emph{\autoref{thm:alphatrick}~\cite{pin-straubing:upper}}\\
            \small \textit{\let\upshape\itshape $\bpolp{2}{\stzer} = \bpol{\at}$}
          \end{tabular}
        };
      }
      \node [fill=mintgreen!15, inner xsep=-3pt] (bpold) at (7.8,-2.35) {
        \begin{tabular}{c}
          \small\autoref{thm:carbbpol}\\
          \small Simplified equations when\\
          \small \Cs is of the form $\bpol\Ds$\\
        \end{tabular}
      };
      \def\bpolthms{\node [draw=none,fill=none,inner xsep=-2pt] (bpolg) at (-3.15,-4) {
          \begin{tabular}{c}
            \small\autoref{thm:gone}\\
            \small Characterization \\
            \small  of $\bpol\Gs$
          \end{tabular}
        };
        \node [draw=none,fill=none,inner xsep=-2pt] (bpolgp) at (-0.5,-4) {
          \begin{tabular}{c}
            \small\autoref{thm:gpone}\\
            \small Characterization\\
            \small of $\bpol{\Gs^+}$
          \end{tabular}
        };
      }
      \phantom{\bpolthms}
      \node [inner sep=0pt, fill=electricyellow!10, fit={(bpolg) (bpolgp)}] (bpolgcombo) {};
      \bpolthms
      \draw [dotted,thick,draw=coolblack!40] (bpolgcombo.north) -- (bpolgcombo.south);

      \node [inner xsep=0pt, fill=electricyellow!10] (bpolgmemb) at (-1.9,-5.5){
        \begin{tabular}{c}
          \small\AutoRefs{cor:gone,cor:gpone}\\
          \small\Gs-separation decidable $\Rightarrow$ \small\bpol\Gs-, \\
          \small$\bpol{\Gs^+}$-membership decidable
        \end{tabular}
      };

      \node [inner xsep=-2pt] (bpol2st) at (2.9,-4) {
        \begin{tabular}{c}
          \small\autoref{thm:bpol2st}\\
          \small New characterization\\
          \small of $\bpolp{2}{\stzer}$ \\ \end{tabular}
      };

      \node [fill=mintgreen!15,inner xsep=-2pt] (transf) at (7.45,-4) {
        \begin{tabular}{c}
          \small\autoref{cor:carbbpol}\\
          \small\bpol\Ds-covering decidable $\Rightarrow$\\
          \small\bpolp2\Ds-membership decidable
        \end{tabular}
      };
      {
        \transparent{0.45}
        \node [fill=black!10] (bpolgcov) at (2.9,-5.65) {
          \begin{tabular}{c}
            \small\it\autoref{thm:grpgen}~\icite{pzconcagroup,PlaceZ22}\\
            \it\small\Gs-separation decidable $\Rightarrow$\\
            \it\let\upshape\itshape\small$\bpol\Gs$- and $\bpol{\Gs^{+}}$-
            \\\it\small covering decidable
          \end{tabular}
        };
      }
      {
        \transparent{0.45}
        \node [fill=black!10, inner xsep=-3pt] (bpol2ddcov) at (7.9,-5.475) {
          \begin{tabular}{c}
              \small\it\autoref{thm:stdot}~\icite{pzbpolcj}\\
            \it\small \let\upshape\itshape\bpolp2{\stzer}- and \bpolp2{\stzer^{+}}-\\
            \it\small covering decidable
          \end{tabular}
        };
      }
      \node [fill=mintgreen!15] (bpol2g) at (3,-7.3) {
        \begin{tabular}{c}
            \small\autoref{cor:cargrp}\\
          \small \Gs-separation decidable $\Rightarrow$\bpolp2{\Gs}- \\
          \small and \bpolp2{\Gs^{+}}-membership decidable\\
        \end{tabular}
      };

      \node [fill=mintgreen!20] (bpol3dd) at (7.85,-7.3) {
        \begin{tabular}{c}
           \small \autoref{cor:cardd3}\\
          \small \bpolp3{\stzer}- and \bpolp3{\stzer^+}-\\
          \small membership decidable
        \end{tabular}
      };
      \path (polc) edge ([xshift=-28.5mm]main.north);
      \path ([xshift=3.5mm]polccov.south) edge ([xshift=1mm]main.north);
      \path ([xshift=-7mm]concat.south) edge ([xshift=24mm]main.north);
      \path ([xshift=-29mm]main.south) edge ([xshift=-1mm]neargroup.north);
      \path ([xshift=1mm]main.south) edge ([xshift=0.5mm]at.north);
      \path ([xshift=24mm]main.south) edge ([xshift=-3mm]bpold.north);
\path ([xshift=6.25mm]neargroup.south) edge ([xshift=0mm]bpolgcombo.north);
      \path ([xshift=0mm]bpolgcombo.south) edge ([xshift=0.75mm]bpolgmemb.north);
      \path ([xshift=0.5mm]at.south) edge ([xshift=-2mm]bpol2st.north);
      \path ([xshift=-0.5mm]bpolat.south) edge ([xshift=2mm]bpol2st.north);
      \path ([xshift=-3.5mm]bpold.south) edge ([xshift=0mm]transf.north);
      \path ([xshift=4mm]transf.south west) edge ([xshift=-4mm]bpol2g.north east);
      \path ([xshift=5mm]transf.south west) edge ([xshift=2mm]bpol3dd.north west);
      \path ([xshift=1mm]bpolgcov.south) edge (bpol2g.north);
      \path (bpol2ddcov.south) edge ([xshift=0.5mm]bpol3dd.north);
    \end{tikzpicture}
  }
  \caption{Overview of the results of the paper}
  \label{fig:results}
\end{figure}
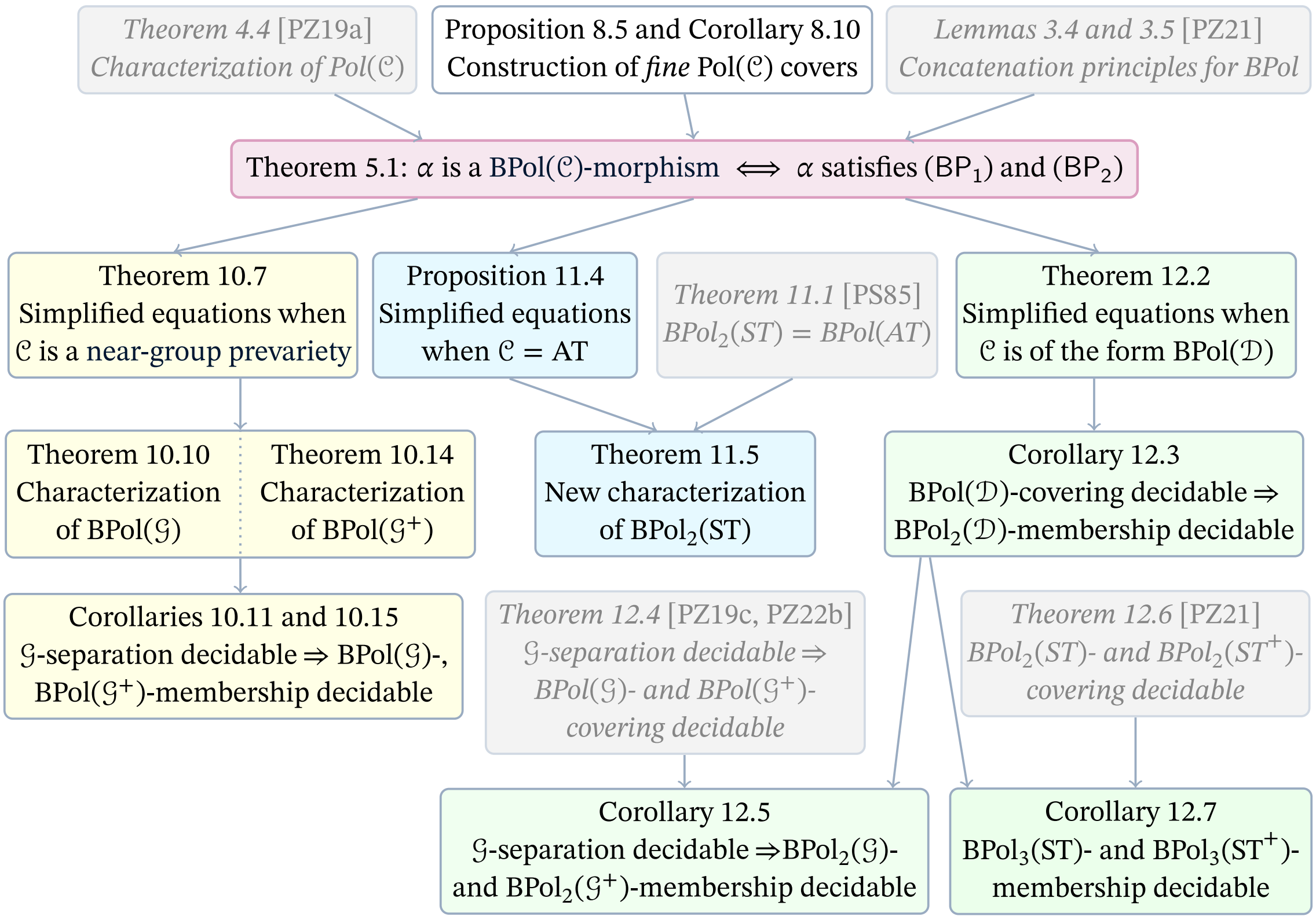

We now preview the contributions. \autoref{fig:results} outlines their dependencies. An arrow from a result~A to a result~B indicates that the proof of~B uses~A. Statements proved in other papers are in italics and in shaded boxes. The colors indicate the sections (also visible through the statement numbering). \AutoRefs{sec:bpolg,sec:st2,sec:uptwo} are mutually independent. The main result, \autoref{thm:cargen}, characterizes "\bpol\Cs-morphism"s by two equations parameterized by~\Cs.

\begin{theorem}[store=thm:cargen]
  Let \Cs be a "\vari" and let $\alpha: A^* \to M$ be a surjective morphism. Then, $\alpha$ is a \bpol\Cs-morphism if and only if the following two equations hold:
  \begin{alignat*}{1}
    \begin{array}{c}
      (esete)^{\omega+1} = (esete)^{\omega}t(esete)^{\omega} \\
      \text{for all $t \in M$ and all "\Cs-pairs" $(e,s) \in E(M) \times M$}.
    \end{array} \tag{\ref{eq:bpolcapol}} \\
    \begin{array}{c}
      (eqfre)^\omega (esfte)^\omega = (eqfre)^\omega qft (esfte)^\omega \\
      \text{for all "\Cs-swaps" $(q,r,s,t,e,f) \in M^6$ such that $e,f \in  E(M)$}.
    \end{array}\tag{\ref{eq:genswap}}
  \end{alignat*}
\end{theorem}

\noindent
The proof of \autoref{thm:cargen} combines three ingredients:
\begin{itemize}
  \item The characterization of "\pol\Cs-morphisms" (\autoref{thm:polcar}). \item Two weak concatenation principles for \bpol\Cs-covers (\AutoRefs{lem:bpconcat,lem:bpconcatm}). \item A construction of \pol\Cs-covers that are fine enough with respect to a given morphism (\autoref{prop:polcov:core} and \autoref{cor:polcov:covmaxj}).
\end{itemize}

\smallskip\noindent\textbf{Applications.}
\autoref{thm:cargen} implies that \bpol\Cs-membership is decidable if both "\Cs-pairs" and "\Cs-swaps" can be computed. On the one hand, the calculation of "\Cs-pairs" reduces to \Cs-separation. On the other hand, unfortunately, it remains an open question whether the computation of "\Cs-swaps" reduces to a natural decision problem for~\Cs, such as separation or covering. As a result, we cannot derive a general corollary of \autoref{thm:cargen} regarding the decidability of \bpol\Cs-membership.

\smallskip
However, \eqref{eq:genswap}, which involves "\Cs-swaps", can be simplified for \emph{specific} "\varis"~\Cs. In these cases, we recover the decidability of \bpol\Cs-membership.
\begin{itemize}[leftmargin=*,itemsep=0.7ex]
  \item In \autoref{sec:bpolg}, we consider "near-group" "\varis", which capture the cases $\Cs = \Gs$ and $\Cs= \Gs^+$ for a group "\vari"~\Gs. In this case, \eqref{eq:bpolcapol} can be discarded, since it is implied by~\eqref{eq:genswap}. Moreover, we show that~\eqref{eq:genswap} can be reformulated using only "\Gs-pairs".

  \item In \autoref{sec:st2}, we characterize \bpolp{2}{\stzer}, that is, level two in the Straubing--Thérien hierarchy. It is known~\cite{pin-straubing:upper} that $\bpolp2\stzer=\bpol\at$, where \at is the class of languages for which membership of a word is determined by the set of letters it contains. The class \at is simple, so that "\at-swaps" and "\at-pairs" can be computed, making \autoref{thm:cargen} effective in this case.

  \item In \autoref{sec:uptwo}, we consider an input class \Cs of the form \bpol{\Ds} for some "\vari" \Ds. Thus, \bpolp2\Cs is an arbitrary level from two onward in a concatenation hierarchy. In this case,~\eqref{eq:genswap} can be reformulated using only \emph{\Cs-sets} (whose computation reduces to \Cs-covering).
\end{itemize}

\section{Main result: necessary conditions}
\label{sec:mainthm}
The proof of \autoref{thm:cargen} spans this section and the next three. In the present section, we prove the easy direction: every "\bpol\Cs-morphism" satisfies \eqref{eq:bpolcapol} and \eqref{eq:genswap}. \autoref{sec:outline} outlines the converse direction. \autoref{sec:polcov} develops a key technical tool, making it possible to construct \pol\Cs-covers that are ``fine enough'' with respect to a given morphism. \autoref{sec:bpolgen} then proves that every surjective morphism satisfying \eqref{eq:bpolcapol} and \eqref{eq:genswap} is a "\bpol\Cs-morphism", using these \pol\Cs-covers as building blocks for the required \bpol\Cs-covers.

As announced above, we start by proving the easy direction of \autoref{thm:cargen}. For each "\vari" \Cs, we prove that all \bpol\Cs-morphisms satisfy the two properties in its statement. We present the first one in the next proposition.

\begin{proposition}\label{prop:bpolcapol}
  Let \Cs be a "\vari" and $\alpha: A^* \to M$ be a \bpol\Cs-morphism. Then, $\alpha$ satisfies the following equation:
  \begin{equation}\label{eq:bpolcapol}
    \begin{array}{c}
      (esete)^{\omega+1} = (esete)^{\omega}t(esete)^{\omega} \\
      \text{for all $s,t \in M$ and $e \in E(M)$ such that $(e,s) \in M^2$ is a "\Cs-pair"}.\tag{\tagBPone}
    \end{array}
  \end{equation}
\end{proposition}

\autoref{eq:bpolcapol} was previously considered in~\cite[Theorem~6.7]{pzupol2}: alone, it characterizes the larger class \capolp{2}{\Cs} consisting of all languages in \polp{2}{\Cs} whose complement is also in \polp{2}{\Cs}. Note that \capolp{2}{\Cs} is the largest Boolean algebra contained in \polp{2}{\Cs}. Since the inclusion $\bpol\Cs\subseteq\capolp{2}{\Cs}$ holds, \autoref{prop:bpolcapol} follows from the results of~\cite{pzupol2}. Here we provide a simple direct proof.

\begin{proof}[Proof of \autoref{prop:bpolcapol}]
  Let \Cs be a "\vari" and $\alpha: A^* \to M$ be a \bpol\Cs-morphism, as in the statement. We first define three morphisms $\beta$, $\gamma$, $\eta$ and an integer $n\in\nat$. Since~\Cs is a "\vari", \pol\Cs is a "\pvari" by \autoref{thm:polc}. Therefore, \autoref{lem:bpolm} yields a \pol\Cs-morphism $\gamma: A^* \to (Q,\leq)$ and a morphism $\beta: Q \to M$ such that $\alpha = \beta \circ \gamma$. Since $\alpha$ is a $\bpol\Cs$-morphism, it is surjective by definition, hence so is $\beta$. Moreover, \autoref{lem:pairmor} yields a "\Cs-morphism" $\eta: A^*\to N$ such that the "$\eta$-pairs" for $\gamma$ are exactly the "\Cs-pairs" for $\gamma$ (we may consider that $N$ is ordered by equality, in view of \autoref{lem:cmorphbool} and \autoref{rem:cmbool}). Finally, let $n = 2\times \omega(M) \times \omega(N) \times \omega(Q)$ (the factor 2 ensures that $n-1>0$). See ~\autoref{fig:morph} (double-headed arrows indicate surjective~morphisms).

  \begin{figure}[htpb]
    \centering
    \begin{tikzpicture}
      \node (A) at (-0.5,0) {$A^*$};
      \node (N) at (-6,0) {$N$};
      \node (Q) at (4,0) {$(Q,\leq)$};
      \node (M) at (8,0) {$M$};
      \draw [trans,->>] (A) to node[above] {$\eta$ {\small("\Cs-morphism")}} (N);
      \draw [trans,->>] (A) to node[below] {$\gamma$ \small{("\pol\Cs-morphism")}} (Q);
      \node at (-3.25,-0.315) {\small Computes the "\Cs-pairs" for $\gamma$};
      \draw [trans,->>] (Q) to node[below] {$\beta$} (M);
      \draw [trans,->>, rounded corners=5pt] (-0.5,0.2) -- (-0.5,.5) --  node[above]{$\alpha$ {\small("\bpol\Cs-morphism")}} (8,.5) -> (8,0.15);
    \end{tikzpicture}
    \caption{Surjective morphisms $\gamma,\beta,\eta$ constructed from a "\bpol\Cs-morphism" $\alpha$}
    \label{fig:morph}
  \end{figure}
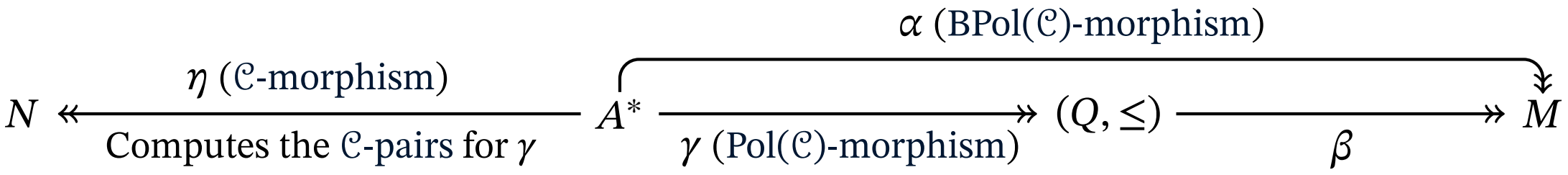

  In order to establish \autoref{eq:bpolcapol}, let $(e,s) \in E(M) \times M$ be a "\Cs-pair" for $\alpha$ and let $t \in M$.  Since $\eta$ is a "\Cs-morphism", \autoref{lem:pairmor} yields $u,v \in A^*$ such that $\eta(u) = \eta(v)$, $\alpha(u) = e$ and $\alpha(v) = s$. Let $x = u^n$ and $y = u^{n-1}v$. We have $\gamma(x) \in E(Q)$, $\alpha(x) = e$ and $\alpha(y) = es$. Let $f = \gamma(x) \in E(Q)$ and $q = \gamma(y)$. Since $\alpha = \beta \circ \gamma$, we have $\beta(f) = e$ and $\beta(q) = es$. Pick $r \in Q$ such that $\beta(r)=t$ (recall that $\beta$ is surjective). It suffices to show that (with~$\omega=\omega(Q)$):
  \begin{equation} \label{eq:bpolcapolaux}
    (fqfrf)^{\omega+1}=(fqfrf)^\omega frf (fqfrf)^\omega.
  \end{equation}
  Indeed, $\beta(fqfrf)=eesete=esete$. In addition, for all $p\in Q$, the element $\beta(p^{\omega(Q)})$ is the idempotent power of $\beta(p)$ in $M$.
  Therefore, applying $\beta$ to both members of \eqref{eq:bpolcapolaux} yields $(esete)^{\omega+1} = (esete)^{\omega}ete(esete)^{\omega}$, which
  gives \eqref{eq:bpolcapol}, since $e$ is idempotent.

  We prove both inequalities between the two sides of~\eqref{eq:bpolcapolaux}. Since $\eta(x) = \eta(y)$, the choice of $\eta$ implies that $(\gamma(x),\gamma(y))=(f,q)$ is a "\Cs-pair" for $\gamma$. Since $\gamma$ is a \pol\Cs-morphism, this yields $f^{\omega+1} \leq f^\omega qf^\omega$ by \autoref{thm:polcar}, \emph{i.e.}, $f\leq fqf$ as $f\in E(Q)$. Hence, $frf \leq fqfrf$~and:
  \[
    (fqfrf)^\omega frf (fqfrf)^\omega \leq (fqfrf)^{\omega+1}.
  \]
  For the converse inequality, since $(f,q)$ is a "\Cs-pair" for $\gamma$ and \Cs is a "\vari", $(q,f)$ is also a "\Cs-pair" for $\gamma$. By \autoref{cor:pairmult}, $(fqfrf,fffrf)=(fqfrf,frf)$ is a "\Cs-pair" for $\gamma$ as well. Again, since $\gamma$ is a \pol\Cs-morphism, \autoref{thm:polcar} yields the following inequality:
  \[
    (fqfrf)^{\omega+1} \leq (fqfrf)^\omega frf (fqfrf)^\omega.
  \]
  Altogether, we obtain the equality $(fqfrf)^{\omega+1} = (fqfrf)^\omega frf (fqfrf)^\omega$, as desired.
\end{proof}

We now establish the second property satisfied by \bpol\Cs-morphisms, based on "\Cs-swaps".

\begin{proposition}\label{prop:genswap}
  Let \Cs be a "\vari" and $\alpha: A^* \to M$ be a \bpol\Cs-morphism. Then, $\alpha$ satisfies the following equation:
  \begin{equation} \label{eq:genswap}
    \begin{array}{c}
      (eqfre)^\omega (esfte)^\omega = (eqfre)^\omega qft (esfte)^\omega \\
      \text{for all "\Cs-swaps" $(q,r,s,t,e,f) \in M^6$ such that $e,f \in  E(M)$}.\tag{\tagBPtwo}
    \end{array}
  \end{equation}
\end{proposition}

\begin{proof}
  We reuse the morphisms of \autoref{fig:morph}: by \autoref{thm:polc}, \pol\Cs is a "\pvari". \autoref{lem:bpolm} yields a \pol\Cs-morphism $\gamma: A^* \to (Q,\leq)$ and a morphism $\beta: Q \to M$ such that $\alpha = \beta \circ \gamma$. Moreover, \autoref{lem:pairmor} yields a "\Cs-morphism" $\eta: A^*\to N$ such that the "$\eta$-pairs" for $\gamma$ are exactly the "\Cs-pairs" for $\gamma$. Let $n = \omega(M) \times \omega(N) \times \omega(Q)$.

  We now prove that $\alpha$ satisfies~\eqref{eq:genswap}. We fix a "\Cs-swap" $(q,r,s,t,e,f) \in M^6$ with $e,f \in E(M)$. We have to prove that $(eqfre)^\omega (esfte)^\omega = (eqfre)^\omega qft (esfte)^\omega$.

  Since $\eta$ is a "\Cs-morphism", the definition of a "\Cs-swap" yields words $u_z \in \alpha\inv(z)$ for every $z \in \{r,e,s,q,f,t\}$ with $\eta(u_e),\eta(u_f) \in E(N)$, $\eta(u_ru_eu_s) = \eta(u_f)$ and $\eta(u_qu_fu_t) = \eta(u_e)$. Let $y_e = u_e^n$ and $y_f=u_f^n$. By definition, we have $\gamma(y_e),\gamma(y_f)\in E(Q)$, $\alpha(y_e) = e$ and $\alpha(y_f) = f$. Finally, since $\eta(u_e), \eta(u_f) \in E(N)$, we also know that $\eta(y_e) = \eta(u_e)$ and $\eta(y_f) = \eta(u_f)$. In particular, we get $\eta(u_ry_eu_s) = \eta(y_f)$ and $\eta(u_qy_fu_t) = \eta(y_e)$. Let
  \[
    x  =  (y_eu_qy_fu_ry_e)^n (y_eu_sy_fu_ty_e)^n \quad \text{and} \quad y = (y_eu_qy_fu_ry_e)^n u_qy_fu_t (y_eu_sy_fu_ty_e)^n.
  \]
  We prove $\gamma(x)\leq\gamma(y)$ and $\gamma(y)\leq\gamma(x)$. Since $\alpha=\beta\circ\gamma$, this will imply that $\alpha(x) = \alpha(y)$, which says exactly that $(eqfre)^\omega (esfte)^\omega = (eqfre)^\omega qft (esfte)^\omega$, completing the proof.

  We first prove $\gamma(x)\leq\gamma(y)$. Let $\hat{e} = \gamma(y_e)$, $\hat{f} = \gamma(y_f)$, $\hat{q} = \gamma(u_q)$, $\hat{r} = \gamma(u_r)$, $\hat{s} = \gamma(u_s)$ and $\hat{t} = \gamma(u_t)$. Since $\eta(y_e) = \eta(u_qy_fu_t)$, we know that $(\hat{e},\hat{q}\hat{f}\hat{t})$ is a "\Cs-pair" for $\gamma$ by choice of~$\eta$.  Hence, since $\gamma$ is a \pol\Cs-morphism and $\hat{e}\in E(Q)$,  \autoref{thm:polcar} yields $\hat{e} \leq \hat{e}\hat{q}\hat{f}\hat{t}\hat{e}$. Multiplying this inequality by $(\hat{e}\hat{q}\hat{f}\hat{r}\hat{e})^n$ on the left and by $(\hat{e}\hat{s}\hat{f}\hat{t}\hat{e})^n$ on the right yields:
  \[
    (\hat{e}\hat{q}\hat{f}\hat{r}\hat{e})^n(\hat{e}\hat{s}\hat{f}\hat{t}\hat{e})^n \leq (\hat{e}\hat{q}\hat{f}\hat{r}\hat{e})^n \hat{q}\hat{f}\hat{t}(\hat{e}\hat{s}\hat{f}\hat{t}\hat{e})^n.
  \]
  This means exactly that $\gamma(x) \leq \gamma(y)$.

  For the converse inequality, we use $\eta(u_ry_eu_s) = \eta(y_f)$ and $\eta(u_qy_fu_t) = \eta(y_e)$. Since $\eta(y_e)$ and $\eta(y_f)$ are idempotent, we obtain $\eta(y_e)=\eta(y_eu_qy_fu_ty_e)$ and $\eta(y_f)=\eta(y_fu_ry_eu_sy_f)$. We get $\eta(y_e)= \eta(y_eu_qy_fu_ry_e)\cdot \eta(y_e)\cdot \eta(y_eu_sy_fu_ty_e)$, by expanding $\eta(y_f)$ in the above expression of $\eta(y_e)$ and by using idempotency of $\eta(y_e)$.
  Iterating this equality $n-1$ times, we obtain:
  \[
    \eta(y_f) = \eta(u_ry_e \cdot y_e\cdot y_eu_s) = \eta(u_ry_e(y_e u_qy_fu_ry_e)^{n-1}(y_eu_sy_fu_ty_e)^{n-1}y_eu_s).
  \]
  By choice of $\eta$, this implies that  $(\hat{f},\hat{r}\hat{e}(\hat{e}\hat{q}\hat{f}\hat{r}\hat{e})^{n-1}(\hat{e}\hat{s}\hat{f}\hat{t}\hat{e})^{n-1}\hat{e}\hat{s})$ is a "\Cs-pair" for $\gamma$.  Since $\gamma$ is a \pol\Cs-morphism and $\hat{f} \in E(Q)$, we can again apply \autoref{thm:polcar}, which yields the inequality $\hat{f} \leq \hat{f}\hat{r}\hat{e}(\hat{e}\hat{q}\hat{f}\hat{r}\hat{e})^{n-1}(\hat{e}\hat{s}\hat{f}\hat{t}\hat{e})^{n-1}\hat{e}\hat{s}\hat{f}$. We may now multiply it by $(\hat{e}\hat{q}\hat{f}\hat{r}\hat{e})^n\hat{e}\hat{q}$ on the left and $\hat{t}\hat{e}(\hat{e}\hat{s}\hat{f}\hat{t}\hat{e})^n$ on the right. Since $n$ is a multiple of $\omega(Q)$, this yields
  \[
    (\hat{e}\hat{q}\hat{f}\hat{r}\hat{e})^n \hat{q}\hat{f}\hat{t}(\hat{e}\hat{s}\hat{f}\hat{t}\hat{e})^n \leq (\hat{e}\hat{q}\hat{f}\hat{r}\hat{e})^n(\hat{e}\hat{s}\hat{f}\hat{t}\hat{e})^n.
  \]
  Hence, $\gamma(y) \leq \gamma(x)$. This completes the proof.
\end{proof}

\section{Outline for the sufficiency proof}
\label{sec:outline}
We turn to the other direction of \autoref{thm:cargen}: Equations \eqref{eq:bpolcapol} and \eqref{eq:genswap} \emph{suffice} for a surjective morphism to be a "\bpol\Cs-morphism". The proof of this direction is much more difficult than that of necessity. It spans the next two sections. Here, we give a high-level overview of the proof. \autoref{sec:polcov} develops a central tool used in \autoref{sec:bpolgen}: it makes it possible to build \pol\Cs-covers of a language that are fine enough with respect to some morphism.

\smallskip
The high-level idea in the proof of \autoref{thm:cargen} is to build a ``fine enough'' \bpol\Cs-cover of $A^*$. More precisely, this \bpol\Cs-cover of $A^*$ should saturate all languages recognized by~$\alpha$. That is, each preimage $\alpha\inv(s)$ must be a union of languages from this cover (so that $\alpha\inv(s)$ belongs to \bpol\Cs, \mbox{since \bpol\Cs is closed under~union}).

\smallskip To this end, we consider an auxiliary "\Cs-morphism" $\eta:A^*\to N$ computing the "\Cs-pairs" and the "\Cs-swaps" for $\alpha$, in the sense of \AutoRefs{lem:pairmor,lem:witness}. Instead of covering $A^*$ as a whole, we may cover the sets $\eta^{-1}(d)$, as they form a partition of~$A^*$. Using $\eta$ gives us more information: for instance, if $u,v\in \eta^{-1}(d)$, then $(\alpha(u),\alpha(v))$ forms a "\Cs-pair" by choice of $\eta$. The key result, \autoref{prop:cbpol:genmain}, states that for each $d\in N$, one can build a \bpol\Cs-cover of the language $\eta^{-1}(d)$, and that this cover is fine enough with respect to~$\alpha$. With the appropriate notion of ``fine enough'’, the difficult direction of \autoref{thm:cargen} follows directly from \autoref{prop:cbpol:genmain}.

\smallskip A natural way to prove \autoref{prop:cbpol:genmain} is to consider the \Jrel-class of $d$ and to use induction on the \Jrel-order of~$N$, starting from the topmost \Jrel-classes: when treating a \Jrel-class $J$, words whose image is strictly above~$J$ are assumed to be already treated. The difficulty in carrying out this induction is that \bpol\Cs is not closed under concatenation, in general. Our only tool for building \bpol\Cs-covers of concatenations is the weak principle of \AutoRefs{lem:bpconcat,lem:bpconcatm}: a product of \pol\Cs-languages, each of which already has a \bpol\Cs-cover, inherits a \bpol\Cs-cover built from the covers of the factors. Thus, in order to build the desired \bpol\Cs-cover of $\eta^{-1}(d)$ inductively, a proof strategy is to cover it by finitely many such products whose factors belong to \pol\Cs and can themselves be \bpol\Cs-covered. The main statements of \autoref{sec:polcov}, \autoref{prop:polcov:core} and \autoref{cor:polcov:covmaxj}, are a first step in this direction: they build \pol\Cs-covers~of~$\eta^{-1}(J)$.

\smallskip To apply \autoref{prop:polcov:core} when $J$ is not maximal, we use the fact that every word of $\eta^{-1}(J)$ splits into consecutive blocks, each of which ``drops'' into~$J$ from strictly higher \Jrel-classes (this is \autoref{lem:polcov:flang}, which is folklore). Therefore, blocks of this kind are amenable to induction. However, a word may contain arbitrarily many blocks, making this first attempt fail. To fix this, we use another standard technique: long sequences of blocks inside a $J$-class must repeat. By a pigeonhole argument, a long stretch can be grouped so that its image is an idempotent $e\in J$, and that stretch can then be replaced by the whole language $\eta^{-1}(e)$, which belongs to \Cs. One ends up with finitely many languages of the form $K_0 \,\eta^{-1}(e_1)\,K_1\cdots \eta^{-1}(e_{n})\, K_n$, where the $K_i$ are products of boundedly many blocks and the $e_i$ are idempotents of $J$.

\smallskip
Replacing a stretch by $\eta^{-1}(e)$ forgets everything about it except its $\eta$-image. In particular, the words of $\eta^{-1}(e)$ may have arbitrary images under $\alpha$. To retain some information about $\alpha$, we attach to each such slot an idempotent $g \in M$, which we call a \emph{guard}. The guard is the $\alpha$-image of a word whose $\eta$-image is $e$ (the idempotent power of the repeated stretch), and it is absorbed by the neighboring factors: if $s$ and $s'$ are the $\alpha$-images of the factors immediately to the left and right of the slot, then $sg = s$ and $gs' = s'$. The guard does not constrain the words filling the slot. Its role appears in \autoref{sec:bpolgen}: there, $\eta$ computes the "\Cs-pairs", so every word $v$ filling the slot yields a "\Cs-pair" $(g, \alpha(v))$, which allows us to use \eqref{eq:bpolcapol} to control $\alpha(v)$ in context.

\smallskip
\autoref{prop:polcov:core} formalizes this construction. Note that the $\eta$-images of the factors $\eta^{-1}(e_i)$ lie in $J$, so we will need a separate argument for them in~\autoref{sec:bpolgen}.
Finally, \autoref{cor:polcov:covmaxj} simplifies the construction when the \Jrel-class $J$ is \Jord-maximal (\emph{i.e.}, contains $1_N$): the covering languages reduce to the form $L a_1 L \cdots a_n L$ with~$L=\eta^{-1}(1_N)$.

\section{\texorpdfstring{Construction of \pol\Cs-covers}{Construction of Pol(C)-covers}}
\label{sec:polcov}
\subsection{\texorpdfstring{Construction of \pol\bCs-covers: general setting}{Construction of Pol(C)-covers: general setting}}
\label{sec:polcov-outline}

In this part, we present the announced construction of \pol\Cs-covers.

\smallskip\noindent
\textbf{Pointed covers.} As this is more convenient, the construction actually builds \emph{pointed} covers. Consider two morphisms $\eta: A^* \to N$ and $\alpha: A^*\to M$. An \emph{$(\eta,\alpha)$-pointed set} is a \emph{finite} set $\Kb \subseteq N \times M \times 2^{A^*}$. That is, $\Kb$ contains finitely many triples $(t,s,K)$ where $t \in N$, $s \in M$ and $K \subseteq A^*$ is a language. Moreover, if $L \subseteq A^*$ is a language, we say that \Kb is an $(\eta,\alpha)$-pointed cover of $L$ to indicate that for every $w \in L$, there exists $(t,s,K) \in \Kb$ such that $\eta(w)=t$, $\alpha(w)=s$ and $w \in K$. Finally, given a class \Ds, we say that \Kb is an $(\eta,\alpha)$-pointed {\Ds}-cover of $L$ if, in addition, $K \in {\Ds}$ for every triple $(t,s,K) \in \Kb$.

\begin{remark}
  Pointed covers are merely a way to encode several covers into a single object. Indeed, $\Kb \subseteq N \times M \times 2^{A^*}$ is an $(\eta,\alpha)$-pointed cover of $L$ if and only if for every $t \in N$ and $s \in M$, the set $\{K \mid (t,s,K) \in \Kb\}$ is a cover of $\eta\inv(t) \cap \alpha\inv(s)\cap L$.
\end{remark}

\noindent
\textbf{Using the construction.}  Consider a "\vari" \Cs and two morphisms $\eta: A^*\to N$ and $\alpha: A^*\to M$. Our goal is to construct ``fine enough'' $(\eta,\alpha)$-pointed \pol\Cs-covers.

\smallskip We will use this construction in \autoref{sec:bpolgen} when proving \autoref{thm:cargen}. There, $\eta$ will be a "\Cs-morphism". It will recognize the languages in \Cs used in the marked products defining the \pol\Cs-languages within these $(\eta,\alpha)$-pointed \pol\Cs-covers. The construction targets languages of the form $\eta\inv(J)$, where $J$ ranges over \Jrel-classes of $N$: it builds $(\eta,\alpha)$-pointed \pol\Cs-covers of such languages only. In order to apply it to a specific \Jrel-class $J \subseteq N$, one needs two~objects:
\begin{itemize}
  \item A language $F \subseteq A^*$ such that $F \subseteq \eta\inv(J) \subseteq F^+$.
  \item An $(\eta,\alpha)$-pointed \pol\Cs-cover of $F$.
\end{itemize}
The construction then builds an $(\eta,\alpha)$-pointed \pol\Cs-cover of the language $\eta\inv(J)$ from that of $F$. If $J$ is the maximal \Jrel-class of $N$ (the one of the neutral element $1_N$), then the choice $F = \{\veps\} \cup \{a \in A \mid \eta(a) \Jrel 1_N\}$ guarantees that $F \subseteq \eta\inv(J) \subseteq F^+$. In this case, the construction can be significantly simplified, as shown in \autoref{sec:texorpdfstr-maxim-jr}. If~$J$ is \emph{not} the maximal \Jrel-class of $N$, we use the language $F$ given by the following standard lemma.

\begin{lemma} \label{lem:polcov:flang}
  Let $\eta: A^* \to N$ be a morphism into a finite monoid and let $J \subseteq N$ be a non-maximal \Jrel-class of $N$. Define $F\subseteq A^*$ as follows:
  \[
    F = \{w_1aw_2 \mid w_1,w_2 \in A^*,\ a \in A,\  J \Jords \eta(w_1),\   J \Jords \eta(w_2) \ \text{and}\  \eta(w_1aw_2) \in J\}.
  \]
  Then, we have $F \subseteq \eta\inv(J) \subseteq F^+$.
\end{lemma}

\begin{proof}
  Clearly, $F \subseteq \eta\inv(J)$. We prove that $\eta\inv(J) \subseteq F^+$. Pick $w \in \eta\inv(J)$, we show that $w \in F^+$. By definition, we have $\eta(w)\in J$. Consider the shortest prefix of $w$ whose image falls in $J$. Since $J$ is non-maximal, we have $\eta(\veps) = 1_N \not\in J$. Hence, this prefix is nonempty. Denote it by~$w_1a_1$ with $w_1\in A^*$ and $a_1\in A$. We obtain $w'\in A^*$ such that $w = w_1a_1w'$, $J \Jords \eta(w_1)$, $J \Jord \eta(w')$ and $\eta(w_1a_1) \in J$. If $\eta(w') \in J$, then $w'$ can be decomposed in the same way. Repeating the process, we get $w = w_1a_1w_2a_2 \cdots w_na_nw_{n+1}$ for some $n \geq 1$ such that $J \Jords \eta(w_i)$ for $1 \leq i \leq n+1$, $\eta(w_ia_i) \in J$ for $1 \leq i \leq n$, and $\eta(w_na_nw_{n+1}) \in J$. The definition of $F$ yields $w_ia_i = w_ia_i\veps \in F$ if $1 \leq i \leq n-1$ and $w_na_nw_{n+1} \in F$, so~$w \in F^+$.
\end{proof}

\subsection{Main construction}
\label{sec:main-construction}

\newcommand{\uclossub}[1]{\ensuremath{\mathord{{\uparrow}_{\!#1}}\,}\xspace}
\newcommand{\projpar}[2]{\ensuremath{[#2]_{#1}}\xspace}
\newcommand{\projm}[1]{\projpar{M}{#1}}
\newcommand{\projn}[1]{\projpar{N}{#1}}
\newcommand{\projt}[1]{\projpar{T}{#1}}
\newcommand{\projq}[1]{\projpar{Q}{#1}}
\newcommand{\projs}[1]{\projpar{*}{#1}}
\newcommand{\projr}[1]{\ensuremath{[#1]}\xspace}

\newcommand{\w}[1][w]{\ensuremath{\mathbf{#1}\xspace}}

\leavevmode\hbox{  }\\[1ex]
\noindent
\textbf{Patterns.} We first describe the languages used in our pointed covers. Let $\eta: A^* \to N$ and $\alpha:A^* \to M$ be morphisms and \Wb be an $(\eta,\alpha)$-pointed set of languages (in \autoref{sec:bpolgen}, \Wb will be the $(\eta,\alpha)$-pointed \pol\Cs-cover of~$F$ as defined above: $F\subseteq\eta\inv(J)\subseteq F^+$). Since \Wb is finite, we may use it as an alphabet and consider words in $\Wb^*$.

\smallskip We define three ``projection'' morphisms:
\begin{itemize}[leftmargin=1cm]
  \item Let $\projn{\cdot}: \Wb^* \to N$ be the morphism defined by $\projn{(t,s,K)} = t$ for all $(t,s,K)\! \in\! \Wb$.
  \item Let $\projm{\cdot}: \Wb^* \to M$ be the morphism defined by $\projm{(t,s,K)} = s$ for all $(t,s,K)\! \in\! \Wb$.
  \item Observe that $(2^{A^*},{\cdot},\{\veps\})$ is a monoid (its product is language concatenation and its identity is the singleton language $\{\veps\}$). We define $\projs{\cdot} : \Wb^*\to 2^{A^*}$ as the morphism given by $\projs{(t,s,K)} = K$ for every $(t,s,K) \in \Wb$.
\end{itemize}
For every integer $n \in \nat$, a \emph{$\Wb$-pattern of length $n$} is a tuple $\bar{p}=(\w_0,e_1,\dots,\w_{n-1},e_n,\w_{n})$ that belongs to $\Wb^+ \times(E(N) \times \Wb^+)^n$ and satisfies the following two conditions:
\begin{enumerate}[labelindent=\parindent,leftmargin=*,label=(p\,\arabic*),ref=(p\,\arabic*)]
  \item\label{itm:polcov:pat2} $e_i \Jrel \projn{\w_j} \Jrel \projn{\w_0 \cdots \w_{n}}$ for $1 \leq i \leq n$ and $0 \leq j \leq n$.
  \item\label{itm:polcov:pat3} $\projn{\w_{i-1}}e_i = \projn{\w_{i-1}}$ and $e_i\projn{\w_i} = \projn{\w_i}$ for $1 \leq i \leq n$.
\end{enumerate}
Given a \Wb-pattern $\bar{p} = (\w_0,e_1,\dots,\w_{n-1},e_n,\w_n)$, note that the $\w_i$'s are nonempty words whose letters are triples in $N\times M\times 2^{A^*}$. We then let $\pi(\bar{p}) = \w_0\cdots \w_n \in \Wb^+$. Moreover, we associate with $\bar p$ the following language $\uclossub{\eta} \bar{p}\subseteq A^*$. If $n = 0$, then we let $\uclossub{\eta} \bar{p}  = \projs{\w_0}$. Otherwise, we define $\uclossub{\eta}\bar p$ as the following language of $A^*$:
\[
  \uclossub{\eta} \bar{p} = \projs{\w_0}\ \eta\inv(e_1)\ \cdots\ \projs{\w_{n-1}}\ \eta\inv(e_n)\ \projs{\w_n}.
\]

\begin{remark}
  Let \Cs be any "\pvari". If $\eta$ is a "\Cs-morphism" and \Wb is an $(\eta,\alpha)$-pointed \pol\Cs-cover, then we have $\uclossub{\eta} \bar{p} \in \pol\Cs$ for every \Wb-pattern $\bar{p}$. Indeed, $\uclossub{\eta} \bar{p}$ is defined as the concatenation product of several languages, all of which belong to \pol\Cs.
\end{remark}

\begin{remark}
  For readability, given a \Wb-pattern $\bar{p}$, we shall often write $\projn{\bar{p}}$ for $\projn{\pi(\bar{p})}$, $\projm{\bar{p}}$ for $\projm{\pi(\bar{p})}$ and $\projs{\bar{p}}$ for $\projs{\pi(\bar{p})}$.
\end{remark}

The construction produces pointed covers whose languages are all of the form $\uclossub{\eta} \bar{p}$ for some \Wb-pattern $\bar{p}$. Moreover, such \Wb-patterns are special: they are \emph{guarded} by an additional morphism of our choice, in the sense that we explain now.

\medskip
\noindent
\textbf{Guarded patterns.} Let $\eta: A^* \to N$ and $\alpha:A^* \to M$ be  two morphisms and \Wb be an $(\eta,\alpha)$-pointed set of languages. We say that a \Wb-pattern $\bar{p} = (\w_0,e_1,\dots,\w_{n-1},e_n,\w_n)$ is \emph{guarded} if for every index $i$ with $1\leq i \leq n$, there exists a nonempty word $\w[u]_i \in \Wb^+$, called the \emph{guarding word for $e_i$}, satisfying:
\begin{enumerate}[labelindent=\parindent,leftmargin=*,label=(g\,\arabic*),ref=(g\,\arabic*)]
  \item\label{itm:patguard1} $\projn{\w[u]_i} = e_i$,
  \item\label{itm:patguard2} $\projm{\w[u]_i}$ is an idempotent $g_i \in E(M)$,
  \item\label{itm:patguard3} $\projm{\w_{i-1}}g_i = \projm{\w_{i-1}}$ and $g_i\projm{\w_i} = \projm{\w_i}$.
\end{enumerate}
We now present the construction itself.

\begin{proposition} \label{prop:polcov:core}
  Let $\eta: A^*\to N$ and $\alpha: A^*\to M$ be morphisms. Let $J \subseteq N$ be a \Jrel-class, $F \subseteq A^*$ such that $F \subseteq \eta\inv(J) \subseteq F^+$ and \Wb be an $(\eta,\alpha)$-pointed cover of $F$. Then, there exists an $(\eta,\alpha)$-pointed cover \Kb of $\eta\inv(J)$ such that for every $(t,s,K) \in \Kb$, there exists a guarded \Wb-pattern $\bar{p}$ such that $\projn{\bar{p}} = t$, $\projm{\bar{p}} = s$  and $K = \uclossub{\eta} \bar{p}$.
\end{proposition}

\begin{proof}
  \newcommand\Q{\ensuremath{\textup{Pat}_{2k}}\xspace}
  \newcommand\R{\ensuremath{\textup{Pat}^k_{2k}}\xspace}
  We work with a property slightly different from the one in the statement. We associate with $\bar{p}$ an alternative language $\uclos \bar{p}$. It will be easier to manipulate than $\uclossub{\eta} \bar{p}$. First, we define a new morphism $\projr{\cdot}: \Wb^*\to 2^{A^*}$: for $(t,s,K) \in \Wb$, we let $\projr{(t,s,K)} = K \cap \eta\inv(t)$. For a pattern~$\bar{p}$, we also write $\projr{\bar{p}}$ for $\projr{\pi(\bar{p})}$. The next fact follows from the~definitions.
  
  \begin{fact} \label{fct:polcov:alt}
    Let $\w \in \Wb^+$. We have $\projr{\w} \subseteq \projs{\w} \cap \eta\inv(\projn{\w})$.
  \end{fact}
  
  Let $\bar{p} = (\w_0,e_1,\dots,\w_{n-1},e_n,\w_n)$ be a \Wb-pattern. We define $\uclos \bar{p} \subseteq A^*$ as follows:
  \[
    \uclos \bar{p} = \projr{\w_0} (\eta\inv(e_1) \cup \{\veps\})\ \cdots\ \projr{\w_{n-1}}(\eta\inv(e_n) \cup \{\veps\})\projr{\w_n}.
  \]
  We connect this notion to the original languages $\uclossub{\eta} \bar{p}$ through the following fact.
  
  \begin{fact} \label{fct:polcov:concpat}
    Let $\bar{p}$ be a guarded \Wb-pattern. There exist finitely many guarded \Wb-patterns $\bar{p}_1,\dots,\bar{p}_k$ such that $\pi(\bar{p}_i) = \pi(\bar{p})$ for every $i \leq k$ and $\uclos \bar{p} \subseteq \bigcup_{1 \leq i \leq k} \uclossub{\eta} \bar{p}_i$.
  \end{fact}
  
  \begin{proof}
    We write $\bar{p} = (\w_0,e_1,\dots,\w_{n-1},e_n,\w_n)$. If $n = 0$, then $\uclos \bar{p} =\projr{\w_0} \subseteq \projs{\w_0} = \uclossub{\eta} \bar{p}$ by \autoref{fct:polcov:alt}. Hence, it suffices to choose $k = 1$ and $\bar{p}_1 = \bar{p}$. Assume now that $n \geq 1$. Let $I \subseteq \{1,\dots,n\}$. We associate with $\bar{p}$ and $I$ a \Wb-pattern $\bar{p}_I$. Let $I = \{i_1,\dots,i_h\}$ with $i_1 < \cdots < i_h$ (intuitively, $I$ represents the set of positions where a nonempty factor of $\eta\inv(e_i)$ occurs). Let also $i_0 = 0$ and $i_{h+1} = n+1$. For every $j$ such that $1\leq j\leq h+1$, we let $\w[v]_j = \w_{i_{j-1}} \cdots \w_{i_j-1}$. The pattern $\bar{p}_I = (\w[v]_1,e_{i_1}, \dots,\w[v]_h,e_{i_h},\w[v]_{h+1})$ is a guarded $\Wb$-pattern such that $\pi(\bar{p}_I) = \pi(\bar{p})$. Since concatenation distributes over union, \autoref{fct:polcov:alt} implies that $\uclos \bar{p} \subseteq \bigcup_{I \subseteq \{1,\dots,n\}} \uclossub{\eta} \bar{p}_I$.
  \end{proof}

  For all $t \in J$ and $s \in M$, we now construct a set $P_{t,s}$ of guarded \Wb-patterns such that $\projn{\bar{p}} = t$, $\projm{\bar{p}} = s$ for all $\bar{p} \in P_{t,s}$ and $\{\uclos \bar{p} \mid \bar{p} \in P_{t,s}\}$ is a cover of $\eta\inv(t) \cap \alpha\inv(s)$. It will then be straightforward to use \autoref{fct:polcov:concpat} to construct a second set $P'_{t,s}$ of guarded \Wb-patterns such that $\projn{\bar{p}} = t$, $\projm{\bar{p}} = s$ for all $\bar{p} \in P'_{t,s}$ and $\{\uclossub{\eta} \bar{p} \mid \bar{p} \in P'_{t,s}\}$ is a cover of $\eta\inv(t) \cap \alpha\inv(s)$. The set
  \[
    \Kb = \{(t,s,\uclossub{\eta} \bar{p}) \mid t \in J, s \in M \text{ and } \bar{p} \in P'_{t,s}\}
  \]
  will then be the $(\eta,\alpha)$-pointed cover of $\eta\inv(J)$ described in \autoref{prop:polcov:core}.
  
  \medskip
  
  It remains to construct the sets $P_{t,s}$. We first identify a special \emph{infinite} set $\Q$ of \Wb-patterns. We will then define each set $P_{t,s}$ as a specific \emph{finite} subset of $\Q$. We let
  \[
    k = 1+|N \times M|^2.
  \]
  We let $\Q$ be the set of all guarded \Wb-patterns $(\w_0,e_1,\dots,\w_{n-1},e_n,\w_n)$ such that $|\w_i|\leq 2k$ for all $i\leq n$. We complete this definition with a first step towards the desired result: the \Wb-patterns in $\Q$ are sufficient to cover any language contained~in~$\eta\inv(J)$.
  
  \begin{lemma} \label{lem:polcov:wformed}
    Let $w \in \eta\inv(J)$. Then, there exists some \Wb-pattern $\bar{p} \in \Q$ such that $\eta(w) = \projn{\bar{p}}$, $\alpha(w) = \projm{\bar{p}}$, and $w \in \projr{\bar{p}}$.
  \end{lemma}
  
  \begin{proof}
    Let $\R$ be the set of all \Wb-patterns $\bar{p}=(\w_0,e_1,\dots,\w_{n-1},e_n,\w_n)$ of $\Q$ that also satisfy $|\w_n| \leq k$. By definition, $\R\subseteq \Q$. We prove a slightly stronger statement: for every $w\in\eta\inv(J)$, there exists $\bar{p} \in \R$ such that $\eta(w) = \projn{\bar{p}}$, $\alpha(w) = \projm{\bar{p}}$ and $w \in \projr{\bar{p}}$. Consider the morphism $\beta: \Wb^* \to N \times M$ defined by $\beta(\w) = (\projn{\w},\projm{\w})$ for all $\w \in \Wb^*$ and fix some $w\in\eta\inv(J)$.
    
    By hypothesis, $\eta\inv(J) \subseteq F^+$. Hence, there exist $w_1,\dots,w_\ell \in F$ such that $w = w_1 \cdots w_\ell$. Note that $\eta(w_i) \in J$ for $1 \leq i \leq \ell$ since $F \subseteq \eta\inv(J)$ by hypothesis. Moreover, since $\Wb$ is an $(\eta,\alpha)$-pointed cover of $F$, there exists $\w[a]_i=(t_i,s_i,K_i) \in \Wb$ such that $t_i = \eta(w_i)$, $s_i = \alpha(w_i)$ and $w_i \in K_i$.
    We proceed by induction on $\ell$ to exhibit $\bar{p} \in \R$ such that $\eta(w) = \projn{\bar{p}}$, $\alpha(w) = \projm{\bar{p}}$ and $w \in \projr{\bar{p}}$. If $\ell \leq k$, it suffices to choose $\bar{p} = (\w) \in \R$ where $\w = \w[a]_1 \cdots \w[a]_\ell$.

    Assume now that $\ell > k$. Since $k > |N \times M|^2$, the pigeonhole principle yields $i,j$ such that $\ell-k+1 \leq i<j\leq \ell$, $\beta(\w[a]_{\ell-k+1}\cdots \w[a]_i) = \beta(\w[a]_{\ell-k+1}\cdots \w[a]_j)$ and $\beta(\w[a]_{i+1}\cdots \w[a]_\ell)=\beta(\w[a]_{j+1}\cdots \w[a]_\ell)$. Let  $\w = \w[a]_1 \cdots \w[a]_\ell$, $\w' = \w[a]_1 \cdots \w[a]_{\ell-k}$, $\w[u]=\w[a]_{\ell-k+1} \cdots \w[a]_i$ and $\w[v] = \w[a]_{i+1} \cdots \w[a]_\ell$. Thus, $\w=\w'\w[u]\w[v]$, $|\w[u]|\leq k$ and $|\w[v]| \leq k$. We let $(e,g) = (\beta(\w[a]_{i+1} \cdots \w[a]_j))^{\omega(N\times M)} \in E(N \times M)$. Note that by choice of $i$ and $j$:
    \begin{equation}
      \label{eq:2}
      (e,g) = (\beta(\w[a]_{i+1} \cdots \w[a]_j))^\omega \implies \beta(\w[u])(e,g) = \beta(\w[u])\text{ and }(e,g)\beta(\w[v])=\beta(\w[v]).
    \end{equation}
    Let $w'=w_1 \cdots w_{\ell-k}$. Since $\eta(w)\Jord\eta(w')\Jord\eta(w_1)$, we have $\eta(w')\in J$. Since $\ell-k<\ell$, we can apply induction to $w'$. This yields a guarded \Wb-pattern $\bar{p}' = (\w_0,e_1,\dots,\w_{n-1},e_n,\w_n) \in \R$ such that $\eta(w') = \projn{\bar{p}'}$, $\alpha(w') = \projm{\bar{p}'}$ and~$w' \in \projr{\bar{p}'}$. We now define
    \[
      \bar{p} = (\w_0,\,e_1,\,\dots,\,\w_{n-1},\,e_n,\,\w_n\w[u],\,e,\,\w[v]).
    \]
    Let us check that $\bar{p}$ is a guarded \Wb-pattern. First, \ref{itm:polcov:pat2} holds because $\bar{p}'$ is a \Wb-pattern, $\projn{\w}\in J$ and $\projn{\w[a]_m}=\eta(w_m)\in J$ for all~$m$. Therefore, each $\w_m$ occurring in~$\bar p$ as well as $\w_n\w[u]$ and $\w[v]$ lie \Jrel-between $\projn{\w}$ and an element of $J$, and thus belong to~$J$. Similarly, $\projn{\w} = \projn{\bar p'}\projn{\w[u]}\, e\, \projn{\w[v]} \Jord e \Jord \projn{\w[a]_{i+1}}$.
    Properties \ref{itm:polcov:pat3} and~\ref{itm:patguard1}--\ref{itm:patguard3} come from the fact that $\bar{p}'$ is a guarded \Wb-pattern and from \eqref{eq:2}. For instance, the guarding word for each $e_i$ is inherited from the guarded \Wb-pattern~$\bar{p}'$, and the guarding word for $e$ is $(\w[a]_{i+1} \cdots \w[a]_j)^{\omega(N\times M)}$.

    Since $\pi(\bar p)=\pi(\bar p')\w [u]\mathbf v$ and $[\pi(\bar p')]_N=\projn{\w[w]'}$, we get $\projn{\bar p}=\projn{\w[w]'\w[u]\w[v]}=\projn{\w[w]}=\eta(w)$, and symmetrically $[\bar p]_M=\alpha(w)$. Moreover, recall that $w_m\in K_m\cap\eta^{-1}(t_m)=[\mathbf a_m]$ for every $m$. Hence $w_{\ell-k+1}\cdots w_i\in[\mathbf u]$ and $w_{i+1}\cdots w_\ell\in[\mathbf v]$, while $w'\in[\pi(\bar p')]$ by induction. This yields $w=w'\,(w_{\ell-k+1}\cdots w_i)\,(w_{i+1}\cdots w_\ell)\in [\pi(\bar p')][\mathbf u][\mathbf v]=[\pi(\bar p)]=[\bar p]$.
  \end{proof}

  Note that $\Q$ is infinite, as the length of the \Wb-patterns in $\Q$ is unbounded. We now show that it suffices to use \emph{finitely many} \Wb-patterns in $\Q$ to cover any language contained in $\eta\inv(J)$. Let $m = |N| \times |M|$ and $\ell = |E(N) \times E(M)| \times m$. In the following lemma, we show that the \Wb-patterns of length at~most $\ell$ in $\Q$ suffice.
  
  \begin{lemma} \label{lem:polcov:refine}
    For every $\bar{q} \in \Q$, there exists $\bar{p} \in \Q$ of length at most $\ell$ such that $\uclos \bar{q} \subseteq \uclos \bar{p}$, $\projn{\bar{p}} =\projn{\bar{q}}$ and $\projm{\bar{p}} =\projm{\bar{q}}$.
  \end{lemma}
  
  \begin{proof}
    Let $n$ be the length of $\bar{q}$. We write $\bar{q} = (\w_0,e_1,\dots,\w_{n-1},e_n,\w_n)$. If $n \leq \ell$, then it suffices to choose $\bar{p} = \bar{q}$. We now assume that $n > \ell$. We prove that there exists $\bar{r} \in \Q$ of length strictly smaller than $n$ and such that $\uclos \bar{q} \subseteq \uclos \bar{r}$, $\projn{\bar{r}} =\projn{\bar{q}}$ and $\projm{\bar{r}} =\projm{\bar{q}}$. One may then iterate the argument to get the desired \Wb-pattern $\bar{p} \in \Q$ of length at most $\ell$.
    
    Since $\bar{q}$ belongs to $\Q$, it is guarded. We get $\w[u]_1,\dots,\w[u]_n \in \Wb^+$ such that for $1 \leq i \leq n$, $\projn{\w[u]_i}=e_i$, $\projm{\w[u]_i} = g_i \in E(M)$, $\projm{\w_{i-1}}g_i = \projm{\w_{i-1}}$ and $g_i\projm{\w_i} = \projm{\w_i}$. Now, since  $n > \ell=|E(N) \times E(M)|\times m$, the pigeonhole principle gives $m+1$ indices $h_1<\cdots< h_{m+1} \leq n$ such that $e_{h_1} = \cdots = e_{h_{m+1}}$, and $\projm{\w[u]_{h_1}} = \cdots = \projm{\w[u]_{h_{m+1}}} \in E(M)$. Since $m = |N| \times |M|$, the pigeonhole principle again applies, yielding $i,j$ with $1 \leq i < j \leq m+1$ such that:
    \[
      \projn{\w_0\w_1 \cdots \w_{h_i-1}} = \projn{\w_0\w_1 \cdots \w_{h_j-1}} \quad \text{and} \quad \projm{\w_0\w_1 \cdots \w_{h_i-1}} = \projm{\w_0\w_1 \cdots \w_{h_j-1}}.
    \]
    We define
    \[
      \bar{r} = (\w_0,e_1,\w_1,e_2,\dots,\w_{h_{i-1}},e_{h_i},\w_{h_j},e_{h_j+1},\dots,e_n,\w_{n}).
    \]
    From $\projn{\w_0\w_1 \cdots \w_{h_i-1}} = \projn{\w_0\w_1 \cdots \w_{h_j-1}}$, $e_{h_i} = e_{h_j}$ and $\projm{\w[u]_{h_i}} = \projm{\w[u]_{h_j}}$ we deduce that $\bar{r}$ is a guarded \Wb-pattern in $\Q$. Moreover, $\projn{\bar{q}} = \projn{\bar{r}}$ and $\projm{\bar{q}} = \projm{\bar{r}}$. Furthermore, the length of $\bar{r}$ is strictly smaller than the length $n$ of $\bar{q}$ since $i < j$.
    
    Let us finally prove the inclusion $\uclos \bar{q} \subseteq \uclos \bar{r}$. Let $x \in \uclos \bar{q}$. By definition of $\bar{q}$, we have $x = x_0y_1 \cdots x_{n-1}y_nx_n$ with $x_d \in \projr{\w_d}$ for $0 \leq d \leq n$ and $y_d \in \eta\inv(e_d) \cup \{\veps\}$ for $1 \leq d \leq n$. Let $e = e_{h_i} = e_{h_j} \in E(N)$. We show that $y_{h_i}x_{h_i} \cdots y_{h_j-1}x_{h_j-1}y_{h_j} \in \eta\inv(e)$. By definition of~$\bar{r}$, this will imply our goal, $x \in \uclos \bar{r}$. \autoref{fct:polcov:alt} implies that $x_d \in \projr{\w_d} \subseteq \eta\inv(\projn{\w_d})$ for $0 \leq d \leq n$. Moreover, Condition~\ref{itm:polcov:pat3} in the definition of \Wb-patterns states that $\projn{\w_{d-1}}e_d = \projn{\w_{d-1}}$ and $e_d\projn{\w_{d}} = \projn{\w_{d}}$ for $1 \leq d \leq n$. Thus, $y_{h_i}x_{h_i} \cdots y_{h_j-1}x_{h_j-1}y_{h_j} \in \eta\inv(\projn{\w_{h_i} \cdots \w_{h_j-1}})$. Consequently, it now suffices to prove that $\projn{\w_{h_i} \cdots \w_{h_j-1}} = e$. Let $s = \projn{\w_0 \cdots \w_{h_i-1}}$ and $t = \projn{\w_{h_i} \cdots \w_{h_j-1}}$. By definition of $i$ and $j$, we have $st = s$. The definition of \Wb-patterns yields $s \Jrel e$, $se = s$ and $et = t$.  The fact that $se = s$  implies that $s \Lord e$ and we get $s \Lrel e$ from \autoref{lem:jlr}. This yields $s' \in N$ such that $s's = e$. We get $t = et = s'st = s's = e$, as desired.
  \end{proof}
  
  We are ready to complete the proof of \autoref{prop:polcov:core}. Let $t \in J$ and $s \in M$. We construct the desired set $P_{t,s}$ of guarded \Wb-patterns. Let $P_{t,s} \subseteq \Q$ be the set of all \Wb-patterns $\bar{p} \in \Q$ of length at most $\ell$ that satisfy $\projn{\bar{p}} = t$ and $\projm{\bar{p}} = s$. Since the length of the words occurring in a \Wb-pattern of $\Q$ is bounded, there are only finitely many \Wb-patterns of a given length in $\Q$. Hence, $P_{t,s}$ is a finite set. It remains to prove that $\{\uclos \bar{p} \mid \bar{p} \in P_{t,s}\}$ is a cover of $\eta\inv(t) \cap \alpha\inv(s)$. Fix a word $x \in \eta\inv(t) \cap \alpha\inv(s)$. We exhibit $\bar{p} \in P_{t,s}$ such that $x \in \uclos \bar{p}$. Since $t \in J$ by hypothesis, \autoref{lem:polcov:wformed} yields $\bar{q} \in \Q$ such that $\projn{\bar{q}} = \eta(x) = t$, $\projm{\bar{q}} = \alpha(x) = s$ and $x \in \projr{\bar{q}}$.
  Moreover, we have $\projr{\bar{q}}\subseteq \uclos{\bar{q}}$ (it suffices to choose $\veps$ in each slot), and therefore, $x\in \uclos{\bar{q}}$.
  Moreover, \autoref{lem:polcov:refine} yields $\bar{p} \in \Q$ of length at most $\ell$ such that $\uclos \bar{q} \subseteq \uclos \bar{p}$, $\projn{\bar{p}} =\projn{\bar{q}} = t$ and $\projm{\bar{p}} =\projm{\bar{q}} = s$. By definition, we have $\bar{p} \in P_{t,s}$. Since $\uclos \bar{q} \subseteq \uclos \bar{p}$, we get $x \in \uclos \bar{p}$, concluding the argument.
\end{proof}

\subsection{\texorpdfstring{Simplified construction for the maximal \bJrel-class}{Simplified construction for the maximal J-class}}
\label{sec:texorpdfstr-maxim-jr}

We present a simpler construction when the \Jrel-class $J$ is maximal. Consider a language $L \subseteq A^*$ and a word $v=a_1\cdots a_n$ ($a_i\in A$). We associate with $L$ and $v$ a language $\uclossub{L} v \subseteq A^*$. If $v = \veps$, then we let $\uclossub{L} v = L$. Otherwise,
\[
  \uclossub{L} v = La_1L \cdots a_nL.
\]
We have the following corollary of \autoref{prop:polcov:core}.

\begin{corollary}\label{cor:polcov:covmaxj}
  Let $\eta: A^*\to N$ and $\alpha: A^*\to M$ be two morphisms. Let $J \subseteq N$ be the \Jrel-class of $1_N$ and let $L = \eta\inv(1_N)$. There exists an $(\eta,\alpha)$-pointed cover \Kb of $\eta\inv(J)$ such that for every $(t,s,K) \in \Kb$, there exists $v \in A^*$ such that $\eta(v) = t$, $\alpha(v)= s$  and $K = \uclossub{L} v$.
\end{corollary}

\begin{proof}
  Let $F = \{\veps\} \cup \{a \in A \mid \eta(a) \Jrel 1_N\}$. Consider the following $(\eta,\alpha)$-pointed set \Wb:
  \[
    \Wb = \{(1_N,1_M,L)\} \cup \{(\eta(a),\alpha(a),LaL) \mid a \in A \text{ and } \eta(a) \Jrel 1_N\}.
  \]
  We define a morphism $\tau: \Wb^* \to A^*$ by $\tau((1_N,1_M,L)) = \veps$ and $\tau((\eta(a),\alpha(a),LaL)) = a$ for every $a \in A$ such that $\eta(a) \Jrel 1_N$.
  
  Since $L = \eta\inv(1_N)$, we have $\veps \in L$ and by definition, \Wb is an $(\eta,\alpha)$-pointed cover of~$F$. We apply \autoref{prop:polcov:core}.
This yields an $(\eta,\alpha)$-pointed cover \Kb of $\eta\inv(J)$ such that for every $(t,s,K) \in \Kb$, there exists a \Wb-pattern $\bar{p}$ such that $\projn{\bar{p}} = t$, $\projm{\bar{p}} = s$  and $K = \uclossub{\eta} \bar{p}$. We may assume without loss of generality that $t \in J$ for every $(t,s,K) \in \Kb$ (triples that do not satisfy this property do not participate in the cover of $\eta\inv(J)$ and can be removed).
  
  It remains to prove that if $(t,s,K) \in \Kb$, there exists $v \in A^*$ such that $\eta(v) = t$, $\alpha(v)= s$  and $K = \uclossub{L} v$. By hypothesis, there exists a \Wb-pattern $\bar{p}$ such that $\projn{\bar{p}} = t$, $\projm{\bar{p}} = s$  and $K = \uclossub{\eta} \bar{p}$. Let $\bar{p} = (\w_0,e_1,\dots,\w_{n-1},e_n,\w_n)$. Since $t \in J$ and~$J$ is the maximal \Jrel-class of $N$ (which implies that the only idempotent in $J$ is $1_N$), we have $e_1 = \cdots = e_n = 1_N$. In particular $\eta\inv(e_i) = L$ for every $i \leq n$. Let $v = \tau(\pi(\bar{p})) = \tau(\w_0 \cdots \w_n)$.  Clearly, we have $\eta(v) = \projn{\bar{p}} = t$, $\alpha(v)= s$. Since $L=\eta\inv(1_N)$, we get $LL=L$, which yields $\uclossub{\eta} \bar{p} = \uclossub{L} v$, completing the~proof.
\end{proof}

\section{\texorpdfstring{General characterization of \bpol\Cs}{General characterization of BPol(C)}}
\label{sec:bpolgen}
In this section, we complete the proof of \autoref{thm:cargen}, which characterizes \bpol\Cs for a "\vari"~\Cs.
We have already proved in \AutoRefs{prop:bpolcapol,prop:genswap} that \eqref{eq:bpolcapol} and \eqref{eq:genswap} are satisfied by every "\bpol\Cs-morphism". We now prove that they are sufficient: every surjective morphism that satisfies both of them is a "\bpol\Cs-morphism". The proof spans the whole section. We start by reformulating~\eqref{eq:bpolcapol}.

\subsection{\texorpdfstring{An alternative formulation of~\beqref{eq:bpolcapol}}{An alternative formulation of (BP1)}}

We start with a reformulation of~\eqref{eq:bpolcapol} that uses \pol\Cs-pairs instead of "\Cs-pairs". This will be more convenient in our proofs.

\begin{proposition}\label{lem:eqformu}
  Let \Cs be a "\vari" and let $\alpha: A^* \to M$ be a surjective morphism. Then, $\alpha$ satisfies~\eqref{eq:bpolcapol} if and only if it satisfies the following property:
  \begin{equation} \label{eq:capolcp}
    s^{\omega+1} = s^\omega t s^\omega \text{ for all \pol\Cs-pairs $(t,s)$ for $\alpha$}.\tag{\tagBPonePrime}
  \end{equation}
\end{proposition}

\noindent Note that, in \autoref{eq:capolcp}, the element raised to the power $\omega$ is the \emph{second} component of the pair, whereas in \eqref{eq:bpolcapol}, the idempotent $e$ is the \emph{first}.

\smallskip
Before proving \autoref{lem:eqformu}, we introduce a technical tool: we overapproximate the \pol\Cs-pairs for $\alpha$ using a preorder. Let $\preceq$ be the least preorder on  $M$ such that for every $e \in E(M)$ and every $s,x,y \in M$ such that $(e,s)$ is a "\Cs-pair", we have $xey \preceq xesey$.

\begin{lemma}\label{lem:trclos}
  Let \Cs be a "\vari", $\alpha: A^*\to M$ be a surjective morphism, and $\preceq$ be the preorder defined above. For every "\pol\Cs-pair" $(q, r)$ for $\alpha$, we have $q\preceq r$.
\end{lemma}

\begin{proof}
  It follows from its definition that $\preceq$ is a precongruence on $M$, \emph{i.e.}, it is a preorder such that if $q \preceq r$ and $q' \preceq r'$, then $qq' \preceq rr'$ (it is in fact the least precongruence such that $e \preceq ese$ for all "\Cs-pairs" $(e,s)\in E(M)\times M$). Let $\sim$ be the equivalence on $M$ associated with $\preceq$: we have $q \sim r$ if and only if $q \preceq r$ and $r \preceq q$. Since $\preceq$ is a precongruence, $\sim$ is a congruence. Therefore, the quotient ${M}/{\sim}$ is a monoid and the ordering induced by $\preceq$ on ${M}/{\sim}$ makes $({M}/{\sim},\leq)$ an ordered monoid. We let $\delta: M \to {M}/{\sim}$ be the morphism that maps each element of $M$ to its equivalence class. Finally, let ${\alpha_{\sim}}=\delta\circ\alpha: A^*\to({M}/{\sim},\leq)$.

  We use \autoref{thm:polcar} to prove that ${\alpha_{\sim}}$ is a \pol\Cs-morphism. It will then follow from \autoref{lem:pairmor} that if $(q,r) \in M^2$ is a \pol\Cs-pair for $\alpha$, there exist $u,v \in A^*$ such that ${\alpha_{\sim}}(u) \leq {\alpha_{\sim}}(v)$, $\alpha(u) = q$ and $\alpha(v)= r$. By definition of ${\alpha_{\sim}}$, this yields $\delta(q) \leq \delta(r)$, hence $q \preceq r$, as desired.

  To prove that ${\alpha_{\sim}}$ is a \pol\Cs-morphism, we use \autoref{thm:polcar}: we show that for all "\Cs-pairs" $(p,t) \in ({M}/{\sim})^2$ for ${\alpha_{\sim}}$, we have $p^{\omega+1} \leq p^{\omega}tp^\omega$. Let $(p,t)$ be such a "\Cs-pair". Consider the pairs $(q,r) \in \delta\inv(p)\times\delta\inv(t)$. If none of these pairs were a "\Cs-pair" for $\alpha$, then, $\alpha\inv(q)$ would be separable from $\alpha\inv(r)$ by some language $K_{q,r}\in \Cs$. Then, $\smash{\bigcup_q\bigcap_r}K_{q,r}\in\Cs$ would separate ${\alpha_{\sim}}\inv(p)$ from ${\alpha_{\sim}}\inv(t)$, which is not the case since $(p,t)$ is a "\Cs-pair". Therefore, there exists a "\Cs-pair" $(q,r) \in \delta\inv(p)\times\delta\inv(t)$ for $\alpha$, that is, such that $\delta(q) = p$ and $\delta(r) = t$.

  Let $k = \omega(M)$. It follows from \autoref{cor:pairmult} that $(q^k,q^{k-1}r)$ is a "\Cs-pair" for $\alpha$. Since $q^k \in E(M)$, it follows that $q^k \preceq q^{2k-1}rq^k$ by definition. Multiplying by $q$ on the left yields $q^{\omega+1} \preceq q^{\omega} r q^{\omega}$. It suffices to apply $\delta$ to both sides to obtain $p^{\omega+1} \leq p^{\omega}tp^\omega$, as~desired.
\end{proof}

\begin{proof}[Proof of \autoref{lem:eqformu}]
  Assume first that $\alpha$ satisfies~\eqref{eq:capolcp}. We show that~\eqref{eq:bpolcapol} holds as well. Let $(e,s) \in M^2$ be a "\Cs-pair" for $\alpha$ and let $t \in M$. We have to show that:
  \[
    (esete)^{\omega+1} = (esete)^{\omega} t (esete)^{\omega}.
  \]
  By \autoref{cor:polcpairs}, $(e,ese)$ is a \pol\Cs-pair for $\alpha$. It then follows from \autoref{cor:pairmult} that $(ete,esete)$ is a \pol\Cs-pair as well. The desired equality is now immediate from~\eqref{eq:capolcp}.

  For the other direction, assume that $\alpha$ satisfies~\eqref{eq:bpolcapol}. We prove that~\eqref{eq:capolcp} is satisfied as well.
  Let $(t,s) \in M^2$ be a \pol\Cs-pair for~$\alpha$. We prove that $s^{\omega+1} = s^\omega t s^\omega$. \autoref{lem:trclos} yields $t \preceq s$. By definition of $\preceq$, this gives $s_0,\dots,s_n \in M$ such that $s_0=s$, $s_n=t$ and for $1\leq i \leq n$, we have $s_{i-1} =xeqey$ and $s_i = xey$ for some $e \in E(M)$ and $q,x,y \in M$ such that $(e,q)$ is a "\Cs-pair". We prove that $s^{\omega+1} = s^\omega s_i s^\omega$ by induction on $i \leq n$. The case $i = n$ yields the desired result.

  If $i = 0$, the result is trivial since $s_0 = s$. Assume now that $i \geq 1$. By definition, $s_{i-1} =xeqey$ and $s_i = xey$ for some $e \in E(M)$ and $q,x,y \in M$ such that $(e,q)$ is a "\Cs-pair".

  Let $t_i = s^\omega s_i s^\omega = s^\omega xeys^\omega $ and $t_{i-1} = s^\omega s_{i-1} s^\omega = s^\omega xeqey s^\omega $. We want to prove that $t_{i-1} = t_i$.  Induction gives $t_{i-1} = s^{\omega+1}$. We apply \eqref{eq:bpolcapol} with the "\Cs-pair" $(e, q)$ and $ys^{2\omega-1}x$ in place of $t$. This yields:
  \[
    p^{\omega+1} = p^\omega ys^{2\omega-1}x p^\omega\text{,\quad where }p = eqeys^{2\omega-1}xe.\
  \]
  Let $u=s^\omega xe$ and $v=eqeys^\omega$. An easy computation yields $u\cdot p = u$ and $p\cdot v = v$. Indeed, $u\cdot p = s^\omega xe\cdot eqeys^{2\omega-1}xe=s^\omega xeqeys^\omega s^{2\omega-1}xe=t_{i-1}s^{2\omega-1}xe=s^{\omega+1}s^{2\omega-1}xe=s^{\omega}xe=u$. Also, $p\cdot v = eqey s^{2\omega-1} xe \cdot eqeys^\omega= eqey s^{2\omega-1} s^\omega xeqeys^\omega = eqey s^{2\omega-1}t_{i-1} = eqeys^\omega=v$. It follows that $u\cdot p^k$ = $u$ and $p^k\cdot v$ = $v$ for every $k \geq 1$.

  We now multiply $p^{\omega+1} = p^\omega ys^{2\omega-1}x p^\omega$ by $u$ on the left and by $v$ on the right. The left-hand side gives $uv = s^\omega xeqey s^\omega = t_{i-1}$. The right-hand side gives $uys^{2\omega-1}xv$, which we compute: $uys^{2\omega-1}xv = s^\omega xe\cdot ys^{2\omega-1}x\cdot eqeys^\omega=t_is^{2\omega-1}t_{i-1}=t_is^{2\omega-1}s^{\omega+1}=t_is^\omega=t_i$. Hence, $t_{i-1} = t_i$. This concludes the proof.
\end{proof}

\subsection{Central statement and roadmap}

For the rest of the section, we fix a "\vari" \Cs and a surjective morphism $\alpha: A^*\to M$ satisfying \eqref{eq:bpolcapol} and \eqref{eq:genswap}. Our objective is to show that $\alpha$ is a "\bpol\Cs-morphism". \autoref{lem:witness} yields a "\Cs-morphism" $\eta: A^*\to N$ such that the "$\eta$-swaps" for~$\alpha$ are exactly the "\Cs-swaps" and the "$\eta$-pairs" for $\alpha$ are exactly the "\Cs-pairs". We fix $\eta$ for the rest of the proof. We will use $\eta$ to detect "\Cs-swaps", in order to be able to apply~\eqref{eq:genswap}.

\smallskip
Given two elements $q_1,q_2 \in M$ and \Kb a finite set of languages, we say that \Kb is \emph{$(q_1,q_2)$-safe} if for all $K \in\Kb$ and $u,u' \in K$, we have $q_1\alpha(u)q_2 = q_1\alpha(u')q_2$. We say that \Kb is \emph{safe} if it is $(1_M,1_M)$-safe. \autoref{thm:cargen} follows from the following key proposition.

\begin{proposition} \label{prop:cbpol:genmain}
  For all $d \in N$ and $q_1,q_2 \in M$, there is a $(q_1,q_2)$-safe \bpol\Cs-cover~of~$\eta\inv(d)$.
\end{proposition}

Let us explain why \autoref{thm:cargen} follows from \autoref{prop:cbpol:genmain}. For all $d \in N$, we apply \autoref{prop:cbpol:genmain} for $q_1= q_2 = 1_M$ to obtain a safe \bpol\Cs-cover $\Kb_d$ of $\eta\inv(d)$. Let $\Kb=\bigcup_{d\in N}\Kb_d$. By construction, \Kb is a safe \bpol\Cs-cover of $A^*$. Since it is safe, we know that for each $K \in \Kb$, we have $\alpha(w) = \alpha(w')$ for all $w,w' \in K$. Thus, each $K \in \Kb$ satisfies $K \subseteq \alpha\inv(s)$ for some~$s \in M$. Since \Kb is a cover of $A^*$, it follows that for every $F \subseteq M$, the set $\alpha\inv(F)$ is the finite union of all $K \in \Kb$ such that $K\subseteq \alpha\inv(F)$. By closure of \bpol\Cs under union, this yields $\alpha\inv(F) \in \bpol\Cs$ and we conclude that all languages recognized by $\alpha$ belong to \bpol\Cs, completing the proof.

\medskip

It remains to prove \autoref{prop:cbpol:genmain}. The proof of \autoref{prop:cbpol:genmain} proceeds by induction. We define the induction parameters we will use.

\smallskip

\paragraph{\bfseries \bJrel-depth of an element of~$\mathbfit{N}$}
First, the \intro{\Jindex} of an element $d \in N$ is the number of \Jrel-classes~$J$ of $N$ such that $d \Jords J$. This is the main induction parameter in the proof of \autoref{prop:cbpol:genmain}.

\medskip
\noindent
\textbf{"\Rank" of a triple in $\mathbfit{M \times N \times M}$.}  The second, auxiliary parameter is called the \emph{"\rank"} of a triple in $M\times N\times M$. It requires a preliminary definition. Let $(q_1,d,q_2),(r_1,d',r_2)\in M \times N \times M$, we write $(q_1,d,q_2) \leq (r_1,d',r_2)$ when there exist $z_1,z_2\in A^*$ such that:
\begin{enumerate}[label=(\textsf{po}~\arabic*),ref=(\textsf{po}~\arabic*)]
  \item\label{itm:po1} $r_1=q_1\alpha(z_1)$ and $r_2=\alpha(z_2)q_2$,
  \item\label{itm:po2} $d=\eta(z_1)d'\eta(z_2)$.
\end{enumerate}
We say that $(z_1,z_2)$ is a \emph{po-witness} for $(q_1,d,q_2) \leq (r_1,d',r_2)$.
We let $(q_1,d,q_2) < (r_1,d',r_2)$ when $(q_1,d,q_2) \leq (r_1,d',r_2)$ and $(r_1,d',r_2) \not\leq (q_1,d,q_2)$. The following property is straightforward.

\begin{fact} \label{fct:cbpol:transclos}
  The relation $\leq$ on $M \times N \times M$ is a preorder.
\end{fact}
\begin{proof}
  For reflexivity, let $(q_1,d,q_2)\in M \times N\times M$. The pair $(\varepsilon,\varepsilon)$ forms a po-witness for $(q_1,d,q_2) \leq (q_1,d,q_2)$. For transitivity, let $(r_1,d',r_2),(s_1,d'',s_2)$ be two additional triples and let $(z_1,z_2)$ be a po-witness for $(q_1,d,q_2) \leq (r_1,d',r_2)$ and $(x_1,x_2)$ be a po-witness for $(r_1,d',r_2)\leq (s_1,d'',s_2)$. Then, $(z_1x_1,x_2z_2)$ is a po-witness for $(q_1,d,q_2) \leq (s_1,d'',s_2)$.
\end{proof}

The \intro{\rank} of $(q_1,d,q_2)$ is the number of triples $(r_1,d',r_2)$ such that $(q_1,d,q_2)\leq (r_1,d',r_2)$. Note that if $(q_1,d,q_2)<(r_1,d',r_2)$, then $(r_1,d',r_2)$ has strictly smaller "\rank" than~$(q_1,d,q_2)$.

\smallskip\noindent\textbf{Intuition.} A triple $(q_1,d,q_2)$ represents the ``goal'' of building a $(q_1,q_2)$-safe \bpol\Cs-cover of $\eta^{-1}(d)$. The context $(q_1,q_2)$ serves as an induction buffer. Then, $(q_1,d,q_2)\le (r_1,d',r_2)$ means that the goal $(r_1,d',r_2)$ arises from $(q_1,d,q_2)$ by ``zooming in'' on a factor: a word with $\eta$-image $d$ splits as $z_1uz_2$ with $\eta(u)=d'$, and $z_1,z_2$ are absorbed into the context ($r_1=q_1\alpha(z_1)$, $r_2=\alpha(z_2)q_2$). The induction assumes that strictly larger subgoals are solved. When zooming in leads to an equivalent triple, induction does not apply, and we will need~\eqref{eq:genswap} in this case.

\newcommand{\barS}{\ensuremath{\ovlx[1\ovlw][0.75pt][0.75pt]{\textup{{Stab}}}}\xspace}
\newcommand{\Kbbar}{\ensuremath{\ovlx[0.9\ovlw][0.75pt][0.85pt]{\Kb}}\xspace}

\smallskip\noindent
\textbf{Stabilizing elements.} Let $q\in M$ and $(q_1,d,q_2)\in M\times N\times M$. We say that $q$ \emph{stabilizes $(q_1,d,q_2)$} when there exist five words $z,\hat x,\hat y,x',y' \in A^*$ such that the following three conditions hold:
\begin{enumerate}[label=(\textsf{st}~\arabic*),ref=(\textsf{st}~\arabic*),leftmargin=*]
\item[]
\begin{tabular}{@{}l@{\hspace*{5mm}}l@{\hspace*{5mm}}l@{\hspace*{5mm}}l@{}}
  \refstepcounter{enumi}\label{itm:stab1}\labelenumi
    & $\alpha(z) \in E(M)$\hspace*{3mm}and
    & $\eta(z) \in E(N)$.
    & \\

  \refstepcounter{enumi}\label{itm:stab2}\labelenumi
    & $\eta(\hat xz\hat y) = d$\hspace*{5mm} and
    & $\eta(z) = \eta(x')d\eta(y')$.
    & \\

  \refstepcounter{enumi}\label{itm:stab3}\labelenumi
    & $q = \alpha(\hat xz\hat y)$,
    & $q_1=q_1\alpha(\hat xzx')$,
    & \hspace*{-5mm}and\hspace*{5mm} $q_2 = \alpha(y'z\hat y)q_2$.
\end{tabular}
\end{enumerate}
We say that the tuple $(z,\hat x,\hat y,x',y')$ is a \emph{witness} that $q$ stabilizes $(q_1,d,q_2)$.

\smallskip\noindent\textbf{Intuition.} If $q$ stabilizes $(q_1,d,q_2)$ with witness $(z,\hat x,\hat y,x',y')$, then $q$ is the $\alpha$-image of a word $\hat xz\hat y\in\eta^{-1}(d)$ whose doubly idempotent factor $z$ gives an equivalent triple $(q_1\alpha(\hat x),\eta(z),\alpha(\hat y)q_2)$. In other words, stabilizing elements are those on which the induction gets stuck. Non-stabilizing elements are handled by induction (Step~\ref{itm:step1} below, see~\autoref{lem:noback}), and stabilizing ones all at once (Step~\ref{itm:step2} below): \eqref{eq:genswap} shows that they all behave identically in the context $(q_1,q_2)$.

\smallskip\noindent{\bfseries Setup of the induction.}
We fix an element $d \in N$ and two elements $q_1,q_2 \in M$ for the proof. Recall that our goal is to construct a $(q_1,q_2)$-safe $\bpol\Cs$-cover of $\eta\inv(d)$. We proceed by induction on the following two parameters, listed in order of importance:
\begin{itemize}
  \item The "\Jindex" of $d \in N$.
  \item The "\rank" of $(q_1,d,q_2) \in M \times N \times M$.
\end{itemize}

\medskip\noindent
The construction of the \bpol\Cs-cover of $\eta\inv(d)$ has two steps. Define:
\[
  \barS = \bigl\{q \in M \mid \text{$q$ does \emph{not} stabilize $(q_1,d,q_2)$}\bigr\}.
\]
\begin{enumerate}[leftmargin=*,label=\textbf{Step~\arabic*.},ref=\arabic*]
  \item\label{itm:step1} We use induction to construct a $(q_1,q_2)$-safe \bpol\Cs-cover $\Kbbar$ of  $\alpha\inv(\barS) \cap \eta\inv(d)$.
  For this step, we distinguish two cases:
  \begin{enumerate}[label=\textbf{Case~\textit{\alph*}.},leftmargin=2cm,ref={\itshape\alph*}]
    \item\label{itm:a} The element $d$ belongs to the maximal \Jrel-class of~$N$ (that is, $d\Jrel 1_N$).
    \item\label{itm:b} We have $d\Jords1_N$. The proof is more involved in this case.
  \end{enumerate}
  In both cases, the construction of $\Kbbar$ proceeds in two stages. First, we build a \pol\Cs-cover \Hb of $\alpha\inv(\barS) \cap \eta\inv(d)$ using the statements from \autoref{sec:polcov} that produce \pol\Cs-covers: \autoref{cor:polcov:covmaxj} if $d\Jrel 1_N$ or \autoref{prop:polcov:core} if $d\Jords 1_N$.

  Second, we build a $(q_1,q_2)$-safe \bpol\Cs-cover of each language in the \pol\Cs-cover~\Hb. The union of these \bpol\Cs-covers is the desired $(q_1,q_2)$-safe \bpol\Cs-cover~$\Kbbar$.

  In order to build \Kbbar, we use the weak concatenation principles for Boolean polynomial closure (\AutoRefs{lem:bpconcatm,lem:bpconcat}). The key ingredient for the safety of these covers is \eqref{eq:bpolcapol}, or rather its equivalent form \eqref{eq:capolcp} . It is used to show that each factor of the form $\eta^{-1}(e)$ in the concatenations is surrounded by a context of strictly smaller weight than $(q_1,d,q_2)$, so that induction applies to it (\AutoRefs{lem:bp1polc,lem:noback}).

\item\label{itm:step2} In the second and simpler step, we complete $\Kbbar$ with a single additional language of \bpol\Cs to take into account the elements of $\eta\inv(d)$ stabilizing $(q_1,d,q_2)$, thus obtaining the desired \bpol\Cs-cover of $\eta\inv(d)$. The key ingredient for this step is~\eqref{eq:genswap}.
\end{enumerate}
\begin{remark}
  When $\alpha\inv(\barS) \cap \eta\inv(d)$ is empty, it suffices to choose $\Kbbar = \emptyset$.
\end{remark}

\subsection{Proof of \autoref{prop:cbpol:genmain}: common lemmas}

We now start the proof of \autoref{prop:cbpol:genmain}. Recall that we have fixed a triple $(q_1,d,q_2)\in M\times N\times M$ and that we argue by induction: its main parameter is the "\Jindex" of $d$ and its auxiliary one is the "\rank" of $(q_1,d,q_2)$. Thus, we assume that \autoref{prop:cbpol:genmain} holds for all triples $(r_1,d',r_2)$ such that either $d\Jords d'$, or $d\Jrel d'$ and $(r_1,d',r_2)$ has strictly smaller "\rank" than $(q_1,d,q_2)$. The \Jords-order is clearly well-founded. We start with lemmas used in both cases of Step~\ref{itm:step1}.

\begin{lemma}\label{lem:covid}
  Let $e\in E(N)$ be such that $e\Jrel d$. Then, there exists a tight $\bpol\Cs$-cover $\mathbf{V}_e$ of~$\eta\inv(e)$ that is $(r_1,r_2)$-safe for all $r_1,r_2\in M$ such that $(q_1,d,q_2)<(r_1,e,r_2)$.
\end{lemma}

\begin{proof}
  Let $X \subseteq M^2$ be the set of all pairs $(r_1,r_2) \in M^2$ such that $(q_1,d,q_2) < (r_1,e,r_2)$. For each $(r_1,r_2)\in X$, the "\rank" of $(r_1,e,r_2)$ is strictly smaller than the one of $(q_1,d,q_2)$. Since $e\Jrel d$, the \Jindex of $d$ is the same as that of $e$ (the main induction parameter does not change).   Hence, we get by  induction an $(r_1,r_2)$-safe \bpol\Cs-cover $\Ub_{r_1,r_2}$ of $\eta\inv(e)$.  Let $\ell = |X|$ and $\{(r_{1,1},r_{2,1}),\dots,(r_{1,\ell},r_{2,\ell})\} = X$. We define the following set \Vb of languages:
  \[
    \Vb = \{U_1 \cap \cdots \cap U_\ell \cap \eta\inv(e) \mid \text{$U_j \in \Ub_{r_{1,j},r_{2,j}}$ for all $j \leq \ell$}\}.
  \]
  Since $\eta$ is a "\Cs-morphism" and \bpol\Cs is closed under intersection, it is immediate that $\Vb$ is a tight \bpol\Cs-cover of $\eta\inv(e)$. Let $(r_1,r_2)\in X$. Since $\Ub_{r_1,r_2}$ is $(r_1,r_2)$-safe, so is \Vb.
\end{proof}

\begin{lemma}\label{lem:bp1polc}
  Let $r,s,t\in M$ be such that $(r,s)$ and $(s,t)$ are "\pol\Cs-pairs" for $\alpha$. Then, $t^{\omega+1}=t^\omega rt^\omega$.
\end{lemma}

\begin{proof}
  Applying \eqref{eq:capolcp} to the pair $(s,t)$ gives $t^{\omega+1}=t^\omega s t^\omega$. Since $\alpha$ is surjective, $(t^\omega,t^\omega)$ is a "\pol\Cs-pair". By \autoref{thm:polc}, \pol\Cs is a "\pvari", so one can apply \autoref{cor:pairmult} to~it. Multiplying $(r,s)$ on both sides by $(t^\omega,t^\omega)$ shows that $(t^\omega rt^\omega, t^\omega s t^\omega)=(t^\omega rt^\omega, t^{\omega+1})$ is a "\pol\Cs-pair". We apply \eqref{eq:capolcp} to this pair, which yields: $(t^{\omega+1})^{\omega+1}=(t^{\omega+1})^{\omega}\,t^\omega r t^\omega\,(t^{\omega+1})^{\omega}$. Since~$t^\omega$ is idempotent, we have $(t^{\omega+1})^\omega=(t^\omega)^{\omega+1}=t^\omega$. We obtain $t^{\omega+1}=t^\omega rt^\omega$, as desired.
\end{proof}

\begin{lemma}\label{lem:noback}
  Let $e\in E(N)$ and $x,y\in A^*$ be two words such that $\eta(x)e\eta(y)=d$. Assume that there exist words $z,\hat x,\hat y,\tilde x,\tilde y\in A^*$ that satisfy the following properties:
  \begin{enumerate}[nosep,label=(\alph*),ref=(\textit{\alph*})]
    \item\label{itm:noback:1} $\eta(z)=e$, $\alpha(z)\in E(M)$ and $\eta(\hat xz\hat y)=d$,
    \item\label{itm:noback:2} $(\alpha(\hat xz),\alpha(\tilde x))$ and $(\alpha(\tilde x),\alpha(x))$ are $\pol\Cs$-pairs for $\alpha$,
    \item\label{itm:noback:3} $(\alpha(z\hat y),\alpha(\tilde y))$ and $(\alpha(\tilde y),\alpha(y))$ are $\pol\Cs$-pairs for $\alpha$,
    \item\label{itm:noback:4} $\alpha(\hat xz\hat y)\in\barS$.
  \end{enumerate}
  Then $(q_1,d,q_2)<(q_1\alpha(x),e,\alpha(y)q_2)$.
\end{lemma}

\begin{proof}
  The inequality $(q_1,d,q_2)\leq(q_1\alpha(x),\,e,\,\alpha(y)q_2)$ has $(x,y)$ as a po-witness. Indeed, \ref{itm:po1} is straightforward. For \ref{itm:po2}, we compute, using $e=\eta(z)$ from~\ref{itm:noback:1}: $\eta(x)e\eta(y)=\eta(xzy)=d$.

  We prove that $(q_1,d,q_2)<(q_1\alpha(x),e,\alpha(y)q_2)$ arguing by contradiction: assume that we have $(q_1\alpha(x),e,\alpha(y)q_2)\leq(q_1,d,q_2)$. The definition of the preorder $\leq$ gives words $z_1,z_2$ such that:
  \begin{equation}
    \label{eq:3}
    q_1=q_1\alpha(xz_1),\quad q_2=\alpha(z_2y)q_2\text{\quad and\quad} \eta(z_1)d\eta(z_2)=e.
  \end{equation}
  Let $k=\omega(M)$, $x'=z_1(xz_1)^k$, and $y'=(z_2y)^kz_2$.  We prove that $(z,\hat x,\hat y,x',y')$ witnesses that $\alpha(\hat xz\hat y)$ stabilizes $(q_1,d,q_2)$, contradicting~\ref{itm:noback:4}. Let us check \ref{itm:stab1}, \ref{itm:stab2} and \ref{itm:stab3} for this~witness.

  Property~\ref{itm:stab1} follows directly from~\ref{itm:noback:1}. For Property~\ref{itm:stab2},  the equality $\eta(\hat xz\hat y)=d$ is already assumed in~\ref{itm:noback:1}. It remains to show that $\eta(z)=\eta(x')d\eta(y')$. Equation~\eqref{eq:3} and our  hypothesis that $\eta(x)e\eta(y)=d$ give $\eta(xz_1)d\eta(z_2y)=\eta(x)e\eta(y)=d$.
  Therefore, $\eta((xz_1)^k)d\eta((z_2y)^k)=d$, yielding $\eta(x')d\eta(y')=\eta(z_1(xz_1)^k)d\eta((z_2y)^kz_2)=\eta(z_1)d\eta(z_2)=e=\eta(z)$.

  For~\ref{itm:stab3}, \autoref{cor:pairmult} applied to the "\pol\Cs-pairs" given by~\ref{itm:noback:2} and to $(\alpha(z_1),\alpha(z_1))$ (which is a "\pol\Cs-pair" since $\alpha$ is surjective) gives the "\pol\Cs-pairs" $(\alpha(\hat xzz_1),\alpha(\tilde xz_1))$ and $(\alpha(\tilde xz_1),\alpha(xz_1))$.
  Applying \autoref{lem:bp1polc} with $r =\alpha(\hat xzz_1)$, $s = \alpha(\tilde xz_1)$ and $t = \alpha(xz_1)$, we obtain:
  \[
    \alpha((xz_1)^{k+1})=\alpha((xz_1)^k\hat xzz_1(xz_1)^k).
  \]
  Since~$q_1=q_1\alpha(xz_1)$ by \eqref{eq:3}, multiplying the above equation by $q_1$ on the left gives $q_1=q_1\alpha(\hat xzx')$, which is the first equality of~\ref{itm:stab3} we had to establish. For the other one, the computation is symmetric, using~\ref{itm:noback:3} instead of ~\ref{itm:noback:2} and the fact that $q_2=\alpha(z_2y)q_2$.
\end{proof}

\begin{lemma}\label{lem:telescope}
  Let $e_1,\dots,e_n\in E(N)$ be $\Jrel$-equivalent to $d$, let $u_0,\dots,u_n\in A^*$ and, for $1\le i\le n$, let $v^{}_i,v_i'$ be two words that belong to the same language of the cover $\Vb_{e_i}$ of \autoref{lem:covid}. Let:
  \[
    w=u_0v_1u_1\cdots v_nu_n \text{\quad and\quad}w'=u^{}_0v_1'u^{}_1\cdots v_n'u^{}_n.
  \]
  For $1\le i\le n$, let $x_i=u_0v_1u_1\cdots v_{i-1}u_{i-1}$ and $y_i=u^{}_iv'_{i+1}u^{}_{i+1}\cdots v'_nu^{}_n$. Assume that for all $i$, we have $(q_1,d,q_2)<(q_1\alpha(x_i),e_i,\alpha(y_i)q_2)$. Then $q_1\alpha(w)q_2=q_1\alpha(w')q_2$.
\end{lemma}

\begin{proof}
  Since $(q_1,d,q_2)<(q_1\alpha(x_i),e_i,\alpha(y_i)q_2)$, one can apply \autoref{lem:covid} for $e=e_i$, $r_1=q_1\alpha(x_i)$ and $r_2=\alpha(y_i)q_2$: this shows that the tight \bpol\Cs-cover $\Vb_{e_i}$ of $\eta\inv(e_i)$ is $(q_1\alpha(x_i),\alpha(y_i)q_2)$-safe. Define, for $0\le i\le n$, the words $w_i=u^{}_0v^{}_1u^{}_1\cdots v^{}_iu^{}_i\,v'_{i+1}u^{}_{i+1}\cdots v'_nu^{}_n$. Then $w_0=w'$, $w_n=w$, and for $1\le i\le n$, we have $w_i=x_iv_iy_i$ and $w_{i-1}=x^{}_iv'_iy^{}_i$. Since $v^{}_i,v_i'$ belong to the same language of the $(q_1\alpha(x_i),\alpha(y_i)q_2)$-safe \bpol\Cs-cover $\Vb_{e_i}$, we get $q_1\alpha(w_i)q_2=q_1\alpha(w_{i-1})q_2$. Transitivity yields $q_1\alpha(w_n)q_2 = q_1\alpha(w_0 )q_2$, meaning that $q_1\alpha(w)q_2 = q_1\alpha(w')q_2$.
\end{proof}

\subsection{\texorpdfstring{Proof of \autoref{prop:cbpol:genmain}: Step  \ref{itm:step1},  Case \ref{itm:a}.}{Proof of \autoref{prop:cbpol:genmain}: Step 1 Case (a).}}
In this case, we assume that $d \Jrel 1_N$. Recall that the goal is to build a \bpol\Cs-cover of $\alpha\inv(\barS) \cap \eta\inv(d)$, and that we proceed by induction on the "\Jindex" of $d$ and the "\rank" of $(q_1,d,q_2)$.

Let $J \subseteq N$ be the \Jrel-class of $d$ and let $U = \eta\inv(1_N) \in \Cs$. \autoref{cor:polcov:covmaxj} yields an $(\eta,\alpha)$-pointed \pol\Cs-cover $\Hb'$ of $\eta\inv(J)$ such that for every $(d',s,H) \in \Hb'$, there exists $w \in A^*$ satisfying $\eta(w) = d'$, $\alpha(w) = s$ and $H = \uclossub{U} w$. Finally, we let
\[
  \Hb = \left\{H \mid \text{there exists $s \in \barS$ such that $(d,s,H) \in \Hb'$}\right\}.
\]
Since $d \in J$, we have $\alpha\inv(\barS) \cap \eta\inv(d) \subseteq \eta\inv(J)$, so \Hb is a \pol\Cs-cover of $\alpha\inv(\barS) \cap \eta\inv(d)$. As announced, for each $H \in \Hb$, we now construct a $(q_1,q_2)$-safe \bpol\Cs-cover $\Kb_H$ of~$H$. It will then be immediate that $\Kbbar = \bigcup_{H \in \Hb} \Kb_H$ is the desired $(q_1,q_2)$-safe \bpol\Cs-cover of $\alpha\inv(\barS) \cap \eta\inv(d)$. Let us fix some $H \in \Hb$ for the remainder of this case.
By construction:
\begin{equation}\label{eq:def-backbone}
  \text{There exists }w \in \alpha\inv(\barS) \cap \eta\inv(d) \text{ such that } H = \uclossub{U} w.
\end{equation}
We fix the tight \bpol\Cs-cover \Vb of $U$ described in \autoref{lem:covid} for $e=1_N\Jrel d$. Let $w = a_1 \cdots a_n$, where the $a_i$ are letters of $A$. Recall that by definition, we have
\[
  H = \uclossub{U} w = Ua_1U \cdots a_nU.
\]
Since $\eta$ is a "\Cs-morphism", we have $U = \eta\inv(1_N) \in \Cs \subseteq \pol\Cs$. Moreover, by \autoref{lem:covid}, \Vb is a \bpol\Cs-cover of $U$. Therefore, \autoref{lem:bpconcatm} yields a \bpol\Cs-cover $\Kb_H$ of $H$ such that for all $K \in \Kb_H$, there exist $V_0,\dots,V_n \in \Vb$ satisfying $K \subseteq V_0a_1V_1 \cdots a_nV_n$.

\smallskip
To complete the proof of Case~\ref{itm:a}, we show that $\Kb_H$ is $(q_1,q_2)$-safe. Let $K \in \Kb_H$ and  $u,u' \in K$: we have to prove that $q_1\alpha(u)q_2 = q_1\alpha(u')q_2$. By definition of $\Kb_H$, we get $V_0,\dots,V_n \in \Vb$ such that  $K \subseteq V_0a_1V_1 \cdots a_nV_n$. Since $u,u' \in K$, we get $v^{}_i,v'_i \in V_i$ for $0 \leq i \leq n$, such that:
\[
  u = v_0a_1v_1 \cdots a_nv_{n} \text{\quad and\quad } u' = v'_0a^{}_1v'_1 \cdots a^{}_nv'_{n}.
\]
For every $i$ such that $0 \leq i \leq n$, we define $x_i = v_0a_1 \cdots v_{i-1}a_i$ and $y_i =a^{}_{i+1}v'_{i+1} \cdots a^{}_nv'_n$.
Since $V_j \in \Vb$ and the cover \Vb of $U = \eta\inv(1_N)$ is \emph{tight}, we have the following immediate fact.

\begin{fact} \label{fct:cbpol:vione}
  For every $j$ such that $0 \leq j \leq n$, we have $\eta(v_j) = \eta(v'_j) = 1_N$. This implies that $\eta(x_i) = \eta(a_1 \cdots a_i)$ and $\eta(y_i) = \eta(a_{i+1} \cdots a_n)$ for $0 \leq i \leq n$.
\end{fact}

To show $\Kb_H$ is $(q_1,q_2)$-safe, we first apply \autoref{lem:noback} with $e=1_N$, $z=\varepsilon$, $\hat x=a_1\cdots a_i$, $\hat y=a_{i+1}\cdots a_n$, $x=\tilde x=x_i$ and $y=\tilde y=y_i$. Let us check that this application is legitimate. The standing hypothesis, $\eta(x_i)1_N\eta(y_i)=\eta(a_1\cdots a_n)=\eta(w)=d$, holds by \autoref{fct:cbpol:vione} and~\eqref{eq:def-backbone}. Next, \ref{itm:noback:1} holds since $z=\veps$ and again $\eta(a_1\cdots a_n)=d$. For \ref{itm:noback:2},  since $\eta(v_j) = 1_N = \eta(\veps)$, the pair $(1_M, \alpha(v_j))$ is a "\Cs-pair" by choice of $\eta$. \autoref{cor:polcpairs} applied with $e = 1_M$ shows that  it is also a "\pol\Cs-pair". Taking products yields the "\pol\Cs-pair" $(\alpha(a_1\cdots a_i), \alpha(x_i))$. The second pair to check is $(\alpha(x_i), \alpha(x_i))$, which is trivial. Verifying \ref{itm:noback:3} is symmetric. Finally, \ref{itm:noback:4} is the hypothesis that $\alpha(w)\in \barS$. Thus, \autoref{lem:noback} gives $(q_1,d,q_2)<(q_1\alpha(x_i),1_N,\alpha(y_i)q_2)$ for $0\le i\le n$.

We now apply \autoref{lem:telescope} with $n+1$ in place of $n$, to the words $u$ and $u'$ (in place of $w$ and~$w'$). We take all idempotents equal to $1_N$, which is $\Jrel$-equivalent to $d$ since we are in Case~\ref{itm:a}. The context words are $u_0=u_{n+1}=\varepsilon$ and $u_i=a_i$ for $1\le i\le n$, and the $i$-th factors are $v^{}_{i-1},v'_{i-1}$ for $1\le i\le n+1$. These belong to the same language $V_{i-1}$ of the cover $\Vb=\Vb_{1_N}$ of \autoref{lem:covid}. With these choices, the words $x_{i+1},y_{i+1}$ of \autoref{lem:telescope} are exactly the words $x_i,y_i$ defined above, for $0\le i\le n$. Hence, all hypotheses of \autoref{lem:telescope} hold, so $q_1\alpha(u)q_2=q_1\alpha(u')q_2$, as desired.

\smallskip
This concludes Step~\ref{itm:step1} in Case~\ref{itm:a}, \emph{i.e.}, the construction of a $(q_1,q_2)$-safe \bpol\Cs-cover $\Kbbar$ of $\alpha\inv(\barS) \cap \eta\inv(d)$, when $d\Jrel 1_N$.

\begin{remark} \label{rem:cbpolthemax}
  If the "\vari" \Cs contains $\{\veps\}$, there is a simpler argument. In this case, one may choose the "\Cs-morphism" $\eta: A^* \to N$ given by \autoref{lem:witness} so that it recognizes the singleton $\{\veps\}$ (by taking a product, as in the proof of \autoref{lem:witness}), so that $\eta\inv(1_N)=\eta\inv(\eta(\varepsilon))=\{\veps\}$. Therefore, if $\eta(u) \Jrel 1_N$, then $\eta(u)^\omega = 1_N$, so $u^{\omega(N)} \in \eta^{-1}(1_N) = \{\varepsilon\}$, hence $u = \varepsilon$. This shows that the maximal \Jrel-class of $N$ is $\{1_N\}$, so that $d = 1_N$. Hence, in this case, $\{\{\veps\}\}$ is a safe \bpol\Cs-cover of $\eta\inv(d)$.
\end{remark}

\subsection{\texorpdfstring{Proof of \autoref{prop:cbpol:genmain}: Step  \ref{itm:step1},  Case \ref{itm:b}.}{Proof of \autoref{prop:cbpol:genmain}: Step 1 Case (a).}}

In this case, $d$ does \emph{not} belong to the maximal \Jrel-class of $N$. Let $J$ be the \Jrel-class of $d$. In order to apply \autoref{prop:polcov:core}, we need a language $F$ such that $F \subseteq \eta\inv(J) \subseteq F^+$ and an $(\eta,\alpha)$-pointed \pol\Cs-cover $\Wb$ of $F$. We define $F\subseteq A^*$ as:
\[
  F = \{w_1aw_2 \mid w_1,w_2 \in A^*,\ a \in A,\ J \Jords \eta(w_1),\ J \Jords \eta(w_2) \text{ and } \eta(w_1aw_2) \in J\}.
\]
\autoref{lem:polcov:flang} gives $F \subseteq \eta\inv(J) \subseteq F^+$. We construct \Wb in two steps. We first build an $(\eta,\alpha)$-pointed \pol\Cs-cover of $\eta\inv(N_d)$, where $N_d = \{d' \in N \mid d \Jords d'\}$, using the following fact.

\begin{fact} \label{fct:cbpol:dbasic}
  For every $d' \in N$ and $s \in M$, there exists a language $H_{d',s} \in \pol\Cs$ such that,
  \begin{itemize}
    \item we have $\alpha\inv(s) \cap \eta\inv(d') \subseteq  H_{d',s} \subseteq \eta\inv(d')$ and,
    \item for every $s' \in \alpha(H_{d',s})$, the pair $(s,s')$ is a \pol\Cs-pair for $\alpha$.
  \end{itemize}
\end{fact}

\begin{proof}
  Let $T \subseteq M$ be the set consisting of all $t \in M$ such that $(s,t)$ is \emph{not} a \pol\Cs-pair for~$\alpha$. This means that for every element $t \in T$, there exists a language $H_t \in \pol\Cs$ that separates $\alpha\inv(s)$ from $\alpha\inv(t)$. We let $H_{d',s} = \eta\inv(d') \cap \bigcap_{t \in T} H_t$. We have $H_{d',s} \in \pol\Cs$ as $\eta$ is a "\Cs-morphism" and \pol\Cs is closed under intersection (by \autoref{thm:polc}). By definition, we have $\alpha\inv(s) \cap \eta\inv(d') \subseteq  H_{d',s} \subseteq \eta\inv(d')$. Moreover, we know that for $s' \in \alpha(H_{d',s})$, we have $s' \not\in T$, which means, by definition of~$T$, that $(s,s')$ is a \pol\Cs-pair for $\alpha$.
\end{proof}

In view of \autoref{fct:cbpol:dbasic}, the following set $\Hb$ is an $(\eta,\alpha)$-pointed \pol\Cs-cover of $\eta\inv(N_d)$:
\[
  \Hb = \{(d',s,H_{d',s}) \mid d' \in N_d \text{ and } s \in M \text{ such that } \eta\inv(d') \cap \alpha\inv(s) \neq \emptyset\}.
\]
We now define
\[
  \Wb = \{(d'_1\eta(a)d'_2,\;s_1\alpha(a)s_2,\;H_1aH_2) \mid (d'_1,s_1,H_1),(d'_2,s_2,H_2) \in \Hb \text{ and } a \in A\}.
\]
Since \pol\Cs is closed under marked concatenation, \Wb is an $(\eta,\alpha)$-pointed \pol\Cs-cover of~$F$. Before applying \autoref{prop:polcov:core}, let us prove some properties of the words of $\Wb^+$.

\begin{lemma}\label{lem:cbpol:wprops1}
  Let $\w \in \Wb^+$. Then:
  \begin{enumerate}[label=(\alph*),ref=\textit{(\alph*)}]
    \item\label{item:5} $\projs\w\cap\alpha\inv(\projm\w)\cap\eta\inv(\projn\w)\neq\emptyset$\quad and\quad $\projs\w\subseteq \eta\inv(\projn{\w})$.
\item\label{item:6} For every $v \in \projs{\w}$, the pair $(\projm{\w},\alpha(v))$ is a \pol\Cs-pair for $\alpha$.
  \end{enumerate}
\end{lemma}

\begin{proof}
  We treat the special case when $\w$ is made of a single letter. The general case follows (using, for~\ref{item:6}, the fact that \pol\Cs-pairs are preserved under multiplication by \autoref{cor:pairmult}).

  Assume that $\w = (d',s,L) \in \Wb$. In this case, $\projn{\w} = d'$, $\projm{\w} = s$ and $\projs{\w} = L$. Since $\w\in\Wb$, there exist $(d'_1,s_1,H_1),(d'_2,s_2,H_2) \in \Hb$ and $a \in A$ such that $d' = d'_1\eta(a)d'_2$, $s = s_1\alpha(a)s_2$ and $L = H_1aH_2$. Let $i \in \{1,2\}$. By definition of \Hb from \autoref{fct:cbpol:dbasic}, we have $\alpha\inv(s_i) \cap \eta\inv(d'_i) \subseteq  H_i \subseteq \eta\inv(d'_i)$ and for every $v_i \in H_i$, the pair $(s_i,\alpha(v_i))$ is a \pol\Cs-pair. The first inclusion yields~\ref{item:5}, and  the second yields~\ref{item:6}.
\end{proof}

\noindent
We now use induction on the \Jindex of $d$ to prove a key property of the words in $\Wb^+$.

\begin{lemma} \label{lem:cbpol:wprops2}
  Let $\w \in \Wb^+$. There exists a tight safe \bpol\Cs-cover $\Kb$ of $\projs{\w}$.
\end{lemma}

\begin{proof}
  We prove that there exists a safe \bpol\Cs-cover \Kb of $\projs{\w}$. Since $\projs{\w}$ is, by definition, a concatenation of languages in \pol\Cs,  it belongs to \pol\Cs. It will then suffice to intersect each language in \Kb with \projs{\w} to get a tight safe \bpol\Cs-cover \Kb of $\projs{\w}$.
  
  We first consider the case where $\w$ is a single letter $(d',s,L) \in \Wb$. In this case, $\projs{\w} = L$  and there exist $(d'_1,s_1,H_1),(d'_2,s_2,H_2) \in \Hb$ and $a \in A$ such that $d' = d'_1\eta(a)d'_2$, $s = s_1\alpha(a)s_2$ and $L = H_1aH_2$. Let $i \in \{1,2\}$. By definition of \Hb, we know that $d'_i \in N_d$. Therefore, $d \Jords d'_i$. Hence, induction on the \Jindex of $d$ in the proof of \autoref{prop:cbpol:genmain} yields a safe \bpol\Cs-cover $\Kb_{i}$ of $\eta\inv(d'_i)$. Since $H_i \subseteq \eta\inv(d'_i)$ by definition of \Hb and from \autoref{fct:cbpol:dbasic}, it follows that $\Kb_{i}$ is a safe \bpol\Cs-cover of $H_i$. Since $H_1,H_2 \in \pol\Cs$, \autoref{lem:bpconcatm} yields a \bpol\Cs-cover $\Kb$ of $L = H_1aH_2$ such that every $K \in \Kb$ satisfies $K \subseteq K_1aK_2$ with $K_i \in \Kb_i$ for $i \in \{1,2\}$. Since $\Kb_1$ and $\Kb_2$ are safe, one gets that $\Kb$ is safe as well, completing the proof of this~case.
  
  Assume now that $\w$ has length at least two, \emph{i.e.}, $\w=(d'_1,s^{}_1,L^{}_1)\cdots(d'_\ell,s^{}_\ell,L^{}_\ell)$ with $(d'_i,s^{}_i,L^{}_i)$ in \Wb for $1 \leq i \leq \ell$. We have already proved that for every such $i$, there exists a safe $\bpol\Cs$-cover $\Kb_i$ of $L_i$. Since $L_i \in \pol\Cs$ for $1 \leq i \leq \ell$, \autoref{lem:bpconcat} yields a \bpol\Cs-cover $\Kb$ of $\projs{\w} = L_1\cdots L_\ell$ such that every $K \in \Kb$ satisfies $K \subseteq K_1 \cdots K_\ell$ with $K_i \in \Kb_i$ for~$1 \leq i \leq \ell$. The fact that $\Kb_1,\dots,\Kb_\ell$ are safe immediately implies that $\Kb$ is also safe, completing the proof.
\end{proof}

We are ready to apply \autoref{prop:polcov:core}. Since $F \subseteq \eta\inv(J) \subseteq F^+$ and \Wb is an $(\eta,\alpha)$-pointed cover of $F$, \autoref{prop:polcov:core} yields an $(\eta,\alpha)$-pointed cover $\Ub'$ of $\eta\inv(J)$ such that for every triple $(d',s,U) \in \Ub'$, there exists a guarded \Wb-pattern $\bar{p}$ such that $\projn{\bar{p}} = d'$, $\projm{\bar{p}} = s$ and $\uclossub{\eta} \bar{p} = U$. Define
\[
  \Ub = \left\{U \mid \text{there exists $s \in \barS$ such that $(d,s,U) \in \Ub'$}\right\}.
\]
By construction, \Ub is a cover of $\alpha\inv(\barS) \cap \eta\inv(d)$. We will build a $(q_1,q_2)$-safe \bpol\Cs-cover $\Kb_U$ of each $U \in \Ub$. The set $\bigcup_{U\in\Ub}\Kb_U$ will be the desired $(q_1,q_2)$-safe \bpol\Cs-cover of $\alpha\inv(\barS) \cap \eta\inv(d)$.

\medskip

We fix $U \in \Ub$ for the remainder of this case. By definition, there exists $s \in \barS$ such that $(d,s,U) \in \Ub'$. In turn, this yields a guarded \Wb-pattern $\bar{p}$ such that $\projn{\bar{p}} = d$, $\projm{\bar{p}} = s$ and $\uclossub{\eta} \bar{p} = U$. Let $\bar{p} = (\w_0,e_1,\dots,\w_{n-1},e_n,\w_n)$.
Recall that by definition, we have:
\[
  U = \uclossub{\eta} \bar{p} = \projs{\w_0} \eta\inv(e_1) \cdots \projs{\w_{n-1}} \eta\inv(e_n) \projs{\w_n}.
\]
Hence, $U$ is a concatenation of languages in \pol\Cs. We build our \bpol\Cs-cover of $U$ from \bpol\Cs-covers of the individual languages in this concatenation using \autoref{lem:bpconcat}. We have already constructed \bpol\Cs-covers of the languages $\projs{\w_i}$ in \autoref{lem:cbpol:wprops2}.

To cover the languages $\eta\inv(e_i)$, we can apply \autoref{lem:covid} for $e=e_i$. Indeed, $e_i$ is idempotent by definition of a \Wb-pattern, and Condition~\ref{itm:polcov:pat2} gives $e_i\Jrel \projn{\w_i}\Jrel \projn{\w_0\cdots \w_n} = \projn{\bar p} = d$.
This  yields a \bpol\Cs-cover $\Vb_i$ of $\eta\inv(e_i)$ that is $(r_1,r_2)$-safe for all $r_1,r_2 \in M$ that satisfy $(q_1,d,q_2) < (r_1,e_i,r_2)$.
For $0 \leq i \leq n$, \autoref{lem:cbpol:wprops2} gives a tight safe \bpol\Cs-cover $\Kb_i$ of~$\projs{\w_i}$. Since $\projs{\w} \in \pol\Cs$ for every $\w \in \Wb^+$ and $\eta\inv(e) \in \Cs \subseteq \pol\Cs$ for every $e \in E(N)$ (as $\eta$ is a "\Cs-morphism"), \autoref{lem:bpconcat} yields a \bpol\Cs-cover $\Kb_U$ of $U$ such that for every $K \in \Kb_U$, there exists $K_i \in \Kb_i$ for $0 \leq i \leq n$ and $V_i \in \Vb_{i}$ for $1 \leq i \leq n$ such that $K \subseteq K_0V_1 \cdots K_{n-1}V_nK_n$.

It remains to prove that $\Kb_{U}$ is $(q_1,q_2)$-safe.  We fix $K \in \Kb_{U}$ and $u,u' \in K$ for the proof. We have to show that $q_1\alpha(u)q_2 = q_1\alpha(u')q_2$. By definition, there exist $K_i \in \Kb_{i}$ for $0 \leq i \leq n$ and $V_i \in \Vb_{i}$ for $1 \leq i \leq n$ such that $K \subseteq K_0V_1 \cdots K_{n-1}V_nK_n$. Since $u,u' \in K$, we get $u^{}_i,u'_i\in K_i$ for $0 \leq i \leq n$ and $v^{}_i,v'_i \in V_i$ for $1 \leq i \leq n$ such that
\[
  u = u_0v_1 \cdots u_{n-1}v_nu_n \quad \text{and} \quad u' = u'_0v'_1 \cdots u'_{n-1} v'_n u'_n.
\]
Consider the word $u'' = u^{}_0v'_1\cdots u_{n-1}v'_nu_n$. Since the covers $\Kb_{i}$ are all safe, we know that $\alpha(u_i) = \alpha(u'_i)$ for $0 \leq i \leq n$. Therefore, we have $\alpha(u') = \alpha(u'')$ and it now suffices to prove that $q_1\alpha(u)q_2 = q_1\alpha(u'')q_2$. This will imply that $q_1\alpha(u)q_2 = q_1\alpha(u')q_2$ as desired. For each $i$ such that $1 \leq i \leq n$, we define,
\[
  x_i = u_0v_1u_1 \cdots v_{i-1}u_{i-1} \text{ and } y_i = u^{}_iv'_{i+1} \cdots u_{n-1}v'_nu^{}_{n}.
\]
In particular, $x_1 = u_0$ and $y_n = u_n$. The argument is based on the following key lemma, whose proof requires~\eqref{eq:capolcp}.

\begin{lemma}\label{lem:cbpol:getstrict}
  For every $i$ such that $1 \leq i \leq n$, we have $(q_1,d,q_2) < (q_1\alpha(x_i),e_i,\alpha(y_i)q_2)$.
\end{lemma}

We first complete the proof using \autoref{lem:cbpol:getstrict}. Its conclusion is exactly the hypothesis of \autoref{lem:telescope}, applied to the idempotents $e_1,\dots,e_n$ (which are \Jrel-equivalent to $d$ by \ref{itm:polcov:pat2}), the words $u_0,\dots,u_n$, and the words $v_i,v'_i$, which belong to the same language $V_i$ of the cover $\Vb_i=\Vb_{e_i}$ given by \autoref{lem:covid}. The words $x_i,y_i$ defined above are those of \autoref{lem:telescope} for $w=u$ and $w'=u''$. Hence \autoref{lem:telescope} yields $q_1\alpha(u)q_2=q_1\alpha(u'')q_2$, as desired.

\begin{proof}[Proof of \autoref{lem:cbpol:getstrict}]
  We fix an index $i$ such that $1 \leq i \leq n$. Let us start with preliminary definitions and remarks. For $0 \leq j \leq n$, we define $d_j = \projn{\w_j}$ and $s_j = \projm{\w_j}$. Since $\bar{p}$ is a \Wb-pattern, we know that $d_{j-1}e_j = d_{j-1}$ and $e_jd_j = d_j$ for $1\leq j\leq n$. Moreover, $u_j \in K_j$ and $K_j \in \Kb_j$, which is a \emph{tight} cover of $\projs{\w_j}$. Hence $u_j \in \projs{\w_j}$ and \autoref{lem:cbpol:wprops1} yields,
  \begin{equation}\label{eq:cbpol:myprop2}
    \eta(u_j) = d_j \quad \text{and} \quad \text{$(s_j,\alpha(u_j))$ is a \pol\Cs-pair for $\alpha$}\quad  \text{for $0 \leq j \leq n$}.
  \end{equation}
  Consider now an index $j$ such that $1 \leq j \leq n$. Since $\bar{p}$ is guarded, there exists $\w[u]_j \in \Wb^+$ such that $\projn{\w[u]_j} = e_j$, and $\projm{\w[u]_j}$ is an idempotent $g_j \in E(M)$ satisfying $s_{j-1}g_j = s_{j-1}$ and $g_js_j = s_j$.
  By \autoref{lem:cbpol:wprops1}, there exists a word $z_j\in A^*$ such that $\eta(z_j)=e_j$ and $\alpha(z_j)=g_j$.
Finally, $v_j,v'_j \in V_j$ and $V_j \in \Vb_j$, which is a \emph{tight} cover of $\eta\inv(e_j)$. Thus, $\eta(v_j) = \eta(v'_j) =\eta(z_j)$. Since the "\Cs-pairs" for $\alpha$ are exactly the "$\eta$-pairs" by definition of~$\eta$, we obtain:
  \begin{equation}\label{eq:cbpol:myprop1}
    \eta(v_j) = \eta(v'_j) = e_j \quad  \text{and\quad both\ } (g_j,\alpha(v_j))\text{ and }(g_j,\alpha(v'_j))\text{ are "\Cs-pairs" for }\alpha\text{ for }1 \leq j \leq n.
  \end{equation}
  Recall that $x_i = u_0v_1u_1 \cdots v_{i-1}u_{i-1}$ and $y_i = u^{}_iv'_{i+1} \cdots u_{n-1}v'_nu^{}_{n}$.
  It follows from~\eqref{eq:cbpol:myprop2} and~\eqref{eq:cbpol:myprop1} that $\eta(x_i) = d_0 e_1 d_1 \cdots e_{i-1} d_{i-1} = d_0 \cdots d_{i-1}$ and, symmetrically, $\eta(y_i) = d_i\cdots d_n$.

  \smallskip To prove $(q_1,d,q_2) < (q_1\alpha(x_i), e_i, \alpha(y_i)q_2)$, we first use \autoref{lem:cbpol:wprops1}~\ref{item:5} to obtain a word $\hat u_j$ such that $\eta(\hat u_j) = d_j$ and $\alpha(\hat u_j) = s_j$ for $0\leq j\leq n$. The desired strict inequality $(q_1,d,q_2) < (q_1\alpha(x_i), e_i, \alpha(y_i)q_2)$ will follow from \autoref{lem:noback} applied with $e = e_i$, $x = x_i$, $y = y_i$, $z = z_i$, $\hat x = \hat u_0\cdots \hat u_{i-1}$, $\hat y = \hat u_i\cdots \hat u_n$, $\tilde x = \hat u_0 v_1 \hat u_1 v_2 \cdots v_{i-1} \hat u_{i-1}$ and $\tilde y = \hat u_i v'_{i+1} \cdots v'_n \hat u_n$.

  To apply \autoref{lem:noback}, we have to check that its hypotheses are satisfied. Its standing hypothesis, which reads $\eta(x_i)e_i\eta(y_i)=d$, is true since $\eta(x_i)e_i\eta(y_i)=d_0\cdots d_{i-1}\cdot e_i\cdot d_i\cdots d_n=\projn{\overline{p}}=d$. For~\ref{itm:noback:1}, we have $\eta(z_i) = e_i$ and $\alpha(z_i) = g_i \in E(M)$. Moreover, using $d_{i-1} e_i = d_{i-1}$, we compute $\eta(\hat xz\hat y) = d_0\cdots d_{i-1} \cdot e_i \cdot d_i\cdots d_n = d$.

  Let us verify \ref{itm:noback:2}, starting with the first pair. We have $\alpha(\hat xz) = s_0\cdots s_{i-1} g_i = s_0\cdots s_{i-1}$. By the guarding identities $s_{j-1} g_j = s_{j-1}$ and $g_j s_j = s_j$, this equals $s_0g_1s_1g_2\cdots g_{i-1}s_{i-1}$. By \eqref{eq:cbpol:myprop1}, each $(g_j, \alpha(v_j))$ is a "\Cs-pair". \autoref{cor:polcpairs} then makes $(g_j, g_j\alpha(v_j)g_j)$ a "\pol\Cs-pair". Multiplying these by the trivial pairs $(s_j, s_j)$, using \autoref{cor:pairmult} for \pol\Cs, gives the "\pol\Cs-pair":
  \[
    (s_0\,g_1\,s_1\,g_2\cdots g_{i-1}\,s_{i-1}, \quad s_0\,g_1\alpha(v_1)g_1\,s_1\cdots g_{i-1}\alpha(v_{i-1})g_{i-1}\,s_{i-1}).
  \]
  By the guarding identities, the second component equals $s_0\alpha(v_1)s_1\cdots \alpha(v_{i-1})s_{i-1} = \alpha(\tilde x)$. Thus, $(\alpha(\hat xz), \alpha(\tilde x))$ is indeed a "\pol\Cs-pair".
  For the second pair of \ref{itm:noback:2}, we multiply the "\pol\Cs-pairs" $(s_j, \alpha(u_j))$ from \eqref{eq:cbpol:myprop2} with the trivial pairs $(\alpha(v_j), \alpha(v_j))$. This gives $(\alpha(\tilde x), \alpha(x_i))$ as a "\pol\Cs-pair".

  Item \ref{itm:noback:3} is symmetric to \ref{itm:noback:2}, using $\alpha(z\hat y) = g_i s_i\cdots s_n = s_i\cdots s_n$. Here, we use \eqref{eq:cbpol:myprop1} for the words $v'_j$, noting that $\eta(v'_j) = e_j = \eta(z_j)$.

  Finally, for~\ref{itm:noback:4} we compute $\alpha(\hat xz\hat y) = s_0\cdots s_{i-1} \cdot g_i \cdot s_i\cdots s_n = s_0\cdots s_n = \projm{\overline{p}} = s \in \barS$.
\end{proof}

\subsection{Proof of \autoref{prop:cbpol:genmain}: Step~\ref{itm:step2}}

After Step~\ref{itm:step1}, we have a $(q_1,q_2)$-safe \bpol\Cs-cover~$\Kbbar$ of $\alpha\inv(\barS) \cap \eta\inv(d)$.
To complete $\Kbbar$  into a $(q_1,q_2)$-safe \bpol\Cs-cover of the whole language $\eta\inv(d)$, we define:
\[
  K' = \bigcup_{K \in \Kbbar} K,\quad K_{\bot} = \eta\inv(d) \setminus K' \quad \text{and} \quad \Kb = \{K_{\bot}\} \cup \Kbbar.
\]
Since $\eta$ is a "\Cs-morphism" and $K \in \bpol\Cs$ for all $K \in \Kbbar$, we have $K_{\bot} \in \bpol\Cs$. Therefore, \Kb is a \bpol\Cs-cover of $\eta\inv(d)$ by definition. We prove that it is $(q_1,q_2)$-safe.

Let $K \in \Kb$, $w,w' \in K$, $p = \alpha(w)$ and $p' = \alpha(w')$. We have to show that $q_1 p q_2= q_1 p' q_2$. If $K \in \Kbbar$, this is immediate since $\Kbbar$ is $(q_1,q_2)$-safe. We now assume that  $K = K_{\bot}$.

By definition of $K_{\bot}$, we know that $w,w' \in \eta\inv(d)$ and $w,w' \not\in \bigcup_{K \in \Kbbar} K$. Since $\Kbbar$ is a cover of $\alpha\inv(\barS) \cap \eta\inv(d)$, we get $p,p' \not\in \barS$. In other words, both $p$ and $p'$ stabilize $(q_1,d,q_2)$. We obtain witnesses $(x,x_1,x_2,x'_1,x'_2)$ and $(y,y_1,y_2,y'_1,y'_2)$ satisfying:
\begin{enumerate}[nosep]
  \item $\alpha(x),\alpha(y) \in E(M)$ and $\eta(x),\eta(y) \in E(N)$\hfill by \ref{itm:stab1}.
  \item $\eta(x_1xx_2) = \eta(y_1yy_2) = d$, $\eta(x) = \eta(x'_1)d\eta(x'_2)$ and $\eta(y) = \eta(y'_1)d\eta(y'_2)$\hfill by \ref{itm:stab2}.
  \item $q_1 = q_1\alpha(x_1xx'_1)= q_1\alpha(y_1yy'_1)$ and $q_2 = \alpha(x'_2xx_2)q_2 = \alpha(y'_2yy_2)q_2$\hfill by \ref{itm:stab3}.
  \item $\alpha(x_1xx_2) = p$ and $\alpha(y_1yy_2) = p'$\hfill by \ref{itm:stab3} as well.
\end{enumerate}
Let $e = \alpha(x)$, $f = \alpha(y)$, $q = \alpha(x'_1y^{}_1)$, $r = \alpha(y'_1x^{}_1)$, $s = \alpha(x^{}_2y'_2)$ and $t = \alpha(y^{}_2x'_2)$. Note that $e,f\in E(M)$ by the first point. The second one yields:
\[
  \eta(x) = \eta(x'_1y^{}_1yy^{}_2x'_2) \quad \text{and} \quad \eta(y) = \eta(y'_1x^{}_1xx^{}_2y'_2).
\]
Since $\eta(x),\eta(y) \in E(N)$, it follows that $(q,r,s,t,e,f)$ is an "$\eta$-swap" for $\alpha$. By definition of $\eta$, this implies that $(q,r,s,t,e,f)$ is a "\Cs-swap" for $\alpha$. Therefore, we may apply~\eqref{eq:genswap} to obtain,
\begin{equation} \label{eq:finalbpol}
  (eqfre)^\omega (esfte)^\omega =    (eqfre)^\omega qft(esfte)^\omega.
\end{equation}
Moreover, since $\alpha(x) \in E(M)$, observe that by the third assertion above we have:
\[
  \begin{array}{lllll}
    q_1\alpha(x_1x)eqfre & = & q_1 \alpha(x_1xx'_1y_1yy'_1x_1x) & = &q_1\alpha(x_1x) \\
    esfte\alpha(xx_2)q_2 & = & \alpha(xx_2y'_2yy_2x'_2xx_2)q_2 & = &\alpha(xx_2)q_2
  \end{array}
\]
Hence, we obtain $q_1\alpha(x_1x)\alpha(xx_2)q_2 = q_1\alpha(x_1x)qft\alpha(xx_2)q_2$ from~\autoref{eq:finalbpol} by multiplying by $q_1\alpha(x_1)$ on the left and by $\alpha(x_2)q_2$ on the right. Since $\alpha(x) = e \in E(M)$, this says exactly that:
\[
  q_1\alpha(x_1xx_2) q_2 =  q_1\alpha(x_1xx'_1y_1yy_2x'_2xx_2)q_2.
\]
Using the third assertion again, we get $q_1\alpha(x_1xx_2) q_2 =  q_1\alpha(y_1yy_2)q_2$. Since $\alpha(x_1xx_2) = p$ and $\alpha(y_1yy_2) = p'$, this says exactly that $q_1 p q_2= q_1 p' q_2$, completing the proof of \autoref{prop:cbpol:genmain}.

\section{Level one in group-based hierarchies}
\label{sec:bpolg}
In this section, we consider level one in hierarchies whose basis is a group "\vari" \Gs or its "\wsuit extension" $\Gs^+$, that is, the classes \bpol\Gs and $\bpol{\Gs^+}$. As announced in \autoref{sec:overview}, \autoref{thm:cargen} simplifies in this setting: \eqref{eq:bpolcapol} becomes redundant, and \eqref{eq:genswap} can be expressed with "\Gs-pairs".

\smallskip
In fact, we consider a larger family of classes, called \emph{"near-group" "\varis"}. They generalize both the group "\varis" and their "\wsuit extensions". This generalization allows us to precisely capture the hypotheses required to apply the techniques developed in the section.

\subsection{\texorpdfstring{"Near-group" "\varis"}{"Near-group" prevarieties}}

We say that a language $L\subseteq A^*$ is a \intro{near-group} language if it is recognized by a morphism $\alpha: A^* \to M$ such that the semigroup $S = \alpha(A^+)$ satisfies:
\begin{equation}\label{eq:ngv}
  e = (ese)^\omega \quad \text{for every $e \in E(S)$ and $s \in S$}.\tag{\tagLG}
\end{equation}
We say that a semigroup satisfying Property~\eqref{eq:ngv} is \intro{locally a group}. A \emph{"near-group" "\vari"} is a "\vari" consisting exclusively of "near-group" languages.

\begin{remark}
  From a language-theoretic standpoint, the notion of "near-group" "\vari" is \emph{ad~hoc}. We use it as a means to capture both the group "\varis" and their "\wsuit extensions" (see \autoref{lem:ngvtog} below). Nonetheless, the class of semigroups satisfying~\eqref{eq:ngv} occurs in semigroup theory, under the name \textup{\textsf{LG}} (see for instance \cite{EilenbergB,pingoodref}).
\end{remark}

We start with the following useful property of "near-group" "\varis".

\begin{lemma} \label{lem:ngv}
  Let \Cs be a "near-group" "\vari" and $\alpha: A^* \to M$ be a "\Cs-morphism". Then, the semigroup $S = \alpha(A^+)$ is "locally a group".
\end{lemma}

\begin{proof}
  We fix $e \in E(S)$ and $s \in S$. We have to show that $e = (ese)^\omega$. By hypothesis, we know that $\alpha\inv(e)$ is a "near-group" language.   Hence, $\alpha\inv(e)$ is recognized by a morphism $\beta: A^* \to N$ such that the semigroup $T = \beta(A^+)$ satisfies~\eqref{eq:ngv}.
  
  Since $e,s \in S$, there exist $u_e,u_s \in A^+$ with $\alpha(u_e) = e$ and $\alpha(u_s) = s$. Let $k = \omega(M) \times \omega(N)$ and $v_e = (u_e)^k$. Since $v_e,u_s \in A^+$, we know that $\beta(v_e) \in E(T)$ and $\beta(u_s)\in T$. Since $T$ satisfies~\eqref{eq:ngv}, we get $\beta(v_e) = \beta((v_eu_sv_e)^k)$. Finally, since $\alpha(v_e) = e$, we have $v_e \in \alpha\inv(e)$ and since $\alpha\inv(e)$ is recognized by $\beta$, we get $(v_eu_sv_e)^k\in\alpha\inv(e)$. Since $k$ is a multiple of $\omega(M)$, this implies that $e = (ese)^\omega$, completing the proof.
\end{proof}

\noindent We now connect "near-group" "\varis" to group "\varis" and their "\wsuit extensions".

\begin{lemma}\label{lem:ngvtog}
  Let \Gs be a group "\vari". Then, \Gs and $\Gs^+$ are "near-group" "\varis".
\end{lemma}

\begin{proof}
  We first consider $L \in \Gs$ and prove that $L$ is a "near-group" language. Since $L\in\Gs$, the language~$L$ is recognized by a morphism $\alpha: A^* \to G$ where $G$ is a finite group. Note that $\alpha(A^*)$ is also a group, so that one can assume $\alpha$ to be surjective. Since~$G$ is a group and $A$ is nonempty, $1_G$ has a preimage different from $\varepsilon$, which implies that $\alpha(A^+)=G$. Thus, $\alpha(A^+)$ clearly satisfies~\eqref{eq:ngv}, since $1_G$ is the only idempotent in $G$ and $g^\omega=1_G$ for every $g \in G$.
  
  \smallskip
  Now let $L \in \Gs^+$. We prove that $L$ is a "near-group" language. Since $L \in \Gs^+$, there exists $H \in \Gs$ such that $L = H \cup \{\veps\}$ or $L = H \cap A^+$. Since $H\in\Gs$, it is recognized by a morphism $\alpha: A^* \to G$ where $G$ is a finite group. Let $U_1 = \{1,0\}$ be the monoid defined by $11 = 1$ and $10 = 01 = 00 = 0$.  Let $\beta: A^* \to U_1$ be the morphism defined by $\beta(a) = 0$ for all $a \in A$. We have $\{\veps\} = \beta\inv(1)$ and $A^+ = \beta\inv(0)$. Consider the monoid $G \times U_1$ equipped with the componentwise multiplication. Define the morphism $\gamma: A^* \to G \times U_1$ by $\gamma(w) = (\alpha(w),\beta(w))$ for all $w \in A^*$. It follows from these definitions that $\gamma$ recognizes $L$. It remains to prove that the semigroup $S = \gamma(A^+)$ satisfies~\eqref{eq:ngv}. This is immediate since $S$ is isomorphic to the group~$\alpha(A^+)$.
\end{proof}

Our simplified characterization of \bpol\Cs when \Cs is a "near-group" "\vari" relies on the "\Cs-pair" relation but also on a new \emph{ad hoc} notion: the ``\Cs-strict'' elements, which we now define.

\medskip
\noindent
\textbf{\bCs-strict elements.} Consider a class \Cs and a morphism $\alpha: A^*\to M$. We say that an element $s \in M$ is \intro{\Cs-strict} for $\alpha$ if $\alpha\inv(s)$ is not \Cs-separable from $A^+$. We complete this definition with three simple statements. First, all elements in $M$ are necessarily "\Cs-strict", except possibly $1_M$.

\begin{fact} \label{lem:strict1}
  Let \Cs be a class and $\alpha: A^* \to M$ be a surjective morphism. Assume that $s \in M$ is not "\Cs-strict" for $\alpha$. Then, $s = 1_M$, $\alpha\inv(1_M) = \{\veps\}$ and $\{\veps\} \in \Cs$.
\end{fact}

\begin{proof}
  By hypothesis, $\alpha\inv(s)$ is \Cs-separable from $A^+$. In particular, $\alpha\inv(s) \cap A^+ = \emptyset$, hence $\alpha\inv(s)\subseteq\{\varepsilon\}$. Since $\alpha$ is surjective, we have $\alpha\inv(s) \neq \emptyset$. Therefore, $\alpha\inv(s)=\{\veps\}$, so that $s = 1_M$ and $\alpha\inv(1_M) = \{\veps\}$. It also follows that $\{\veps\}$ is \Cs-separable from $A^+$. Thus, we get $\{\veps\} \in\Cs$.
\end{proof}

We now connect "\Cs-strict" elements to "\Cs-morphism"s.

\begin{fact} \label{lem:strict2}
  Let \Cs be a "\vari" and $\alpha: A^* \to M$ be a morphism. Let $s \in M$ be "\Cs-strict" for $\alpha$. For every "\Cs-morphism" $\eta: A^* \to N$, there exists $u \in A^*$ such that $\alpha(u) = s$ and $\eta(u)\in \eta(A^+)$.
\end{fact}

\begin{proof}
  By hypothesis, $\alpha\inv(s)$ is not \Cs-separable from $A^+$ and since $\eta$ is a "\Cs-morphism", no language recognized by $\eta$ can separate $\alpha\inv(s)$ from $A^+$. This yields $u,v \in A^*$ such that $\eta(u) = \eta(v)$, $\alpha(u) = s$ and $v \in A^+$. Hence, $\eta(u) = \eta(v) \in \eta(A^+)$, as desired.
\end{proof}

We finally describe the "\Gs-strict" and "$\Gs^+$-strict" elements when the class \Gs is a group "\vari".

\begin{fact} \label{lem:cbpol:strictg}
  Let \Gs be a group "\vari" and $\alpha: A^* \to M$ be a surjective morphism. Then, every $s \in M$ is "\Gs-strict" for $\alpha$. Moreover, an element $s \in M$ is "$\Gs^+$-strict" for $\alpha$ if and only if $s \in \alpha(A^+)$.
\end{fact}

\begin{proof}
  The first assertion follows from \autoref{lem:strict1} and from the fact that $\{\veps\}$ is \emph{not} a~group language.
  For the second, let $s \in M$. If $s \in \alpha(A^+)$, then $\alpha\inv(s)$ is not $\Gs^+$-separable from $A^+$, which implies that $s$ is "$\Gs^+$-strict". For the converse implication, we prove the contrapositive: if $s \not\in \alpha(A^+)$, then $s$ is not "$\Gs^+$-strict" for $\alpha$. Since $\alpha$ is surjective, the hypothesis that $s \not\in \alpha(A^+)$ yields $\alpha\inv(s) = \{\veps\}$. Since $\{\veps\} \in \Gs^+$, it follows that $\alpha\inv(s)$ is $\Gs^+$-separable from $A^+$, hence $s$ is not "$\Gs^+$-strict" for $\alpha$.
\end{proof}

We are ready to characterize \bpol\Cs for a "near-group" "\vari" \Cs by either of two equational properties. The first is taken directly from \autoref{thm:cargen}: we prove that in this case, \autoref{eq:genswap} alone suffices to characterize \bpol\Cs. The second, \eqref{eq:ngcar}, is new.

\begin{theorem}\label{thm:cbpol:ngcar}
  Let \Cs be a "near-group" "\vari", and $\alpha: A^* \to M$ be a surjective morphism. The following three properties are equivalent:
  \begin{enumerate}
    \item $\alpha$ is a \bpol\Cs-morphism.
    \item $\alpha$ satisfies the following property:
    \[
      \begin{array}{c}
        (eqfre)^\omega (esfte)^\omega = (eqfre)^\omega qft (esfte)^\omega \\
        \text{for all "\Cs-swaps" $(q,r,s,t,e,f) \in M^6$ such that $e,f \in  E(M)$}.
      \end{array} \tag{\ref{eq:genswap}}
    \]
    \item $\alpha$ satisfies the following property:
    \begin{equation}\label{eq:ngcar}
      \begin{array}{c}
        (eqfre)^{\omega}(esfte)^{\omega+1} = (eqfre)^{\omega}qft(esfte)^{\omega} \\ \text{for all "\Cs-pairs" $(q,s) \in M^2$, $r,t \in M$ and "\Cs-strict" idempotents $e,f \in E(M)$}.\tag{\tagBPNG}
      \end{array}
    \end{equation}
  \end{enumerate}
\end{theorem}

\begin{remark}
  Note the asymmetry in~\eqref{eq:ngcar}: one of the blocks is raised to the exponent $\omega+1$. Since $(eqfre)^\omega$ ends with $e$ and $(esfte)^\omega$ starts with $e$, an equivalent and more balanced presentation is $(eqfre)^{\omega}sft(esfte)^{\omega} = (eqfre)^{\omega}qft(esfte)^{\omega}$. It is also equivalent to the following form:
  \begin{equation}\label{eq:ngcar2}
    (eqfre)^{\omega}s(ftesf)^{\omega}=(eqfre)^{\omega}q(ftesf)^{\omega}.\tag{\tagBPNGp}
  \end{equation}
  That is, the members of the "\Cs-pair" $(q, s)$ may be exchanged in the context $((eqfre)^{\omega},\ (ftesf)^{\omega})$.
  Indeed, multiplying~\eqref{eq:ngcar2} on the right by $te$ yields~\eqref{eq:ngcar} and multiplying~\eqref{eq:ngcar} on the right by $s(ftesf)^{\omega-1}$ yields~\eqref{eq:ngcar2}.

\end{remark}

Before we present the proof of \autoref{thm:cbpol:ngcar}, let us discuss its consequences. It implies that for every "near-group" "\vari" \Cs with decidable separation, the class \bpol\Cs has decidable membership. Indeed, given as input a regular language $L$, one can compute its syntactic morphism~$\alpha$. Since \Cs-separation is decidable, one can then compute all "\Cs-pairs" for~$\alpha$ by \autoref{lem:septopairs} and in the same way, compute all "\Cs-strict" elements. One can therefore decide whether~\eqref{eq:ngcar} holds by testing all possible combinations. By \autoref{thm:cbpol:ngcar}, this decides whether $L\in\bpol\Cs$. 

\begin{corollary} \label{cor:cbpol:ngcar}
  Let \Cs be a "near-group" "\vari" with decidable separation. Then, \bpol\Cs has decidable membership.
\end{corollary}

We turn to the proof of \autoref{thm:cbpol:ngcar}. It follows from \autoref{thm:cargen}.

\begin{proof}[Proof of \autoref{thm:cbpol:ngcar}]
  Let \Cs be a "near-group" "\vari" and $\alpha: A^* \to M$ be a surjective morphism. We prove $1 \Rightarrow 2 \Rightarrow 3\Rightarrow 1$. The implication $1\Rightarrow 2$ is an immediate consequence of \autoref{prop:genswap}. We focus on the other two.
  
  \medskip
  \noindent
  \textbf{Implication $\mathbf{2 \Rightarrow 3}$.} Assume that $\alpha$ satisfies~\eqref{eq:genswap}. Let $q,r,s,t \in M$ and $e,f \in E(M)$ such that $(q,s)$ is a "\Cs-pair" and $e,f$ are "\Cs-strict". To establish that \eqref{eq:ngcar} holds for these elements of $M$, we use \eqref{eq:ngv} to build a "\Cs-swap" from $q,r,s,t,e,f$, and then apply~\eqref{eq:genswap} to it.

  \smallskip
  \autoref{lem:witness} yields a "\Cs-morphism" $\eta: A^* \to N$ such that the "\Cs-swaps" for $\alpha$ are  the "$\eta$-swaps" for~$\alpha$ (since \Cs is a "\vari", one can take $N$ unordered, by \autoref{lem:cmorphbool}). Let $S = \eta(A^+)$. Since \Cs is a "near-group" "\vari", $S$ is "locally a group"  by \autoref{lem:ngv}. Let $k = \omega(S) \times \omega(M)$.
  
  \smallskip
  By assumption, $\alpha$ is surjective. Therefore, there exist words $z_r,z_t \in A^*$ such that $\alpha(z_r) = r$ and $\alpha(z_t) = t$. Since $(q,s)$ is a "\Cs-pair" and $\eta$ is a "\Cs-morphism", \autoref{lem:pairmor} yields $z_q,z_s \in A^*$ with:
  \[
    \eta(z_q) = \eta(z_s),\quad \alpha(z_q) = q, \text{\quad and\quad }\alpha(z_s) = s.
  \]
  Since $e,f \in E(M)$ are "\Cs-strict" and $\eta$ is a "\Cs-morphism", \autoref{lem:strict2} gives $z_e \in \alpha\inv(e)$, $z_f \in \alpha\inv(f)$ and $z'_e,z'_f \in A^+$ such that $\eta(z_e) = \eta(z'_e)$ and $\eta(z_f) = \eta(z'_f)$. Therefore, $\eta(z_e),\eta(z_f) \in S$. More generally, words containing $z_e$ or $z_f$ as a factor have an $\eta$-image in~$S$. We construct such words $y_p$ for $p\in\{q,r,s,t,e,f\}$ and show that $(\alpha(y_q),\alpha(y_r),\alpha(y_s),\alpha(y_t),\alpha(y_e),\alpha(y_f))$ is a "\Cs-swap" for~$\alpha$.

  We first define $y_e = z_e^{k}$ and $y_f = z_f^{k}$. Since $y_e$ (resp.\ $y_f$) contains $z_e$ (resp.\ $z_f$) as a factor, we have $\eta(y_e),\eta(y_f) \in S$, and by choice of $k$, we get $\eta(y_e),\eta(y_f) \in E(S)$. Furthermore, since $e,f \in E(M)$, we have $\alpha(y_e) = e$ and $\alpha(y_f) = f$. Let
  \[
    y_q = y_ez_qy_f \text{ and } y_s = y_ez_sy_f.
  \]
  Since $\eta(z_q) = \eta(z_s)$, we have $\eta(y_q) = \eta(y_s)$. Also, $\alpha(y_q) = eqf$ and $\alpha(y_s) = esf$. Now let
  \[
    y_r = (y_fz_ry_ey_qy_f)^{k-1}y_fz_ry_e \quad \text{and} \quad y_t = y_fz_ty_e(y_ey_sy_fz_ty_e)^{k-1}.
  \]
  We have $\alpha(y_r) = (freqf)^{k-1}fre$ and $\alpha(y_t) = fte(esfte)^{k-1}$, and, using $\eta(y_e),\eta(y_f) \in E(S)$:
  \[
    \eta(y_ry_ey_q) = \eta((y_fz_ry_ez_qy_f)^{k}) \quad \text{and} \quad \eta(y_sy_fy_t) = \eta((y_ez_sy_fz_ty_e)^{k}).
  \]
  As noted above, $\eta(y_ry_ey_q),\eta(y_sy_fy_t)\in S$. Since $\eta(y_e),\eta(y_f) \in E(S)$, $k$ is a multiple of $\omega(S)$ and $S$ is "locally a group", it follows by \eqref{eq:ngv} that  $\eta(y_f)=\eta(y_ry_ey_q)$ and $\eta(y_e)=\eta(y_sy_fy_t)$. Additionally, recall that we have $\eta(y_q) = \eta(y_s)$ by definition. Therefore, we obtain:
  \[
    \eta(y_ry_ey_s) = \eta(y_f) \text{ and } \eta(y_qy_fy_t) = \eta(y_e).
  \]
  Since $\eta(y_e)$ and $\eta(y_f)$ are idempotent, it follows that $(\alpha(y_q),\alpha(y_r),\alpha(y_s),\alpha(y_t),\alpha(y_e),\alpha(y_f))$  is an "$\eta$-swap" for $\alpha$. By choice of $\eta$, it is also a "\Cs-swap" for~$\alpha$. The value of this "\Cs-swap" is $(eqf,(freqf)^{k-1}fre,esf,fte(esfte)^{k-1},e,f)$. Since $\alpha$ satisfies~\eqref{eq:genswap}, we get:
  \[
    ((eqfre)^{k})^\omega ((esfte)^{k})^\omega = ((eqfre)^{k})^\omega eqfte(esfte)^{k-1} ((esfte)^{k})^\omega.
  \]
  This simplifies as $(eqfre)^\omega (esfte)^\omega = (eqfre)^\omega qft(esfte)^{2\omega-1}$, since $k$ was chosen as a multiple of $\omega(M)$. Multiplying by $esfte$ on the right, we get:
  \[
    (eqfre)^{\omega}(esfte)^{\omega+1} = (eqfre)^{\omega}qft(esfte)^{\omega}.
  \]
  This completes the proof of the implication $2 \Rightarrow 3$.
  
  \medskip
  \noindent
  \textbf{Implication $\mathbf{3 \Rightarrow 1}$.} Assuming that $\alpha$ satisfies~\eqref{eq:ngcar}, we prove that $\alpha$ is a \bpol\Cs-morphism. By \autoref{thm:cargen}, it suffices to prove that $\alpha$ satisfies~\eqref{eq:bpolcapol} and~\eqref{eq:genswap}.

  We first prove that $\alpha$ satisfies~\eqref{eq:bpolcapol}. Fix $s,t \in M$ and $e \in E(M)$ such that $(e,s) \in M^2$ is a "\Cs-pair".  We have to show that $(esete)^{\omega+1} = (esete)^{\omega}t(esete)^{\omega}$. We distinguish two cases, depending on whether $e$ is "\Cs-strict" or not. If $e$ is \emph{not} "\Cs-strict" for $\alpha$, then  \autoref{lem:strict1} entails that $e= 1_M$, $\alpha\inv(e) = \{\veps\}$ and $\{\veps\} \in \Cs$. Since $(e,s)$ is a "\Cs-pair", it follows that $\{\veps\}$ is not \Cs-separable from $\alpha\inv(s)$ and since $\{\veps\} \in \Cs$, this yields $\veps \in \alpha\inv(s)$. Hence, we obtain $e = s = 1_M$. Therefore, the desired equality reduces to $t^{\omega+1} = t^{\omega+1}$, completing the proof in this case. Assume now that $e$ is "\Cs-strict" for~$\alpha$. Since $(e,s) \in M^2$ is a "\Cs-pair", applying~\eqref{eq:ngcar} for $f = q = r = e$ yields,
  \[
    (eeeee)^\omega (esete)^{\omega+1} = (eeeee)^\omega eet (esete)^{\omega}.
  \]
  Since $e \in E(M)$, this yields $(esete)^{\omega+1} = et (esete)^{\omega}$. It now suffices to multiply by $(esete)^{\omega}$ on the left to obtain $(esete)^{\omega+1} = (esete)^{\omega}t(esete)^{\omega}$, which is exactly~\eqref{eq:bpolcapol}.
  
  \medskip

  We now prove that $\alpha$ satisfies~\eqref{eq:genswap}. Let $(q,r,s,t,e,f) \in M^6$ be a "\Cs-swap" with $e,f \in E(M)$. We have to prove that $(eqfre)^\omega (esfte)^\omega = (eqfre)^\omega qft (esfte)^\omega$. We consider two cases.

  Assume first that $e$ is not "\Cs-strict". We claim that $q = r = s = t = e = f = 1_M$, making the desired equality trivial (by symmetry, the same conclusion will hold if $f$ is not "\Cs-strict").  \autoref{lem:strict1} implies that $e = 1_M$, $\alpha\inv(1_M) = \{\veps\}$ and $\{\veps\}\in \Cs$. Since $\{\veps\}\in \Cs$, there exists a "\Cs-morphism" $\gamma:A^*\to N$ recognizing $\{\veps\}$. Therefore $\gamma\inv(1_N)=\gamma\inv(\gamma(\varepsilon))=\{\veps\}$. Since $(q,r,s,t,e,f) \in M^6$ is a "\Cs-swap", it is a $\gamma$-swap by definition, and there exist words $v_p\in\alpha\inv(p)$ for $p\in\{q,r,s,t,e,f\}$ with $\gamma(v_rv_ev_s)=\gamma(v_f)$ and $\gamma(v_qv_fv_t)=\gamma(v_e)$. We have $v_e\in\alpha\inv(e)=\alpha\inv(1_M)=\{\veps\}$, whence $v_e=\veps$. From $\gamma(v_qv_fv_t)=\gamma(v_e)=1_N$, we get $v_q=v_f=v_t=\veps$, and from $\gamma(v_rv_ev_s)=\gamma(v_f)$, we get $v_r=v_s=\veps$. Therefore, for all $p\in\{q,r,s,t,e,f\}$, we have $p=\alpha(v_p)=1_M$, as announced.

  Assume now that both $e$ and $f$ are "\Cs-strict". \autoref{lem:pairmor} gives a "\Cs-morphism" $\eta: A^* \to N$ such that the "\Cs-pairs" are the "$\eta$-pairs". Let $S = \eta(A^+)$. Since \Cs is a "near-group" "\vari", \autoref{lem:ngv} implies that $S$ is "locally a group". Since $(q,r,s,t,e,f)$ is an "$\eta$-swap", there exist $u_p \in \alpha\inv(p)$ for $p\in\{q,r,s,t,e,f\}$ with $\eta(u_e),\eta(u_f) \in E(N)$, $\eta(u_ru_eu_s) = \eta(u_f)$ and $\eta(u_qu_fu_t) = \eta(u_e)$.
  
  Assume that either $\eta(u_e) \not\in S$ or $\eta(u_f) \not\in S$. We prove that $q, r,s,t, e$ and $f$ are all equal to~$1_M$. By symmetry, we need only consider the case  $\eta(u_e) \not\in S$. Since $S = \eta(A^+)$, this implies that $u_e=\veps$ and $\eta\inv(1_N)=\{\veps\}$, yielding $\eta(u_e)= 1_N$.
  From $\eta(u_qu_fu_t) = \eta(u_e)=1_N$ and $\eta\inv(1_N)=\{\veps\}$, we deduce $u_q=u_f=u_t=\varepsilon$ and from $\eta(u_ru_eu_s) = \eta(u_f)=1_N$, we deduce $u_r=u_s=\varepsilon$. This shows that $q = r = s = t = e = f = 1_M$, as announced.

  Finally, assume that $\eta(u_e),\eta(u_f) \in S$. Let $k = \omega(M)\omega(N)$ and $z_s = (u_eu_su_fu_tu_e)^{k-1}u_eu_su_f$. This~gives:
  \[
    \eta(z_su_fu_tu_e) = \eta((u_eu_su_fu_tu_e)^{k}).
  \]
  Since $\eta(u_e)$ is an idempotent in $S$ and $S$ is "locally a group", this yields $\eta(u_e)=\eta(z_su_fu_tu_e)$.  Since we also know that $\eta(u_qu_fu_t) = \eta(u_e)$, we get $\eta(z_su_fu_tu_e) = \eta(u_qu_fu_tu_e)$. It then follows that
  \[
    \eta(z_s(u_fu_tu_eu_f)^k) = \eta(u_q(u_fu_tu_eu_f)^k).
  \]
  As $\eta(u_f) \in E(S)$ and $S$ is "locally a group", we get $\eta((u_fu_tu_eu_f)^k) = \eta(u_f)$, so $\eta(z_su_f) = \eta(u_qu_f)$. By definition of $\eta$, it follows that $(\alpha(u_qu_f),\alpha(z_su_f))$ is a "\Cs-pair" for $\alpha$. This says exactly that $(qf,(esfte)^{k-1}esf)$ is a "\Cs-pair" for $\alpha$. Thus, since $e$ and $f$ are "\Cs-strict", it follows from~\eqref{eq:ngcar} that
  \[
    (e\cdot qf\cdot f\cdot r\cdot e)^\omega (e\cdot (esfte)^{k-1}esf\cdot f\cdot t\cdot e)^{\omega+1} =  (e\cdot qf\cdot f\cdot r\cdot e)^\omega  qf\cdot f\cdot t (e\cdot(esfte)^{k-1}esf\cdot f\cdot t\cdot e)^{\omega}.
  \]
  Since $k$ is a multiple of $\omega(M)$, this says that $(eqfre)^\omega (esfte)^\omega = (eqfre)^\omega qft (esfte)^\omega$.
\end{proof}

\subsection{\texorpdfstring{Group "\varis" and their "\wsuit extensions"}{Group prevarieties and their well-suited extensions}}

We now consider the classes \bpol{\Gs} and \bpol{\Gs^+} when the class \Gs is a \emph{group "\vari"}. By \autoref{lem:ngvtog}, both \Gs and $\Gs^+$ are "near-group" "\varis".  Hence, we may handle membership for \bpol{\Gs} and $\bpol{\Gs^+}$ with \autoref{thm:cbpol:ngcar}. However, the characterization simplifies in both cases. Indeed, in view of \autoref{lem:cbpol:strictg}, we may describe the \Gs- and "$\Gs^+$-strict" elements directly. This yields specialized algebraic characterizations of the classes \bpol{\Gs} and \bpol{\Gs^+} when \Gs is a group "\vari".  First, for a group "\vari" \Gs, \autoref{lem:cbpol:strictg} yields the following immediate corollary of \autoref{thm:cbpol:ngcar}.

\begin{theorem} \label{thm:gone}
  Let \Gs be a group "\vari" and $\alpha: A^* \to M$ be a surjective morphism. The following two properties are equivalent:
  \begin{enumerate}[nosep]
    \item $\alpha$ is a \bpol{\Gs}-morphism.
    \item $\alpha$ satisfies the following property:
    \begin{equation}\label{eq:cbpol:gone}
      \begin{array}{c}
        (qr)^{\omega}(st)^{\omega+1} = (qr)^{\omega}qt(st)^{\omega} \\
        \text{for every $q,r,s,t \in M$ such that $(q,s)$ is a "\Gs-pair".}\tag{\tagBPG}
      \end{array}
    \end{equation}
  \end{enumerate}
\end{theorem}

\begin{proof}
  If $\alpha$ is a \bpol{\Gs}-morphism, then \autoref{thm:cbpol:ngcar} implies that $\alpha$ satisfies~\eqref{eq:ngcar} for $\Cs = \Gs$. Moreover, since \Gs is a group "\vari", \autoref{lem:cbpol:strictg} implies that $1_M$ is "\Gs-strict". Hence, the special case of~\eqref{eq:ngcar} when $e = f = 1_M$ implies that $\alpha$ satisfies~\eqref{eq:cbpol:gone}.
  
  Conversely, assume that $\alpha$ satisfies~\eqref{eq:cbpol:gone}. We prove that it satisfies~\eqref{eq:ngcar} for $\Cs = \Gs$. In view of \autoref{thm:cbpol:ngcar}, it will follow that $\alpha$ is a \bpol{\Gs}-morphism. Consider a "\Gs-pair" $(q,s) \in M^2$, $r,t \in M$ and two idempotents $e,f \in E(M)$ that are "\Gs-strict". We have to establish the equality $(eqfre)^{\omega}(esfte)^{\omega+1} = (eqfre)^{\omega}qft(esfte)^{\omega}$. Since $(q,s)$ is a "\Gs-pair", we may apply~\eqref{eq:cbpol:gone} in the case where the variables $r$ and $t$ have been replaced by $fre$ and $fte$. This yields the equality $(qfre)^{\omega}(sfte)^{\omega+1} = (qfre)^{\omega}qfte(sfte)^{\omega}$. We multiply by $e$ on the left. Using the fact that $e$ is idempotent, we obtain $(eqfre)^{\omega}(esfte)^{\omega+1} = (eqfre)^{\omega}qft(esfte)^{\omega}$, as desired.
\end{proof}

\autoref{thm:gone} implies that if a group "\vari" \Gs has decidable \emph{separation}, then \bpol{\Gs} has decidable \emph{membership}. This generalizes an earlier result by Steinberg~\cite{Steinberg01}, which implies the same reduction but only when \Gs is a \emph{variety} of group languages. That is, \Gs must be a "\vari" of group languages that is additionally closed under \emph{inverse image} (given two alphabets $A$ and $B$ and a morphism $\gamma: A^* \to B^*$, if $L$ is a language in \Gs over the alphabet $B$, then $\gamma\inv(L)$ must belong to \Gs as well). Among the important group "\varis" introduced in \autoref{sec:hiera}, \stzer, \abg and \grp are varieties, but \md is not.

\begin{corollary} \label{cor:gone}
  Let \Gs be a group "\vari" with decidable separation. Then, \bpol{\Gs} has decidable membership.
\end{corollary}

Naturally, \autoref{thm:gone} can also be used to reprove well-known specialized characterizations of particular classes \bpol{\Gs}. This includes the characterization of \bpol{\stzer} by Simon~\cite{simonthm} and the characterization of \bpol{\md} by Chaubard, Pin and Straubing~\cite{ChaubardPS06}. Let us illustrate \autoref{thm:gone} with examples.

\begin{example}\label{ex:notbpolmod}
  Let $A= \{a,b,c\}$ and $L=(bb)^* (c+ba)c^*$. The picture below shows its minimal automaton (left, sink state omitted) and the Cayley graph of its syntactic morphism (right):\footnote{All the computations were carried out with MeSCaL~\cite{pzmescal1}, a software tool for solving membership problems.}
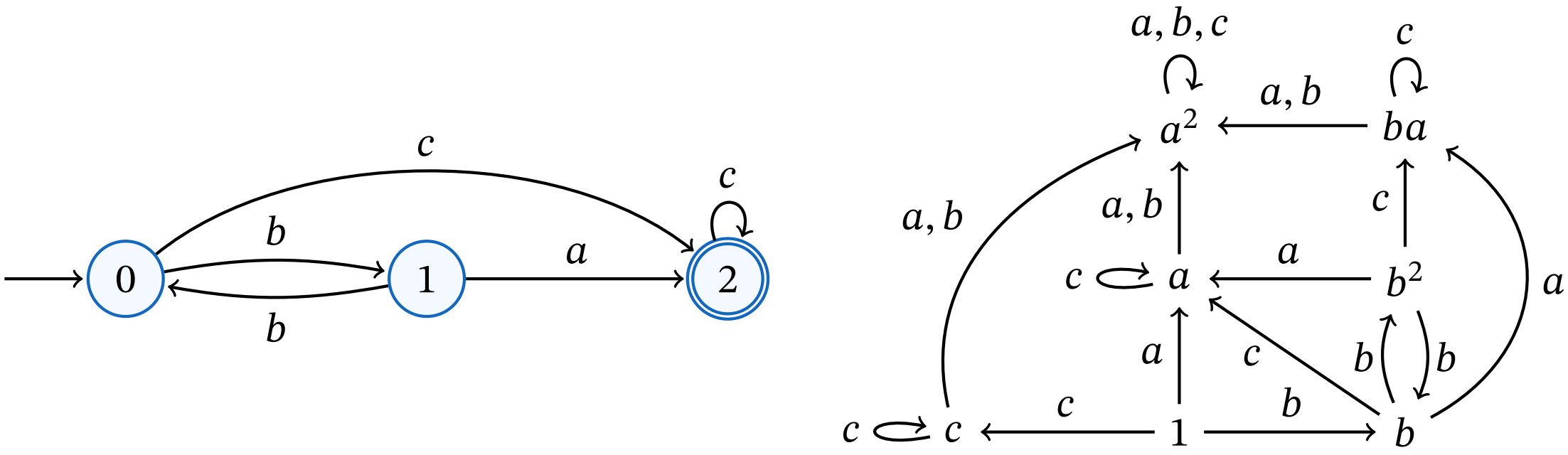
  \begin{center}
    \begin{tikzpicture}[yscale=0.95,xscale=1.4]
      \begin{scope}[xshift=-7cm,yshift=1.5cm]
        \node[state,initial] (0) at (0,0) {$0$};
        \node[state] (1) at (2,0) {$1$};
        \node[state,accepting] (2) at (4,0) {$2$};
        \draw[trans] (0) to [bend left=15] node[above] {$b$} (1);
        \draw[trans] (0) to [bend left=50] node[above] {$c$} (2);
        \draw[trans] (1) to [bend left=15] node[below] {$b$} (0);
        \draw[trans] (1) to node[above] {$a$} (2);
        \draw[trans] (2) to [loop above] node[above] {$c$} (2);
      \end{scope}
      \node (n0) at (0,0) {$1$};
      \node (n1) at (0,1.5) {$a$};
      \node (n2) at (1.5,0) {$b$};

      \node (n3) at (-1.5,0) {$c$};
      \node (n4) at (0,3) {$a^{2}$};
      \node (n5) at (1.5,3) {$ba$};
      \node (n6) at (1.5,1.5) {$b^{2}$};
      \draw[trans] (n0) to node[left] {$a$} (n1);
      \draw[trans] (n0) to node[above] {$b$} (n2);
      \draw[trans] (n0) to node[above] {$c$} (n3);
      \draw[trans] (n1) to [loop left] node[left] {$c$} (n1);
      \draw[trans] (n1) to node[left] {$a,b$} (n4);
      \draw[trans] (n2) to node[left=1.5mm] {$c$} (n1);
      \draw[trans] (n2) to [bend right=50] node[right] {$a$} (n5);
      \draw[trans] (n2) to [bend left=15] node[left=-2pt] {$b$} (n6);
      \draw[trans] (n3) to [loop left] node[left] {$c$} (n3);
      \draw[trans] (n3) to [bend left=35] node[above left] {$a,b$} (n4);
      \draw[trans] (n4) to [loop above] node[above] {$a,b,c$} (n4);
      \draw[trans] (n5) to node[above] {$a,b$} (n4);
      \draw[trans] (n5) to [loop above] node[above] {$c$} (n5);
      \draw[trans] (n6) to node[above] {$a$} (n1);
      \draw[trans] (n6) to [bend left=15] node[right=-2pt] {$b$} (n2);
      \draw[trans] (n6) to node[left] {$c$} (n5);
    \end{tikzpicture}
  \end{center}
  Since the elements $b,c$ of the monoid have preimages of the same length, $(b,c)$ is a \md-pair. However, we have $(b\ b)^{\omega}  (c\ c)^{\omega+1} = ba \neq a = (b\ b)^{\omega} b\ c (c\ c)^{\omega}$. Hence, \eqref{eq:cbpol:gone} is not satisfied for $\Gs = \md$ and \autoref{thm:gone} implies that $(bb)^* (c+ba)c^* \not\in \bpol{\md}$. On the other hand, one can use again \autoref{thm:gone} to verify that $(bb)^* (c+ba)c^* \in \bpol{\abg}$. Alternatively, one can note that $(bb)^* (c+ba)c^*=\bigl(b^*c^+\cap\{w\in A^*\mid|w|_b\text{ is even}\}\bigr)\cup\bigl(b^*ac^*\cap\{w\in A^*\mid|w|_b\text{ is odd}\}\bigr)$. Both $b^*c^+$ and $b^*ac^*$ belong to \bpol\stzer and the other two involved languages are in $\bpol{\abg}$.
\end{example}

\begin{example}
  Consider the language $L=bb^*a(a + b)^*$ over the alphabet $A=\{a,b\}$. The Cayley graph of its syntactic monoid is given in \autoref{exa:cayley} (this Cayley graph happens to be isomorphic to the minimal automaton of $L$). Clearly, $L\in\pol\dotzer$, since $L=\{\veps\}bA^*\cap A^*aA^*$. However, $L\notin \bpol\grp$. Indeed, for every "\grp-morphism" $\eta:A^*\to G$, we have $\eta(a^{\omega(G)})=1_G=\eta(\veps)$. Since $\alpha\inv(a)=aA^*$, this implies that $(1,a)$ is a "\grp-pair". In \eqref{eq:cbpol:gone}, we  choose for $(q,s)$ the "\grp-pair" $(1,a)$, for $t$ the element $b$, and $r=e=f=1_M$. The left side evaluates to $a^\omega(ba)^{\omega+1}=a$. The right side evaluates to $t(st)^\omega=b(ab)^\omega=ba\neq a$. Thus, \eqref{eq:cbpol:gone} fails and $L\notin \bpol\grp$.
\end{example}

For classes of the form $\Gs^+$, \autoref{lem:cbpol:strictg} yields the following corollary of \autoref{thm:cbpol:ngcar}.

\begin{theorem}  \label{thm:gpone}
  Let \Gs be a group "\vari", $\alpha: A^* \to M$ be a surjective morphism and $S = \alpha(A^+)$. The following two properties are equivalent:
  \begin{enumerate}[nosep]
    \item $\alpha$ is a $\bpol{\Gs^+}$-morphism.
    \item $\alpha$ satisfies the following property:
    \begin{equation}\label{eq:cbpol:gpone}
      \begin{array}{c}
        (eqfre)^{\omega}(esfte)^{\omega+1} = (eqfre)^{\omega}qft(esfte)^{\omega} \\ \text{for all $q,r,s,t \in M$ and $e,f \in E(S)$ such that $(q,s)$ is a "\Gs-pair".}\tag{\tagBPGP}
      \end{array}
    \end{equation}
  \end{enumerate}
\end{theorem}

\begin{proof}
  Assume first that $\alpha$ is a \bpol{\Gs^+}-morphism. We show that it satisfies~\eqref{eq:cbpol:gpone}. Fix $q,r,s,t \in M$ and $e,f \in E(S)$ such that $(q,s)$ is a "\Gs-pair". Since $e,f \in S = \alpha(A^+)$, \autoref{lem:cbpol:strictg} implies that $e$ and $f$ are "$\Gs^+$-strict". We prove that $(eq,es)$ is a $\Gs^+$-pair. This will allow us to apply \autoref{thm:cbpol:ngcar} with $\Cs=\Gs^+$, yielding $(e(eq)fre)^{\omega}(e(es)fte)^{\omega+1} = (e(eq)fre)^{\omega}(eq)ft(e(es)fte)^{\omega}$, by~\eqref{eq:ngcar}. This is exactly~\eqref{eq:cbpol:gpone}, since $e$ is idempotent.

  To show that $(eq,es)$ is a $\Gs^+$-pair, we fix $K \in \Gs^+$ such that $\alpha\inv(eq) \subseteq K$ and show that $K$ intersects $\alpha\inv(es)$. By definition of $\Gs^+$, there exists $L\in\Gs$ such that either $K = L \cup \{\veps\}$ or $K = L \cap A^+$. Let $\eta: A^* \to G$ be the syntactic morphism of $L$. By \autoref{prop:synmemb}, $\eta$ is a "\Gs-morphism". Moreover, since $L\in \Gs$ and \Gs is a group "\vari", the syntactic monoid $G$ of $L$ is a group. From the "\Gs-pair" $(q,s)$, \autoref{lem:pairmor} yields $u',v' \in A^*$ such that $\alpha(u') = q$, $\alpha(v') = s$ and $\eta(u') = \eta(v')$. Since $e \in E(S)$, there exists a nonempty word $x \in A^+$ such that $\alpha(x) = e$. Let $k = \omega(G)$, $u = x^k u' \in A^+$ and $v = x^k v' \in A^+$. Since $e$ is idempotent, we have $\alpha(u) = eq$ and $ \alpha(v) = es$. Moreover, since $G$ is a group, we have $\eta(x^k) = 1_G$, which yields $\eta(u) = \eta(u') = \eta(v') = \eta(v)$. Since $\alpha(u) = eq$ and $\alpha\inv(eq) \subseteq K$, we have $u \in K$. By definition, $K$ and $L$ coincide on nonempty words. Hence, since $u \in A^+$, we get $u \in L$. Since $\eta(u) = \eta(v)$ and $\eta$ recognizes $L$, this yields $v \in L$. Finally, since $v \in A^+$, this yields $v \in K$ and since $\alpha(v) = es$, we obtain that $K$ intersects $\alpha\inv(es)$ as desired.
  
  Conversely, assume that $\alpha$ satisfies~\eqref{eq:cbpol:gpone}. We prove that it satisfies~\eqref{eq:ngcar} for $\Cs = \Gs^+$. In view of \autoref{thm:cbpol:ngcar}, it will follow that $\alpha$ is a \bpol{\Gs^+}-morphism. Consider a $\Gs^+$-pair $(q,s) \in M^2$, $r,t \in M$ and two idempotents $e,f \in E(M)$ that are "$\Gs^+$-strict". \autoref{lem:cbpol:strictg} implies that $e,f \in E(S)$. Moreover, since $\Gs \subseteq \Gs^+$, it is immediate that $(q,s)$ is a "\Gs-pair". Hence~\eqref{eq:cbpol:gpone} yields $(eqfre)^{\omega}(esfte)^{\omega+1} = (eqfre)^{\omega}qft(esfte)^{\omega}$, completing the proof.
\end{proof}

An immediate corollary of \autoref{thm:gpone} is the following.

\begin{corollary} \label{cor:gpone}
  Let \Gs be a group "\vari" with decidable separation. Then, \bpol{\Gs^+} has decidable membership.
\end{corollary}

As with \autoref{thm:gone}, we can use \autoref{thm:gpone} to reprove several classical characterizations for classes of the form \bpol{\Gs^+}. A prominent example is Knast's theorem~\cite{knast83}, which characterizes level one in the dot-depth hierarchy (the class \bpol{\dotzer}). Another example is the characterization of \bpol{\md^+}~\cite{MACIEL2000135}. Let us illustrate \autoref{thm:gpone}.

\begin{example} \label{ex:cbpol:amtp1} Let $A= \{a,b\}$ and $L=(bb + bab^*a)^*$. The picture below shows its minimal automaton (left, sink state omitted) and the Cayley graph of its syntactic morphism $\alpha$ (right):
  
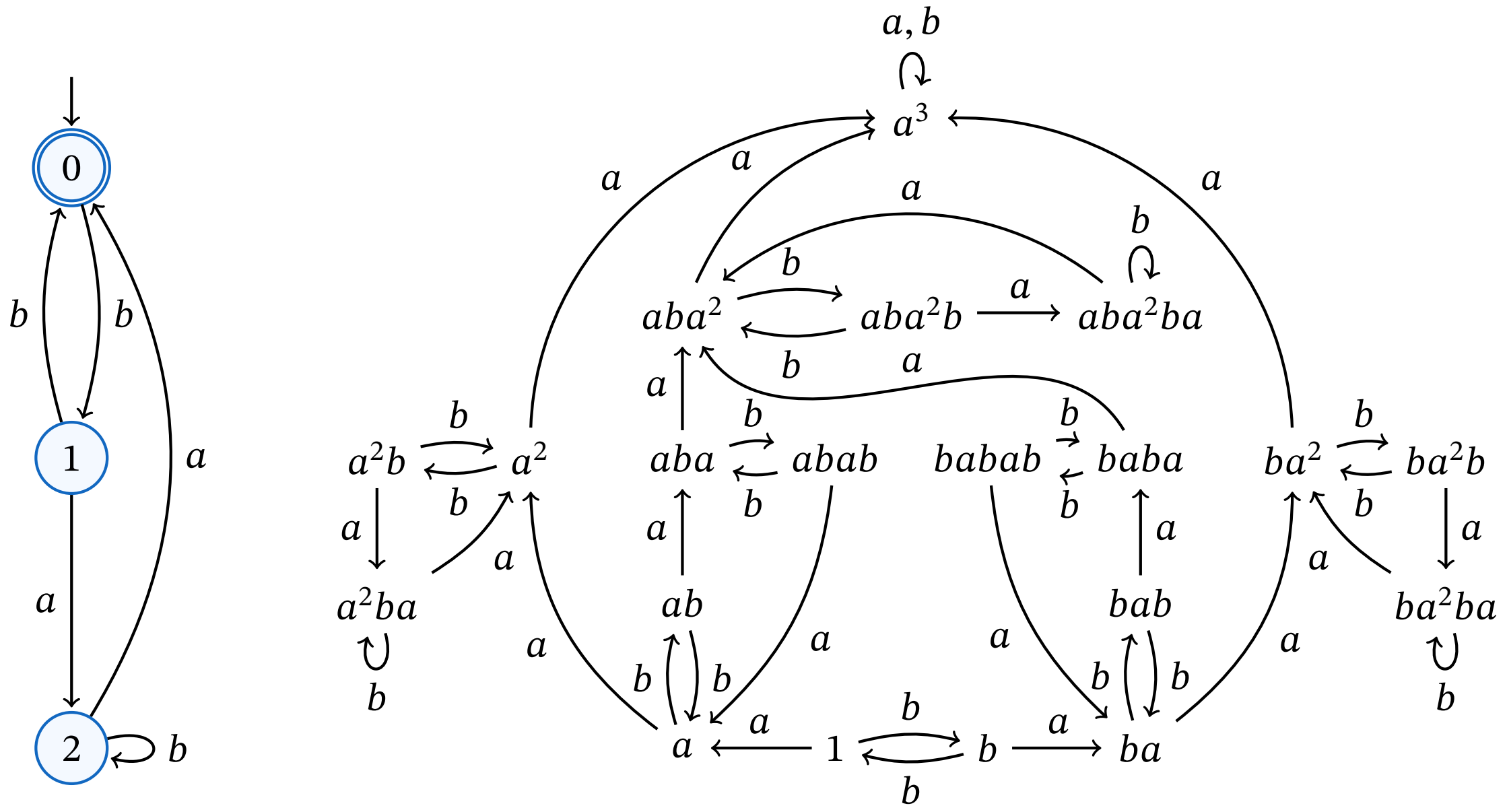
\begin{center}
    \begin{tikzpicture}[yscale=0.95,xscale=1]
      \begin{scope}[xshift=-7.5cm,yshift=6cm]
        \node[state,accepting,initial, initial where=above] (0) at (0,0) {$0$};
        \node[state] (1) at (0,-3) {$1$};
        \node[state] (2) at (0,-6) {$2$};
        \draw[trans] (0) to [bend left=15] node[right] {$b$} (1);
        \draw[trans] (2) to [bend right=30] node[right] {$a$} (0);
        \draw[trans] (1) to [bend left=15] node[left] {$b$} (0);
        \draw[trans] (1) to node[left] {$a$} (2);
        \draw[trans] (2) to [loop right] node[right] {$b$} (2);
      \end{scope}
      \node (n0) at (0,0) {$1$};
      \node (n1) at (-1.5,0) {$a$};
      \node (n2) at (1.5,0) {$b$};
      \node (n3) at (-3,3) {$a^{2}$};
      \node (n4) at (-1.5,1.5) {$ab$};
      \node (n5) at (3,0) {$ba$};
      \node (n6) at (0.75,6.5) {$a^{3}$};
      \node (n7) at (-4.5,3) {$a^{2}b$};
      \node (n8) at (-1.5,3) {$aba$};
      \node (n9) at (4.5,3) {$ba^{2}$};
      \node (n10) at (3,1.5) {$bab$};
      \node (n11) at (-4.5,1.5) {$a^{2}ba$};
      \node (n12) at (-1.5,4.5) {$aba^{2}$};
      \node (n13) at (0,3) {$abab$};
      \node (n14) at (6,3) {$ba^{2}b$};
      \node (n15) at (3,3) {$baba$};
      \node (n16) at (0.75,4.5) {$aba^{2}b$};
      \node (n17) at (6,1.5) {$ba^{2}ba$};
      \node (n18) at (1.5,3) {$babab$};
      \node (n19) at (3,4.5) {$aba^{2}ba$};
      \draw[trans] (n0) to node[above] {$a$} (n1);
      \draw[trans] (n0) to [bend left=15] node[above] {$b$} (n2);
      \draw[trans] (n1) to [bend left=25] node[below left] {$a$} (n3);
      \draw[trans] (n1) to [bend left=15] node[left] {$b$} (n4);
      \draw[trans] (n2) to [bend left=15] node[below] {$b$} (n0);
      \draw[trans] (n2) to node[above] {$a$} (n5);
      \draw[trans] (n3) to [bend left=45] node[above left] {$a$} (n6);
      \draw[trans] (n3) to [bend left=15] node[below] {$b$} (n7);
      \draw[trans] (n4) to [bend left=15] node[right] {$b$} (n1);
      \draw[trans] (n4) to node[left] {$a$} (n8);
      \draw[trans] (n5) to [bend right=25] node[below right] {$a$} (n9);
      \draw[trans] (n5) to [bend left=15] node[left] {$b$} (n10);
      \draw[trans] (n6) to [loop above] node[above] {$a,b$} (n6);
      \draw[trans] (n7) to [bend left=15] node[above] {$b$} (n3);
      \draw[trans] (n7) to node[left] {$a$} (n11);
      \draw[trans] (n8) to node[left] {$a$} (n12);
      \draw[trans] (n8) to [bend left=15] node[above] {$b$} (n13);
      \draw[trans] (n9) to [bend right=45] node[above right] {$a$} (n6);
      \draw[trans] (n9) to [bend left=15] node[above] {$b$} (n14);
      \draw[trans] (n10) to [bend left=15] node[right] {$b$} (n5);
      \draw[trans] (n10) to node[right] {$a$} (n15);
      \draw[trans] (n11) to [bend right=15] node[below right] {$a$} (n3);
      \draw[trans] (n11) to [loop below] node[below] {$b$} (n11);
      \draw[trans] (n12) to [bend left=25] node[above left] {$a$} (n6);
      \draw[trans] (n12) to [bend left=15] node[above] {$b$} (n16);
      \draw[trans] (n13) to [bend left=20] node[below right] {$a$} (n1);
      \draw[trans] (n13) to [bend left=15] node[below] {$b$} (n8);
      \draw[trans] (n14) to [bend left=15] node[below] {$b$} (n9);
      \draw[trans] (n14) to node[right] {$a$} (n17);
      \draw[trans] (n15) to [out=120,in=-60] node[above] {$a$} (n12);
      \draw[trans] (n15) to [bend left=15] node[below] {$b$} (n18);
      \draw[trans] (n16) to [bend left=15] node[below] {$b$} (n12);
      \draw[trans] (n16) to node[above] {$a$} (n19);
      \draw[trans] (n17) to [bend left=15] node[below left] {$a$} (n9);
      \draw[trans] (n17) to [loop below] node[below] {$b$} (n17);
      \draw[trans] (n18) to [bend right=20] node[below left] {$a$} (n5);
      \draw[trans] (n18) to [bend left=15] node[above] {$b$} (n15);
      \draw[trans] (n19) to [bend right=40] node[above] {$a$} (n12);
      \draw[trans] (n19) to [loop above] node[above] {$b$} (n19);
    \end{tikzpicture}
  \end{center}
  One can verify that $(a^2,1)$ is an \abg-pair for $\alpha$. Moreover, $1 \in \alpha(A^+)$. However:
  \[
    (1\cdot a^2\cdot 1\cdot ba^2b\cdot 1)^\omega (1\cdot 1\cdot 1\cdot 1\cdot 1)^{\omega+1} = a^2b \neq a^2 = (1\cdot a^2\cdot 1\cdot ba^2b\cdot 1)^\omega a^2\cdot 1\cdot 1(1\cdot 1\cdot 1\cdot 1\cdot 1)^{\omega} .
  \]
  Hence, \eqref{eq:cbpol:gpone} fails for $e=f=s=t=1$, $q = a^2$, and $r = ba^2b$. \autoref{thm:gpone} implies that $(bb + bab^*a)^* \not\in \bpol{\abg^+}$. On the other hand, one can prove that $(bb + bab^*a)^* \in \bpol{\grp}$ using \autoref{thm:gone}.
\end{example}

\section{Level two in the Straubing--Thérien hierarchy}
\label{sec:st2}
We consider level \emph{two} in the Straubing--Thérien hierarchy: the class \bpolp{2}{\stzer}. This level is of historical significance: the decidability of \bpolp{2}{\stzer}-membership remained a prominent open question in automata theory for many years. It was settled in~\cite{pzqalt}. Unfortunately, the original characterization is complicated. We present a much simpler one in this section, obtained as a direct corollary of \autoref{thm:cargen}.

This new characterization exploits an alternative definition of \bpolp{2}{\stzer} due to Pin and Straubing~\cite{pin-straubing:upper}, which we first state, before turning to the characterization itself.

\subsection{Alphabet testable languages}

A key property of \bpolp{2}{\stzer} is its alternative definition in terms of the class "\at" of \emph{alphabet testable languages}. The class \intro{\at} is the "\vari" consisting of all finite Boolean combinations of languages $A^* a A^*$, for $a \in A$. The following theorem was proved by Pin and Straubing~\cite{pin-straubing:upper} (see also \cite{PZ:generic18}).

\begin{theorem}\label{thm:alphatrick}
  We have $\bpolp{2}{\stzer} = \bpol{\at}$.
\end{theorem}

The generic characterization of \bpol\Cs given by \autoref{thm:cargen} simplifies greatly for $\Cs = "\at"$. Before stating the simplification, we present some simple but important properties of the class "\at": the "\at-pairs" and \at-swaps associated with a morphism can be described directly.
For $w \in A^*$, let $\cont{w} \subseteq A$ be the set of all letters occurring in $w$. That is, $\cont{w}$ is the least subalphabet $B\subseteq A$ such that $w \in B^*$. We will freely use the following statement, which follows directly from the definitions.

\begin{fact}
  The map $\contmorph:A^*\to(2^A,\cup)$ is an \at-morphism. More generally, a surjective morphism $\eta:A^*\to N$ is an \at-morphism if and only if for every $w\in A^*$, the value $\eta(w)$ only depends on $\cont{w}$.
\end{fact}

Let $\alpha: A^* \to M$ be a morphism and let $S \subseteq M$. We say that $S$ is \emph{alphabetic} for $\alpha$ when there exists a fixed subalphabet $B \subseteq A$ such that, for every $s \in S$, there exists $u_s \in \alpha\inv(s)$ with $\cont{u_s} = B$. We have the following~lemma.

\begin{lemma} \label{lem:alpha}
  Let $\alpha: A^* \to M$ be a morphism. Let $q,r,s,t \in M$ and $e,f \in E(M)$. The following three properties are satisfied:
  \begin{enumerate}[ref=\arabic*]
    \item\label{item:1} $(s,t)$ is an "\at-pair" for $\alpha$ if and only if $\{s,t\}$ is alphabetic for $\alpha$.
    \item\label{item:2} if $(q,r,s,t,e,f)$ is an \at-swap for $\alpha$, then $\{qf,fr,sf,ft,e,f\}$ is alphabetic for $\alpha$.
    \item\label{item:3} if $\{q,r,s,t,e,f\}$ is alphabetic for $\alpha$, then $(q,r,s,t,e,f)$ is an \at-swap for $\alpha$.
  \end{enumerate}
\end{lemma}

\begin{proof}
  We start with \autoref{item:1}. Let $(s,t)$ be an "\at-pair" for $\alpha$. Since $\contmorph:A^*\to(2^A,\cup)$ is an \at-morphism, \autoref{lem:pairmor} yields $u_s \in \alpha\inv(s)$ and $u_t \in \alpha\inv(t)$ with $\cont{u_s} = \cont{u_t}$. This means that $\{s,t\}$ is alphabetic for $\alpha$. Conversely, if $\{s,t\}$ is alphabetic for $\alpha$, this yields $u_s \in \alpha\inv(s)$ and $u_t \in \alpha\inv(t)$ such that $\cont{u_s} = \cont{u_t}$. The latter property implies that $\{u_s\}$ is \emph{not} \at-separable from~$\{u_t\}$. Since $\{u_s\}\subseteq\alpha\inv(s)$ and $\{u_t\}\subseteq\alpha\inv(t)$, this entails that $\alpha\inv(s)$ is \emph{not} \at-separable from~$\alpha\inv(t)$. Therefore, $(s,t)$ is an "\at-pair".

  For~\autoref{item:2}, assume that $(q,r,s,t,e,f)$ is an \at-swap for $\alpha$. Since $\contmorph$ is an \at-morphism, we obtain words $u_p \in \alpha\inv(p)$ for $p\in\{q,r,s,t,e,f\}$ such that $\cont{u_ru_eu_s} = \cont{u_f}$ and $\cont{u_qu_fu_t} = \cont{u_e}$. Hence, $\cont{u_e} = \cont{u_f} = \cont{u_pu_f} = \cont{u_fu_p}$ for $p \in \{q,r,s,t\}$. It follows that $\{qf,fr,sf,ft,e,f\}$ is alphabetic for $\alpha$, as desired.
  
  Finally, we prove \autoref{item:3}. Assume that $\{q,r,s,t,e,f\}$ is alphabetic for~$\alpha$. We fix an \at-morphism $\eta: A^* \to N$ and prove that $(q,r,s,t,e,f)$ is an "$\eta$-swap" for~$\alpha$. By hypothesis, there exists $B \subseteq A$ and $u_p \in \alpha\inv(p)$ such that $\cont{u_p} = B$ for $p \in \{q,r,s,t,e,f\}$. Hence, we have $\cont{u_e} = \cont{u_qu_fu_t} = B$ and $\cont{u_f} = \cont{u_ru_eu_s} = B$. The fact that $\eta$ is an \at-morphism implies that $\eta(u_e) = \eta(u_qu_fu_t)$ and $\eta(u_f) = \eta(u_ru_eu_s)$, and that $\eta(w)$ is idempotent for all $w\in A^*$. Thus, $(q,r,s,t,e,f)$ is an "$\eta$-swap", concluding the proof.
\end{proof}

\subsection{Characterization}

We may now present the characterization of \bpol{\at}.

\begin{proposition}\label{thm:bpolat}
  Let $\alpha: A^* \to M$ be a surjective morphism. Then, $\alpha$ is a \bpol{\at}-morphism if and only if the following two equations are satisfied:
  \begin{alignat}{1}
    \begin{array}{c}
      (esete)^{\omega} = (esete)^{\omega}t(esete)^{\omega} \\
      \text{for all $e \in E(M)$ and $s,t \in M$ such that $\{e,s\}$ is alphabetic for $\alpha$}.
    \end{array}\tag{\tagBPATone}\label{eq:bpolat1} \\
    \begin{array}{c}
      (eqfre)^\omega (esfte)^\omega = (eqfre)^\omega qft (esfte)^\omega \\
        \text{for all $e,f \in E(M)$ and $q,r,s,t \in M$ such that $\{q,r,s,t,e,f\}$ is alphabetic for $\alpha$}.
    \end{array}\tag{\tagBPATtwo}\label{eq:bpolat2}
  \end{alignat}
\end{proposition}

In view of \autoref{thm:alphatrick}, the following result is an immediate corollary of \autoref{thm:bpolat}.
\begin{theorem}\label{thm:bpol2st}
  A surjective morphism $\alpha: A^* \to M$ is a \bpolp2\stzer-morphism if and only if it satisfies Equations~\eqref{eq:bpolat1} and \eqref{eq:bpolat2}.
\end{theorem}

\begin{proof}[Proof of \autoref{thm:bpolat}]
  We derive \autoref{thm:bpolat} from \autoref{thm:cargen}, proving independently:
  \begin{itemize}[nosep]
    \item that $\alpha$ satisfies~\eqref{eq:bpolat1} if and only if it satisfies~\eqref{eq:bpolcapol} for $\Cs = "\at"$.
    \item that $\alpha$ satisfies~\eqref{eq:bpolat2} if and only if it satisfies~\eqref{eq:genswap} for $\Cs = "\at"$.
  \end{itemize}
  We start with \eqref{eq:bpolat1} $\Rightarrow$ \eqref{eq:bpolcapol}. Assume that $\alpha$ satisfies~\eqref{eq:bpolat1}. Consider an "\at-pair" $(e,s) \in M^2$ and $t \in M$. We have to show that $(esete)^{\omega+1} = (esete)^{\omega}t(esete)^{\omega}$. \autoref{lem:alpha} implies that $\{e,s\}$ is alphabetic for $\alpha$. Thus, \eqref{eq:bpolat1} yields $(esete)^{\omega} = (esete)^{\omega}t(esete)^{\omega}$. Moreover, applying~\eqref{eq:bpolat1}  for $e = s = 1_M$ and $t = q$ yields $q^\omega = q^{\omega+1}$ for all $q \in M$. In particular, $(esete)^{\omega} = (esete)^{\omega+1}$. Altogether, we get $(esete)^{\omega+1} = (esete)^{\omega}t(esete)^{\omega}$, so that \eqref{eq:bpolcapol} holds.
  
  Conversely, we show that \eqref{eq:bpolcapol} $\Rightarrow$ \eqref{eq:bpolat1}. Assume that $\alpha$ satisfies~\eqref{eq:bpolcapol}. Let $e \in E(M)$ and $s,t \in M$ such that $\{e,s\}$ is alphabetic for $\alpha$. We have to show that $(esete)^{\omega} = (esete)^{\omega}t(esete)^{\omega}$. \autoref{lem:alpha} implies that $(e,s)$ is an "\at-pair". Thus, we get $(esete)^{\omega+1} = (esete)^{\omega}t(esete)^{\omega}$ from~\eqref{eq:bpolcapol}. Moreover, given $q\in M$, the set $\{q^\omega,q\}$ is alphabetic for $\alpha$. Thus, $(q^\omega,q)$ is an "\at-pair" by \autoref{lem:alpha} again and~\eqref{eq:bpolcapol}, applied for $e = q^\omega$, $s = q$ and $t = 1_M$, yields
  \[
  (q^\omega qq^\omega 1_Mq^\omega)^{\omega+1} = (q^\omega qq^\omega 1_Mq^\omega)^{\omega} 1_M(q^\omega qq^\omega 1_Mq^\omega)^{\omega}. 
  \]
  This says exactly that $q^{\omega+1} = q^{\omega}$ for every $q \in M$. In particular, $(esete)^{\omega+1} = (esete)^{\omega}$. Altogether, we obtain $(esete)^{\omega} = (esete)^{\omega}t(esete)^{\omega}$, which is \eqref{eq:bpolat1}.

  \smallskip
  We prove that \eqref{eq:bpolat2} $\Rightarrow$ \eqref{eq:genswap}. Assume that $\alpha$ satisfies~\eqref{eq:bpolat2}. Let $(q,r,s,t,e,f) \in M^6$ be an \at-swap, with $e,f$ idempotents. Since $\{qf,fr,sf,ft,e,f\}$ is alphabetic for $\alpha$ by \autoref{lem:alpha} and $f \in E(M)$, \eqref{eq:bpolat2} yields $(eqfre)^\omega (esfte)^\omega = (eqfre)^\omega qft (esfte)^\omega$ and~\eqref{eq:genswap} is proved.
  
  Finally, for proving the implication \eqref{eq:genswap} $\Rightarrow$ \eqref{eq:bpolat2}, assume that $\alpha$ satisfies~\eqref{eq:genswap}. Consider $q,r,s,t \in M$ and $e,f \in E(M)$ such that the set $\{q,r,s,t,e,f\}$ is alphabetic for $\alpha$. \autoref{lem:alpha} implies that $(q,r,s,t,e,f)$ is an \at-swap for $\alpha$. Hence, \eqref{eq:genswap} yields the desired equality.
\end{proof}

\autoref{thm:bpolat} implies that membership is decidable for \bpolp{2}{\stzer}. Given as input a regular language $L \subseteq A^*$ one can compute its syntactic morphism $\alpha: A^* \to M$. By \autoref{prop:synmemb}, we have $L \in \bpolp{2}{\stzer}$ if and only if $\alpha$ is a \bpolp{2}{\stzer}-morphism. Hence, by \autoref{thm:bpolat}, we have $L \in \bpolp{2}{\stzer}$ if and only if $\alpha$ satisfies~\eqref{eq:bpolat1} and~\eqref{eq:bpolat2}. Furthermore, one can decide whether a given subset $S \subseteq M$ is alphabetic. Indeed, it suffices to check whether there exists a subalphabet $B \subseteq A$ such that the (regular) language $\{w \mid \cont{w} = B\}$ intersects all languages $\alpha\inv(s)$ for $s \in S$.  Hence, \eqref{eq:bpolat1} and~\eqref{eq:bpolat2} can be decided by checking all~possible combinations. We obtain the following corollary.

\begin{corollary} \label{cor:bpolat}
  The \bpolp{2}{\stzer}-membership problem is decidable.
\end{corollary}

\begin{remark}\label{rem:ak}
  The properties of \autoref{thm:bpolat} appeared implicitly in earlier works, although establishing the precise connection requires some technical work. \mbox{Straubing}~\cite{StrauDD2} conjectured an equational description of \bpolp{2}{\stzer} equivalent to~\eqref{eq:bpolat2} . Almeida and Kl\'ima~\cite{AK2009} showed that it does not suffice to  characterize \bpolp{2}{\stzer}. Based on their counterexample, they formulated a new conjecture~\cite{AK2010} by adding a property, which are expected to be equivalent to~\eqref{eq:bpolat1}, as their formulation is close to~\eqref{eq:capolcp}. If this is indeed the case, \autoref{thm:bpolat} would show that the upper bound proposed by\cite{AK2010} is tight. We do not include a proof of this correspondence here.
\end{remark}

We now illustrate \autoref{thm:bpolat} with two example languages outside \bpolp{2}{\stzer}.

\begin{example} \label{exa:at1} Let $A= \{a,b\}$ and $L = (a + b(b^*ba)^*a)^*$. The picture below shows its minimal automaton (left) and the Cayley graph of its syntactic morphism $\alpha$ (right):
  
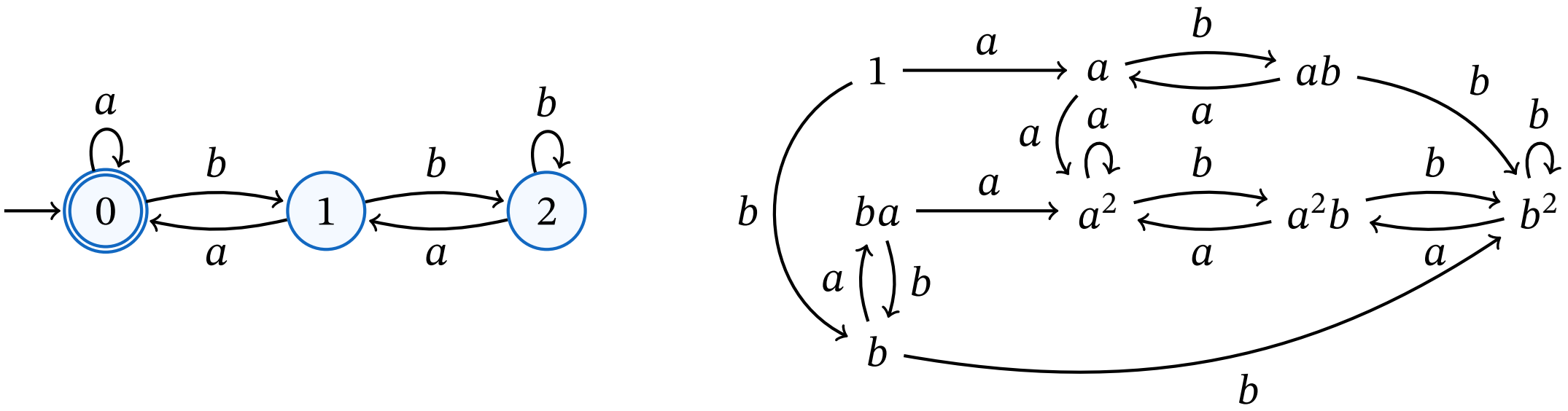
\begin{center}
    \begin{tikzpicture}[yscale=0.85]
      \begin{scope}[xshift=-5cm,yshift=-1.5cm]
        \node[state,accepting,initial] (0) at (0,0) {$0$};
        \node[state] (1) at (2,0) {$1$};
        \node[state] (2) at (4,0) {$2$};
\draw[trans] (0) to [bend left=15] node[above] {$b$} (1);
        \draw[trans] (1) to [bend left=15] node[below] {$a$} (0);
        \draw[trans] (1) to [bend left=15] node[above] {$b$} (2);
        \draw[trans] (2) to [bend left=15] node[below] {$a$} (1);
        \draw[trans] (0) to [loop above] node[above] {$a$} (0);
        \draw[trans] (2) to [loop above] node[above] {$b$} (2);
      \end{scope}

      \node (1) at (2,0) {$1$};
      \node (a) at (4,0) {$a$};
      \node (b) at (2,-3) {$b$};
      \node (aa) at (4,-1.5) {$a^{2}$};
      \node (ab) at (6,0) {$ab$};
      \node (ba) at (2,-1.5) {$ba$};
      \node (bb) at (8,-1.5) {$b^{2}$};
      \node (aab) at (6,-1.5) {$a^{2}b$};
      \draw[trans](1) to node[above] {$a$} (a);
      \draw[trans](1) to [bend right=60] node[left] {$b$} (b);
      \draw[trans](a) to [bend right=35] node[left] {$a$} (aa);
      \draw[trans](a) to [bend left=15] node[above] {$b$} (ab);
      \draw[trans](b) to [bend left=15] node[left] {$a$} (ba);
      \draw[trans](b) to [bend right=25] node[below right] {$b$} (bb);
      \draw[trans](aa) to [loop above] node[above] {$a$} (aa);
      \draw[trans](aa) to [bend left=15] node[above] {$b$} (aab);
      \draw[trans](ab) to [bend left=15] node[below] {$a$} (a);
      \draw[trans](ab) to [bend left=25] node[above right] {$b$} (bb);
      \draw[trans](ba) to [bend left=15] node[right] {$b$} (b);
      \draw[trans](ba) to node[above] {$a$} (aa);
      \draw[trans](bb) to [loop above] node[above] {$b$} (bb);
      \draw[trans](bb) to [bend left=15] node[below] {$a$} (aab);
      \draw[trans](aab) to [bend left=15] node[below] {$a$} (aa);
      \draw[trans](aab) to [bend left=15] node[above] {$b$} (bb);
    \end{tikzpicture}
  \end{center}
  Note that $ab \in E(M)$. Since $b^2=\alpha(ab^2)$, the set $\{a^2b,b^2,ab\}$ is alphabetic for $\alpha$. By \autoref{thm:bpolat}, $L \not\in \bpolp{2}{\stzer}$ since \eqref{eq:bpolat2} fails for $q = a^2b$, $r = b^2$ and $s = t = e = f = ab$:
  \[
    \def\xyz{\hspace*{1pt}}
    (ab\xyz a^2b\xyz ab\xyz b^2\xyz ab)^\omega(ab\xyz ab\xyz ab\xyz ab\xyz ab)^\omega \!=\! b^2\! \neq\! a^2b\! =\! (ab\xyz a^2b\xyz ab\xyz b^2\xyz ab)^\omega a^2b\xyz ab\xyz ab (ab\xyz ab\xyz ab\xyz ab\xyz ab)^\omega.
  \]
  On the other hand, one can check that $\alpha$ does satisfy~\eqref{eq:bpolat1}.
\end{example}

\begin{example} \label{exa:at2}
  Let $A= \{a,b,c\}$ and $L=(b(a+b)^*c + aa^*b)^*$. The picture below shows~its~minimal automaton (left, sink state omitted) and the Cayley graph of its syntactic morphism~$\alpha$~(right):
  
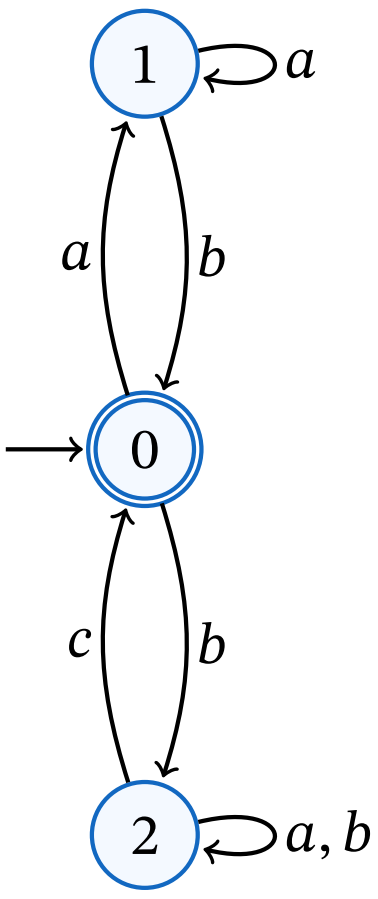
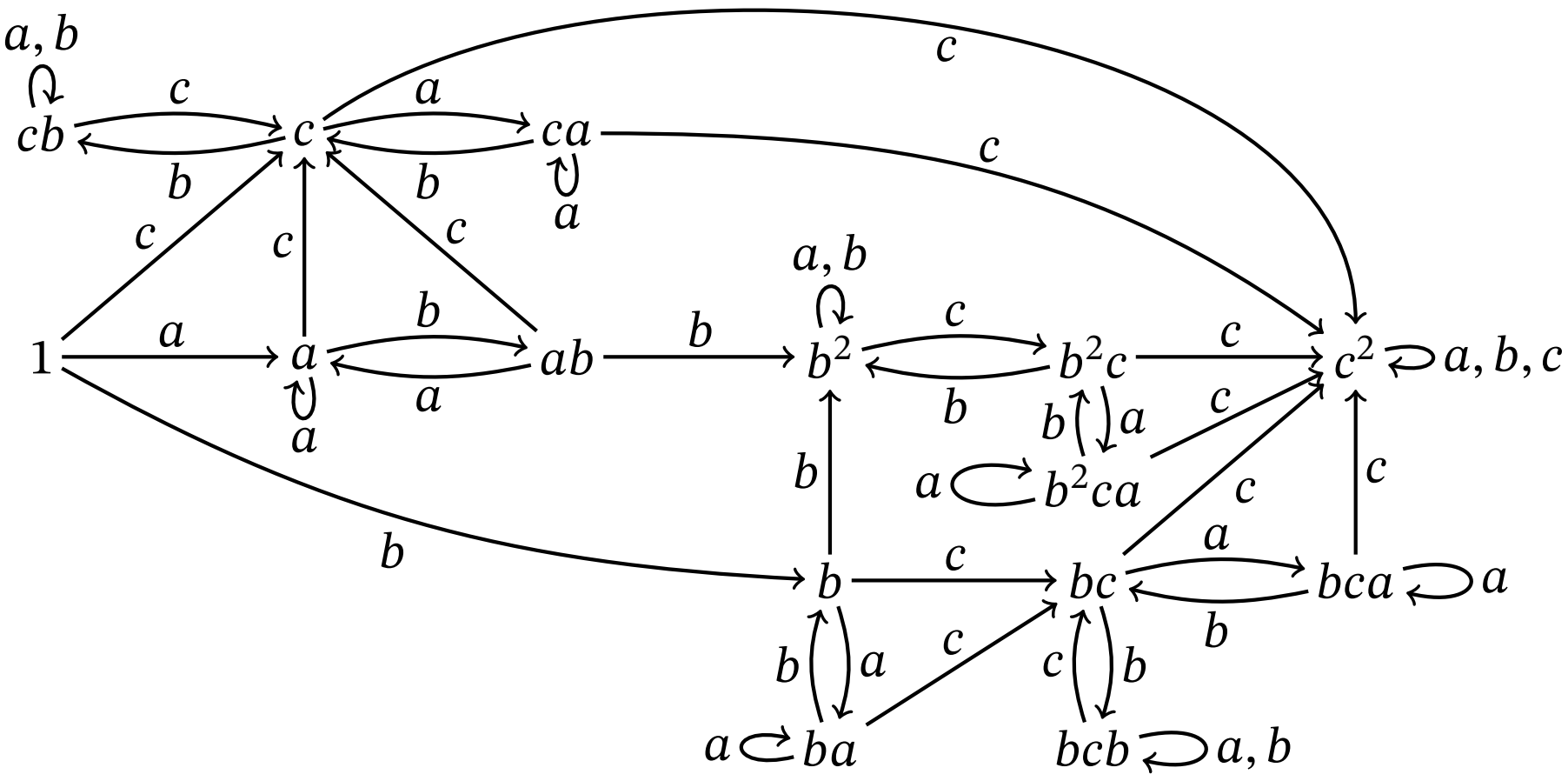
\begin{center}
    \begin{tikzpicture}[yscale=0.85]
      \tikzset{every node/.append style={inner sep=1.5pt}}
      \begin{scope}[xshift=-2.5cm,yshift=3cm]
        \node[state,accepting,initial, initial where=left] (0) at (0,-3) {$0$};
        \node[state] (1) at (0,0) {$1$};
        \node[state] (2) at (0,-6) {$2$};
        \draw[trans] (0) to [bend left=15] node[left] {$a$} (1);
        \draw[trans] (1) to [bend left=15] node[right] {$b$} (0);
        \draw[trans] (0) to [bend left=15] node[right] {$b$} (2);
        \draw[trans] (2) to [bend left=15] node[left] {$c$} (0);
        \draw[trans] (1) to [loop right] node[right] {$a$} (1);
        \draw[trans] (2) to [loop right] node[right] {$a,b$} (2);
      \end{scope}

      \node (1) at (0,0) {$1$};
      \node (a) at (2,0) {$a$};
      \node (ab) at (4,0) {$ab$};
      \node (bb) at (6,0) {$b^{2}$};
      \node (bbc) at (8,0) {$b^{2}c$};
      \node (cc) at (10,0) {$c^{2}$};
      \node (bbca) at (8,-1.15) {$b^{2}ca$};

      \node (cb) at (0,2) {$cb$};
      \node (c) at (2,2) {$c$};
      \node (ca) at (4,2) {$ca$};

      \node (b) at (6,-2) {$b$};
      \node (ba) at (6,-3.5) {$ba$};
      \node (bc) at (8,-2) {$bc$};
      \node (bca) at (10,-2) {$bca$};
      \node (bcb) at (8,-3.5) {$bcb$};

      \draw[transclose](1) to node[above] {$a$} (a);
      \draw[transclose](1) to [bend right=15] node[below left] {$b$} (b);
      \draw[transclose](1) to node[above,yshift=2pt,pos=0.375] {$c$} (c);
      \draw[transclose](a) to [loop below] node[below] {$a$} (a);
      \draw[transclose](a) to node[left] {$c$} (c);
      \draw[transclose](a) to [bend left=15] node[above] {$b$} (ab);
      \draw[transclose](b) to [bend left=15] node[right] {$a$} (ba);
      \draw[transclose](b) to node[left] {$b$} (bb);
      \draw[transclose](b) to node[above] {$c$} (bc);
      \draw[transclose](c) to [bend left=15] node[above] {$a$} (ca);
      \draw[transclose](c) to [bend left=15] node[below] {$b$} (cb);
      \draw[transclose](c) to [out=40,in=90,looseness=0.9] node[below,pos=0.5] {$c$} (cc);
      \draw[transclose](ab) to [bend left=15] node[below] {$a$} (a);
      \draw[transclose](ab) to node[above,yshift=2pt,pos=0.375] {$c$} (c);
      \draw[transclose](ab) to node[above] {$b$} (bb);
      \draw[transclose](ba) to [bend left=15] node[left] {$b$} (b);
      \draw[transclose](ba) to [loop left] node[left] {$a$} (ba);
      \draw[transclose](ba) to node[above,pos=0.45,yshift=1pt] {$c$} (bc);
      \draw[transclose](bb) to [loop above] node[above] {$a,b$} (bb);
      \draw[transclose](bb) to [bend left=15] node[above] {$c$} (bbc);
      \draw[transclose](bc) to node[below right] {$c$} (cc);
      \draw[transclose](bc) to [bend left=15] node[above] {$a$} (bca);
      \draw[transclose](bc) to [bend left=15] node[right] {$b$} (bcb);
      \draw[transclose](ca) to [bend left=15] node[below] {$b$} (c);
      \draw[transclose](ca) to [loop below] node[below] {$a$} (ca);
      \draw[transclose](ca) to [out=00,in=140] node[above] {$c$} (cc);
      \draw[transclose](cb) to [bend left=15] node[above] {$c$} (c);
      \draw[transclose](cb) to [loop above] node[above] {$a,b$} (cb);
      \draw[transclose](cc) to [loop right] node[right] {$a,b,c$} (cc);
      \draw[transclose](bbc) to [bend left=15] node[below] {$b$} (bb);
      \draw[transclose](bbc) to node[above] {$c$} (cc);
      \draw[transclose](bbc) to [bend left=15] node[right] {$a$} (bbca);
      \draw[transclose](bca) to [bend left=15] node[below] {$b$} (bc);
      \draw[transclose](bca) to node[right] {$c$} (cc);
      \draw[transclose](bca) to [loop right] node[right] {$a$} (bca);
      \draw[transclose](bcb) to [bend left=15] node[left] {$c$} (bc);
      \draw[transclose](bcb) to [loop right] node[right] {$a,b$} (bcb);
      \draw[transclose](bbca) to node[above,pos=0.4] {$c$} (cc);
      \draw[transclose](bbca) to [bend left=15] node[left] {$b$} (bbc);
      \draw[transclose](bbca) to [loop left] node[left] {$a$} (bbca);
    \end{tikzpicture}
  \end{center}
  We have $ab \in E(M)$. Moreover, $b= \alpha(bab)$. Therefore, the set $\{ab,b\}$ is alphabetic for $\alpha$. By \autoref{thm:bpolat}, $L \not\in \bpolp{2}{\stzer}$ since \eqref{eq:bpolat1} fails for $s = b$, $t = c$ and $e = ab$:
  \[
  (ab\ b\ ab\ c\ ab)^\omega = b^2c \neq c^2 = (ab\ b\ ab\ c\ ab)^\omega c(ab\ b\ ab\ c\ ab)^\omega.
  \]
  On the other hand, one can verify that $\alpha$ does satisfy~\eqref{eq:bpolat2}.
\end{example}

\AutoRefs{exa:at1,exa:at2} show that both equations are required to characterize \bpolp{2}{\stzer}: neither~\eqref{eq:bpolat1} alone nor~\eqref{eq:bpolat2} alone suffices for \bpolp{2}{\stzer}-membership. However, when the alphabet contains at most \emph{two} letters, \eqref{eq:bpolat2} alone suffices. This is consistent with \autoref{exa:at2}, where we had to use \emph{three} distinct letters to exhibit a language outside \bpolp{2}{\stzer} whose syntactic morphism satisfies~\eqref{eq:bpolat2}. This characterization of \bpolp{2}{\stzer} for alphabets of size at most two was first proved by Straubing~\cite{StrauDD2}. We obtain it as a corollary of~\autoref{thm:bpolat}.

\begin{theorem}\label{thm:cbpol:carst2bin}
  Assume that $|A| \leq 2$ and let $\alpha: A^* \to M$ be a surjective morphism. Then, $\alpha$ is a \bpolp{2}{\stzer}-morphism if and only if the following equation is satisfied:
    \begin{equation*}
      \begin{array}{c}
        (eqfre)^\omega (esfte)^\omega = (eqfre)^\omega qft (esfte)^\omega \\
        \text{for all $e,f \in E(M)$ and $q,r,s,t \in M$ such that $\{q,r,s,t,e,f\}$ is alphabetic for $\alpha$}.
      \end{array}\tag{\ref{eq:bpolat2}}
    \end{equation*}
\end{theorem}

\begin{proof}
  The ``\emph{only if}'' implication is immediate from \autoref{thm:bpolat}: if $\alpha$ is a \bpolp{2}{\stzer}-morphism, then it satisfies~\eqref{eq:bpolat2}. Conversely, assume that $\alpha$ satisfies~\eqref{eq:bpolat2}. We prove that $\alpha$ is a $\bpolp{2}{\stzer}$-morphism. In view of \autoref{thm:bpolat}, it suffices to prove that $\alpha$ satisfies~\eqref{eq:bpolat1} as well. First, observe that $M$ is aperiodic: we have $q^\omega = q^{\omega+1}$ for every element $q \in M$. Indeed, consider $q \in M$ and let $u \in A^*$ such that $\alpha(u) = q$. Then, $\alpha(u^\omega)=q^\omega$, so that $\{q,q^\omega\}$ is alphabetic for $\alpha$. Therefore, \eqref{eq:bpolat2} yields, with $r=s=t=e=f=q^\omega$:
  \[
  (q^\omega q q^\omega q^\omega q^\omega )^\omega(q^\omega q^\omega q^\omega q^\omega q^\omega)^\omega = (q^\omega q q^\omega q^\omega q^\omega )^\omega q q^\omega q^\omega(q^\omega q^\omega q^\omega q^\omega q^\omega)^\omega,
  \]
  which says exactly that $q^\omega = q^{\omega+1}$.
  
  We now prove that $\alpha$ satisfies~\eqref{eq:bpolat1}. Fix $s,t \in M$ and $e \in E(M)$ such that $\{e,s\}$ is alphabetic for~$\alpha$. We prove that $(esete)^{\omega} = (esete)^{\omega}t(esete)^{\omega}$. By hypothesis, there exist two words $u_e,u_s \in A^*$ and $B \subseteq A$ such that $\cont{u_e} = \cont{u_s} = B$, $\alpha(u_e) = e$ and $\alpha(u_s) = s$. Moreover, by hypothesis on $A$, we know that $|B| \leq 2$. We consider three cases depending on the size of $B$.
  
  First, assume that $B = \emptyset$. In this case, we have $u_e = u_s = \veps$, which implies that $e = s = 1_M$. Consequently, we have $(esete)^{\omega} = t^\omega$ and $(esete)^{\omega}t(esete)^{\omega} = t^{\omega+1}$. Since we already know that $M$ is aperiodic, we have $t^\omega = t^{\omega+1}$, which completes this case.
  
  Assume now that $|B| = 1$, that is, $B = \{b\}$ for some letter $b$. Let $u_e = b^h$ and $u_s = b^k$, with $h,k\geq 1$. Since $e$ is an idempotent and $e = \alpha(u_e)$, we have $e = (\alpha(b))^\omega$. By aperiodicity of $M$, it follows that $ese = e$, hence $(esete)^{\omega} = (ete)^\omega$ and $(esete)^{\omega}t(esete)^{\omega} = (ete)^{\omega+1}$. Using again aperiodicity of $M$, we obtain $(ete)^\omega = (ete)^{\omega+1}$, as desired.
  
  Finally, assume that $|B| = 2$. Since $|A|\leq2$, this implies that $B = A$. Let $u_t \in A^*$ be a word such that $\alpha(u_t) = t$. Since $B = A$, we have $\cont{u_t} \subseteq B$. Therefore, $\cont{u_eu_t} = B$. Thus, $\cont{u_e} = \cont{u_s} = \cont{u_eu_t}$. Hence, $\{s,et,e\}$ is alphabetic for $\alpha$. By~\eqref{eq:bpolat2}, this yields
  \[
  (eeeee)^\omega(eseete)^\omega = (eeeee)^\omega eeet(eseete)^\omega.
  \] 
  Multiplying by $(esete)^\omega$ on the left gives $(esete)^{\omega} = (esete)^{\omega}t(esete)^{\omega}$, finishing the proof.
\end{proof}

\section{Levels two and above}
\label{sec:uptwo}
In this section, we consider the case where \Cs is itself of the form \bpol\Ds, so that we have $\bpol\Cs=\bpolp2\Ds$. This covers all levels from two onward in a concatenation hierarchy. The key result is \autoref{prop:simpeq}: in this setting, Equation \eqref{eq:genswap}, based on "\Cs-swaps", is equivalent to another equation, \eqref{eq:knastgen}, based on "\Cs-sets". Since "\Cs-sets" can be computed whenever \Cs has decidable covering, \emph{\bpol\Cs-membership} then reduces to \emph{\Cs-covering}.

\begin{proposition} \label{prop:simpeq}
  Let \Ds be a "\vari" and $\Cs = \bpol{\Ds}$. Let $\alpha: A^* \to M$ be a surjective morphism. The following two properties are equivalent:
  \begin{enumerate}[nosep]
    \item The morphism $\alpha$ satisfies the following equation:
    \[
      \begin{array}{c}
        (eqfre)^\omega (esfte)^\omega = (eqfre)^\omega qft (esfte)^\omega \\
        \text{for all "\Cs-swaps" $(q,r,s,t,e,f) \in M^6$ such that $e,f \in  E(M)$}.
      \end{array} \tag{\ref{eq:genswap}}
    \]
    \item The morphism $\alpha$ satisfies the following equation:
    \begin{equation}
      \begin{array}{c}
        (eqfre)^\omega (esfte)^\omega = (eqfre)^\omega qft (esfte)^\omega \\
        \text{for all "\Cs-sets" $\{q,r,s,t,e,f\} \subseteq M$ such that $e,f \in  E(M)$}.\tag{\tagBPthree}
      \end{array} \label{eq:knastgen}
    \end{equation}
  \end{enumerate}
\end{proposition}

\noindent Before proving \autoref{prop:simpeq}, we combine it with \autoref{thm:cargen} to obtain the following result.

\begin{theorem} \label{thm:carbbpol}
  Let \Ds be a "\vari", $\Cs = \bpol{\Ds}$ and $\alpha: A^* \to M$ be a surjective morphism. Then, $\alpha$ is a $\bpol\Cs$-morphism if and only if it satisfies the following equations:
  \begin{alignat*}{1}
    \begin{array}{c}
      (esete)^{\omega+1} = (esete)^{\omega}t(esete)^{\omega} \\
      \text{for all $t \in M$ and all "\Cs-pairs" $(e,s) \in E(M) \times M$}.
    \end{array}\tag{\ref{eq:bpolcapol}} \\
    \begin{array}{c}
      (eqfre)^\omega (esfte)^\omega = (eqfre)^\omega qft (esfte)^\omega \\
      \text{for all "\Cs-sets" $\{q,r,s,t,e,f\} \subseteq M$ such that $e,f \in  E(M)$}.
    \end{array}\tag{\ref{eq:knastgen}}
  \end{alignat*}
\end{theorem}

Given a "\vari" \Cs with decidable \emph{covering}, Lemmas~\ref{lem:septopairs} and~\ref{lem:covtosets} imply that the "\Cs-pairs" and the "\Cs-sets" associated with an input morphism can be computed. Hence, one may decide~\eqref{eq:bpolcapol} and~\eqref{eq:knastgen} in this case.  We get the following corollary.

\begin{corollary} \label{cor:carbbpol}
  Let \Ds be a "\vari" and let $\Cs = \bpol{\Ds}$. If \Cs-covering is decidable, then so is \bpol\Cs-membership.
\end{corollary}

\autoref{cor:carbbpol} implies that, in any concatenation hierarchy, if a \emph{nonzero} full level has decidable \emph{covering}, then the next full level has decidable \emph{membership}. Using the following result, we can apply \autoref{cor:carbbpol} when \Ds is a "\vari" of group languages with decidable separation.

\begin{theorem}[\cite{pzconcagroup,PlaceZ22}]\label{thm:grpgen}
  Let \Gs be a group "\vari" with decidable separation. Then, \bpol{\Gs} and \bpol{\Gs^+} have decidable covering.
\end{theorem}

\autoref{cor:carbbpol} together with \autoref{thm:grpgen} immediately yields the following result.

\begin{corollary} \label{cor:cargrp}
  If\/ \Gs is a group "\vari" with decidable separation, the classes \bpolp{2}{\Gs} and \bpolp{2}{\Gs^+} have decidable membership.
\end{corollary}

Another case where \bpol\Ds has decidable covering is given by the next theorem
 (see~\cite{pzbpolcj}).
\begin{theorem}[\cite{pzbpolcj}]\label{thm:stdot}
  The classes \bpolp{2}{\stzer} and \bpolp{2}{\dotzer} both have decidable covering.
\end{theorem}

Combining \autoref{cor:carbbpol} with \autoref{thm:stdot} yields the decidability of membership for level \emph{three} in both the Straubing--Thérien and the dot-depth hierarchies.

\begin{corollary} \label{cor:cardd3}
  The classes \bpolp{3}{\stzer} and \bpolp{3}{\dotzer} have decidable membership.
\end{corollary}

We now prove \autoref{prop:simpeq}. We fix a "\vari" \Ds and let $\Cs = \bpol{\Ds}$. We also fix a surjective morphism $\alpha: A^* \to M$. We have to prove that $\alpha$ satisfies~\eqref{eq:genswap} if and only if $\alpha$ satisfies~\eqref{eq:knastgen}. We start with the left-to-right implication, which is simpler. Note that the hypothesis that $\Cs = \bpol{\Ds}$ is not required to prove this implication.

\subsection{From Equation \refBPtwo\ to Equation \refBPthree}

Assume that $\alpha$ satisfies~\eqref{eq:genswap}. We show that~\eqref{eq:knastgen} holds as well. Let  $\{q,r,s,t,e,f\}\subseteq M$ be a "\Cs-set" such that $e,f  \in E(M)$.

\autoref{lem:witness} yields a "\Cs-morphism" $\eta: A^* \to N$ such that the "\Cs-swaps" are exactly the "$\eta$-swaps". Since $\{q,r,s,t,e,f\}$ is a "\Cs-set", \autoref{lem:setmor} implies that it is an "$\eta$-set". We obtain a set $F \subseteq A^*$ such that $\alpha(F)=\{q,r,s,t,e,f\}$ and $\eta(u)=\eta(u')$ for every $u,u' \in F$. Therefore, there exist $x \in N$ and, for each $p \in \{q,r,s,t,e,f\}$, a word $u_p \in F$ such that $\alpha(u_p) = p$ and $\eta(u_p) = x$. Let $k = 2\times \omega(N)$ (so that $k-1\geq1$). We define the following words:
\[
  u'_q = u^{}_qu_f^{k-1},\quad u'_r = u^{}_ru_e^{k-1},\quad u'_s = u_e^{k-1}u_s,\quad u'_t = u_f^{k-1}u^{\,}_t,\quad u'_e=u_e^k \text{\quad and\quad } u'_f = u_f^k.
\]
Since $e,f \in E(M)$, we have $\alpha(u'_q) = qf$, $\alpha(u'_r) = re$, $\alpha(u'_s) = es$, $\alpha(u'_t) = ft$, $\alpha(u'_e) = e$ and $\alpha(u'_f) = f$. Also, $\eta(u'_p) = x^{\smash{k}} \in E(N)$ for all $p \in \{q,r,s,t,e,f\}$ by definition of $k$. Thus, $\eta(u'_qu'_fu'_t) = \eta(u'_e)$ and $\eta(u'_ru'_eu'_s) = \eta(u'_f)$. Hence, $(qf,re,es,ft,e,f)$ is an "$\eta$-swap", and therefore a "\Cs-swap" by choice of $\eta$.  We may now apply~\eqref{eq:genswap} to get~\eqref{eq:knastgen}.

\subsection{From Equation \refBPthree~to Equation \refBPtwo}

We now turn to the converse implication. In this case, we do need the hypothesis that \Cs is of the form \bpol{\Ds}. Assume that $\alpha$ satisfies~\eqref{eq:knastgen}. We prove that~\eqref{eq:genswap} is satisfied as well. We fix a "\Cs-swap" $(q,r,s,t,e,f) \in M^6$ such that $e,f \in E(M)$.
We adopt the same strategy as for the other implication: we construct a "\Cs-set" from $(q,r,s,t,e,f)$ and then apply~\eqref{eq:knastgen} to it to obtain~\eqref{eq:genswap}. First, we build a \pol{\Ds}-morphism $\eta$ such that the "$\eta$-sets" are exactly the "\Cs-sets". Note that $\eta$ will also be a "\Cs-morphism", since $\Cs = \bpol{\Ds}$.

\begin{lemma} \label{lem:morbp}
  There exists a \pol{\Ds}-morphism $\eta: A^*\to (N,\leq)$ such that:
  \begin{itemize}[nosep]
    \item For all $p \in N$, the set $\alpha(\eta\inv(p)) \subseteq M$ is a "\Cs-set" for $\alpha$.
    \item For all $g,g' \in E(N)$, if $g \leq g'$, then $g' = g'gg'$.
  \end{itemize}
\end{lemma}

\begin{proof}
  By \autoref{cor:bpolc}, $\Cs=\bpol{\Ds}$ is a "\vari". Hence, \autoref{lem:setmor} yields a "\Cs-morphism" $\beta_1: A^*\to T_1$ such that for every $S \subseteq M$, the set $S$ is a "\Cs-set" for $\alpha$ if and only if $S$ is a $\beta_1$-set. Additionally, since \pol\Ds is a "\pvari" by \autoref{thm:polc} and $\Cs = \bpol{\Ds}$, \autoref{lem:bpolm} yields a \pol{\Ds}-morphism $\beta_2: A^* \to (T_2,\leq)$ and a morphism $\delta: T_2 \to T_1$ such that $\beta_1 = \delta \circ \beta_2$. Finally, it follows from \autoref{lem:pairmor} that there exists a \Ds-morphism $\gamma: A^* \to Q$ such that for every $(x,y) \in T_2^2$, the pair $(x,y)$ is a \Ds-pair for $\beta_2$ if and only if $(x,y)$ is a $\gamma$-pair.

  Since $\Ds\subseteq\pol{\Ds}$, $\gamma$ is also a \pol{\Ds}-morphism (recall that we view $Q$ as the ordered monoid $(Q,=)$). We now consider the ordered monoid $(T_2 \times Q,\leq)$ equipped with componentwise multiplication and whose ordering is defined by $(t,q) \leq (t',q')$ if and only if $t \leq t'$ and $q = q'$ for all $(t,q),(t',q') \in T_2 \times Q$. Moreover, we let $\beta_3: A^* \to (T_2 \times Q,\leq)$ be the morphism defined by $\beta_3(w) = (\beta_2(w),\gamma(w))$ for every $w \in A^*$. Finally, let $\eta: A^* \to (N,\leq)$ be the surjective restriction of $\beta_3$. Since \pol{\Ds} is a "\pvari" by \autoref{thm:polc}, it is clear that $\eta$ is a \pol{\Ds}-morphism. Indeed, the definition implies that every language recognized by $\eta$ is obtained by taking unions and intersections of languages recognized by the \pol{\Ds}-morphisms $\beta_2$ and $\gamma$. It remains to verify that $\eta$ satisfies the two assertions.

  For the first assertion, let $p \in N$. By definition of $\eta$, all words in $\eta\inv(p)$ have the same image under $\beta_2$ and therefore under $\beta_1$ as well since $\beta_1 = \delta \circ \beta_2$. Hence, $\alpha(\eta\inv(p))$ is a $\beta_1$-set for $\alpha$. It follows from the definition of $\beta_1$ that $\alpha(\eta\inv(p)) \subseteq M$ is a "\Cs-set" for $\alpha$.

  We turn to the second assertion. Let $g,g' \in E(N)$ such that $g \leq g'$. We prove that $g'=g'gg'$. Since $g' \in E(N)$ and $g \leq g'$, it is immediate that $g'gg'\leq g'$. Hence, it suffices to show that $g'\leq g'gg'$. Since $\eta$ is surjective by construction, there exist $u,u'\in A^*$ such that $\eta(u) = g$ and $\eta(u') = g'$.  We show that $\eta(u')\leq \eta(u'uu')$. Since for all $w\in A^*$, we have $\eta(w)=(\beta_2(w),\gamma(w))$, this amounts to proving that $\beta_2(u')\leq \beta_2(u'uu')$ and $\gamma(u')= \gamma(u'uu')$. Since $\eta(u')\in E(N)$, we have $\gamma(u') \in E(Q)$ and $\beta_2(u')\in E(T_2)$. From $\eta(u) \leq \eta(u')$, we deduce $\gamma(u) = \gamma(u')$, yielding $\gamma(u') = \gamma(u'uu')$. Moreover, $\gamma(u) = \gamma(u')$ also implies that $(\beta_2(u'),\beta_2(u))$ is a $\gamma$-pair for $\beta_2$. Therefore, it is a \Ds-pair for $\beta_2$ by definition of $\gamma$. Since $\beta_2(u')\in E(T_2)$ and $\beta_2$ is a \pol{\Ds}-morphism, we deduce that $\beta_2(u') \leq \beta_2(u'uu')$ from \autoref{thm:polcar}, completing the proof.
\end{proof}

We use the \pol{\Ds}-morphism $\eta: A^* \to (N,\leq)$ given by \autoref{lem:morbp} to construct a "\Cs-morphism" $\beta: A^* \to R$. Since $(q,r,s,t,e,f)$ is a "\Cs-swap", this will imply that it is also a $\beta$-swap. We shall then exploit the definition of $\beta$ to build our "\Cs-set" from $\eta$ using the first assertion in \autoref{lem:morbp}.

For every $v \in A^*$, we let $\eupp{v} = \{v' \in A^* \mid \eta(v) \leq \eta(v')\}$. This is a language recognized by~$\eta$. Hence, $\eupp{v} \in \pol{\Ds}$ since $\eta$ is a \pol{\Ds}-morphism. Let \[k = |M|^2 \times |N|^2 + 3.\] We define $\Hb = \{\eupp{v_1} \cdots \eupp{v_\ell}\mid 1\leq \ell\leq k \text{ and } v_1,\dots,v_\ell\in A^*\}$. Since \pol{\Ds} is closed under concatenation by \autoref{thm:polc}, it follows that \Hb is a \emph{finite} set of languages in $\pol{\Ds} \subseteq \Cs$. Thus, \autoref{prop:genocm} yields a "\Cs-morphism" $\beta: A^* \to R$ recognizing every $H \in \Hb$. We complete the definition of $\beta$ with two facts that describe its properties.

\begin{fact} \label{fct:decomp}
  Let $\ell\leq k$ and $u_1,\dots,u_\ell,v \in A^*$ be words such that $\beta(u_1 \cdots u_\ell) = \beta(v)$. Then, there exist $v_1,\dots,v_\ell \in A^*$ such that $v = v_1 \cdots v_\ell$ and $\eta(u_i) \leq \eta(v_i)$ for $1 \leq i \leq \ell$.
\end{fact}

\begin{proof}
  Since $\ell\leq k$, we have $\eupp{u_1} \cdots \eupp{u_\ell} \in \Hb$ and it is therefore recognized by $\beta$. Hence, since $\beta(u_1 \cdots u_\ell) = \beta(v)$ and  $u_1 \cdots u_\ell \in \eupp{u_1} \cdots \eupp{u_\ell}$, it follows that $v \in \eupp{u_1} \cdots \eupp{u_\ell}$. This yields $v_1,\dots,v_\ell \in A^*$ such that $v = v_1 \cdots v_\ell$ and $v_i \in \eupp{u_i}$ for $1 \leq i \leq \ell$. By definition, the latter property says exactly that $\eta(u_i) \leq \eta(v_i)$ for $1 \leq i \leq \ell$.
\end{proof}

\begin{fact} \label{fct:betaeta}
  For every $w,w' \in A^*$, we have $\beta(w)=\beta(w') \Rightarrow \eta(w)=\eta(w')$.
\end{fact}

\begin{proof}
  Let $w,w' \in A^*$ and assume that $\beta(w) = \beta(w')$. We may apply \autoref{fct:decomp} twice for $\ell = 1$ to get $\eta(w)\leq\eta(w')$ and $\eta(w') \leq \eta(w)$. Hence, $\eta(w)=\eta(w')$ as desired.
\end{proof}

\begin{remark}
  The construction of $\eta$ and $\beta$ is where we need the hypothesis that \Cs is of the form $\bpol{\Ds}$.
\end{remark}

We are ready to start the construction of a "\Cs-set" from our "\Cs-swap" $(q,r,s,t,e,f)$. By definition of the "\Cs-swaps", the hypothesis that $\beta: A^* \to R$ is a "\Cs-morphism" yields six words $u_q,u_r,u_s,u_t,u_e,u_f \in A^*$ such that $\alpha(u_x) = x$ for $x \in \{q,r,s,t,e,f\}$:
\[
  \beta(u_e)\in E(R), \quad \beta(u_f) \in E(R), \quad \beta(u_e) = \beta(u_qu_fu_t)\quad \text{and} \quad \beta(u_f)=\beta(u_ru_eu_s).
\]
We define $p_q = \eta(u_q)$, $p_r= \eta(u_r)$, $p_s=\eta(u_s)$, $p_t= \eta(u_t)$, $g_e= \eta(u_e)$ and $g_f = \eta(u_f)$. In view of \autoref{fct:betaeta}, the definitions imply that:
\[
  g_e \in E(N), \quad g_f \in E(N),\quad  g_e=p_qg_fp_t\quad \text{and}\quad  g_f=p_rg_ep_s.
\]
These properties yield the following fact.

\begin{fact}\label{fct:etaprop}
  We have $g_e  = (g_ep_sg_fp_tg_e)^\omega = g_ep_sg_fp_rg_e$, $g_f =  (g_fp_tg_ep_sg_f)^\omega = g_fp_tg_ep_qg_f$ and $g_f = (g_f p_r g_e p_q g_f)^\omega$.
\end{fact}

\begin{proof}
  By symmetry, we only prove that $g_e  = (g_ep_sg_fp_tg_e)^\omega = g_ep_sg_fp_rg_e$. Note that since $g_e,g_f \in E(N)$, $g_e=p_qg_fp_t$ and  $g_f=p_rg_ep_s$, we have $g_e=g_ep_qg_fp_tg_e$ and $g_f=g_fp_rg_ep_sg_f$.

  We now prove that $g_e = (g_ep_sg_fp_tg_e)^\omega$. Since $g_e$ is idempotent,  by \autoref{lem:htogroup} it suffices to prove that $g_e \Hrel g_ep_sg_fp_tg_e$. It is clear that $g_ep_sg_fp_tg_e \Hord g_e$. Furthermore, since $g_e=g_ep_qg_fp_tg_e$ and $g_f = g_fp_rg_ep_sg_f$, we get:
  \[
    g_e=g_ep_q(g_fp_rg_ep_sg_f)p_tg_e=g_ep_qg_fp_r(g_ep_sg_fp_tg_e)
  \]
  Therefore, $g_e \Jord g_ep_sg_fp_tg_e$ and \autoref{lem:jlr} yields $g_e \Hrel g_ep_sg_fp_tg_e$ as desired.

  We now prove the equality $g_e = g_ep_sg_fp_rg_e$. Since $g_f = p_rg_ep_s$ and $g_f,g_e \in E(N)$, we have $g_f = g_fp_rg_eg_ep_sg_f$. It follows that
  \[
    g_ep_s\ g_f\ p_rg_e = g_ep_s\ g_fp_rg_eg_ep_sg_f\ p_rg_e.
  \]
  Hence, $g_ep_sg_fp_rg_e \in E(N)$ and by \autoref{lem:htogroup} it now suffices to prove that $g_ep_sg_fp_rg_e \Hrel g_e$. Clearly, $g_ep_sg_fp_rg_e \Hord g_e$. Moreover, the first part of the proof yields $g_f = (g_fp_tg_ep_sg_f)^\omega$ by symmetry. Replacing the rightmost occurrence of $g_f$ in $g_fp_tg_ep_sg_f$ by $g_f = g_fp_rg_ep_sg_f$ yields:
  \[
    g_f = (g_fp_tg_ep_sg_f)^\omega= (g_fp_tg_ep_sg_fp_rg_ep_sg_f)^\omega.
  \]
  Thus, $g_f\Jord g_ep_sg_fp_rg_e$. Finally, since $g_e = p_qg_fp_t$, we get $g_e \Jord g_f \Jord g_ep_sg_fp_rg_e$. It then follows from \autoref{lem:jlr} that $g_e \Hrel g_ep_sg_fp_rg_e$.

  Finally, substitute $g_e =g_ep_qg_fp_tg_e$ into $g_f =g_fp_rg_ep_sg_f$ to get
  $g_f=(g_fp_rg_ep_qg_f)p_tg_ep_sg_f$. Therefore, $g_f \Rrel g_fp_rg_ep_qg_f \Lord g_f$. By \AutoRefs{lem:jlr,lem:htogroup}, we obtain $g_f = (g_fp_rg_ep_qg_f)^\omega$.
\end{proof}

We now use the definition of $\beta$ to decompose the words $u_e$ and $u_f$. We shall then combine the factors within these two decompositions in order to construct our "\Cs-set".

\begin{lemma}\label{lem:thedec}
  There exist six words $x_e,y_e,z_e,x_f,y_f,z_f \in A^*$ and $g' \in E(N)$ such that:
  \begin{itemize}[nosep]
    \item $\alpha(y_e) \in E(M)$, $e = \alpha(x_ey_ez_e)$ and $g_e = \eta(x_ey_ez_e)$
    \item $\alpha(y_f) \in E(M)$, $f = \alpha(x_fy_fz_f)$ and $g_f = \eta(x_fy_fz_f)$.
    \item $g' = \eta(y_e) = \eta(y_f)$ and $g' = g'g_fg'$.
    \item $g_f \leq  \eta(x_f)$, $g_f \leq \eta(z_f)$.
    \item $g_ep_qg_f \leq \eta(x_e)$ and $g_fp_tg_e \leq \eta(z_e)$.
  \end{itemize}
\end{lemma}

\begin{proof}
  Let $w_{1,0} = \cdots = w_{k,0} = u_f$. We use induction on an integer $h\geq 1$ to build $2k$ words $v_{1,h},\dots,v_{k,h},w_{1,h},\dots,w_{k,h} \in A^*$ satisfying the following conditions:
  \begin{itemize}[nosep]
    \item $u_e = v_{1,h} \cdots v_{k,h}$ and $u_f=w_{1,h} \cdots w_{k,h}$.
    \item $\eta(w_{i,h-1}) \leq \eta(v_{i,h}) \leq \eta(w_{i,h})$ for $2 \leq i < k$.
    \item $g_ep_q \eta(w_{1,h-1}) \leq \eta(v_{1,h})$ and $g_fp_r\eta(v_{1,h}) \leq \eta(w_{1,h})$.
    \item $\eta(w_{k,h-1})p_tg_e \leq \eta(v_{k,h})$ and $\eta(v_{k,h})p_sg_f \leq \eta(w_{k,h})$.
  \end{itemize}
  Let $h\geq 1$ and assume that $w_{1,h-1},\dots,w_{k,h-1} \in A^*$ are defined. By construction, we know that $\beta(w_{1,h-1} \cdots w_{k,h-1}) = \beta(u_f)$ (this is also the case when $h - 1 = 0$ as $\beta(u_f) \in E(R)$). Since  $\beta(u_e) \in E(R)$ and $\beta(u_e)= \beta(u_qu_fu_t)$, we get:
  \[
    \beta(u_e)= \beta(u_eu_qw_{1,h-1} \cdots w_{k,h-1}u_tu_e).
  \]
  We may now apply \autoref{fct:decomp} to obtain $k$ words $v_{1,h},\dots,v_{k,h} \in A^*$ that satisfy $u_e=v_{1,h} \cdots v_{k,h}$, $\eta(u_eu_qw_{1,h-1}) \leq \eta(v_{1,h})$, $\eta(w_{k,h-1}u_tu_e) \leq \eta(v_{k,h})$ and $\eta(w_{i,h-1}) \leq \eta(v_{i,h})$ for $2 \leq i < k$. Moreover, since $\beta(u_f) \in E(R)$ and $\beta(u_f)= \beta(u_ru_eu_s)$, we have
  \[
    \beta(u_f)= \beta(u_fu_rv_{1,h} \cdots v_{k,h}u_su_f).
  \]
  We apply \autoref{fct:decomp} again to get $k$ words $w_{1,h},\dots,w_{k,h} \in A^*$ such that $u_f=w_{1,h} \cdots w_{k,h}$, $\eta(u_fu_rv_{1,h}) \leq \eta(w_{1,h})$, $\eta(v_{k,h}u_su_f) \leq \eta(w_{k,h})$ and $\eta(v_{i,h}) \leq \eta(w_{i,h})$ for $2 \leq i < k$.

  This concludes the construction of the $2k$ words $v_{1,h},\dots,v_{k,h},w_{1,h},\dots,w_{k,h} \in A^*$ for each $h \geq 1$.  We may now prove the lemma. Let $d = \omega(M) \times \omega(N)$. Since $N$ is finite, there exist two indices $1\leq m < m'$ such that $\eta(w_{i,dm}) = \eta(w_{i,dm'})$ for $2 \leq i < k$. Moreover, since $k - 2  = |M|^2 \times |N|^2+1$, the pigeonhole principle yields $2 \leq i < j < k$ such that:
  \[
    \begin{array}{ll}
      \alpha(v_{2,dm+1} \cdots v_{i,dm+1})  \!=\!  \alpha(v_{2,dm+1} \cdots v_{j,dm+1}), &  \alpha(w_{2,dm} \cdots w_{i,dm})\!  = \! \alpha(w_{2,dm} \cdots w_{j,dm}), \\
      \eta(v_{2,dm+1} \cdots v_{i,dm+1}) \! =  \!\eta(v_{2,dm+1} \cdots v_{j,dm+1}), &
                                                                                       \eta(w_{2,dm} \cdots w_{i,dm}) \! = \! \eta(w_{2,dm} \cdots w_{j,dm}).
    \end{array}
  \]
  We now define:
  \[
    \begin{array}{lll}
      x_e =  v_{1,dm+1} \cdots v_{i,dm+1}, &  y_e =  (v_{i+1,dm+1} \cdots v_{j,dm+1})^d,  & z_e = v_{j+1,dm+1} \cdots v_{k,dm+1},\\
      x_f = w_{1,dm} \cdots w_{i,dm},     &  y_f =  (w_{i+1,dm} \cdots w_{j,dm})^d,    &  z_f = w_{j+1,dm} \cdots w_{k,dm}.
    \end{array}
  \]
  It remains to prove that the conditions in the lemma are satisfied. For the first two, we have $\alpha(y_e),\alpha(y_f) \in E(M)$ by definition of $d$. In addition, by definition of $i$ and $j$, we have:
  \[
    \begin{array}{lllllll}
      \alpha(x_ey_ez_e) &=& \alpha(v_{1,dm+1} \cdots v_{k,dm+1}) &= &\alpha(u_e) & = &e, \\
      \alpha(x_fy_fz_f) &=&\alpha(w_{1,dm} \cdots w_{k,dm})& =& \alpha(u_f) &=& f.
    \end{array}
  \]
  Similarly, we have $\eta(x_ey_ez_e) = \eta(u_e) = g_e$ and $\eta(x_fy_fz_f) = \eta(u_f) = g_f$. This completes the proof for the first two assertions.

  For the third assertion, define $g' = \eta(y_e)$. By definition of $y_e$ and choice of $d$, we know that $g' \in E(N)$ is idempotent. Recall that we have defined the two indices $m,m'$ such that $m < m'$ and $\eta(w_{\ell,dm}) = \eta(w_{\ell,dm'})$ for $2 \leq \ell < k$. By construction, we know that:
  \[
    \eta(w_{\ell,dm}) \leq \eta(v_{\ell,dm+1}) \leq \eta(w_{\ell,dm'}) \quad \text{for $2 \leq \ell < k$}.
  \]
  Altogether, it follows that $\eta(w_{\ell,dm}) = \eta(v_{\ell,dm+1})$ for $2 \leq \ell < k$. By definition of $y_e$ and $y_f$, it follows that $\eta(y_f) = \eta(y_e) = g'$. Finally, by construction, we know that $u_f = w_{\ell,0}$ and $\eta(w_{\ell,0}) \leq \eta(w_{\ell,dm})$ for $2 \leq \ell < k$. Since $\eta(u_f) = g_f \in E(N)$, it follows that $g_f \leq \eta(y_f) = g'$. Hence, we obtain $g' = g'g_fg'$ by definition of $\eta$ in \autoref{lem:morbp}.

  For the two remaining assertions, we only show that  $g_f \leq  \eta(x_f)$ and $g_ep_qg_f \leq \eta(x_e)$. The other two inequalities are proved symmetrically. By construction, we know that:
  \[
    w_{1,0} = u_f, \quad g_ep_q \eta(w_{1,h-1}) \leq \eta(v_{1,h}) \quad \text{and} \quad g_fp_r\eta(v_{1,h}) \leq \eta(w_{1,h}) \quad \text{for all $h \geq 1$}.
  \]
  Since $g_{\smash{f}} \in E(N)$, a straightforward induction yields $g_ep_qg_f(g_fp_rg_ep_qg_f)^{h-1} \leq \eta(v_{1,h})$ and $(g_fp_rg_ep_qg_f)^{h} \leq \eta(w_{1,h})$. Moreover, we have $g_f = (g_fp_rg_ep_qg_f)^\omega$ by \autoref{fct:etaprop}. Thus,  $g_f \leq \eta(w_{1,dm})$ and $g_ep_qg_f \leq \eta(v_{1,dm+1})$ (recall that $d$ is a multiple of $\omega(N)$ by definition). Finally, we have already established that $g_f \leq \eta(w_{\ell,dm}) = \eta(v_{\ell,dm+1})$ for $2 \leq \ell < k$. Hence, $g_f \leq  \eta(x_f)$ and $g_ep_qg_f \leq \eta(x_e)$ by definition.
\end{proof}

In the rest of the proof, we fix the words $x_e,y_e,z_e,x_f,y_f,z_f \in A^*$  and the element $g' \in E(N)$ given by \autoref{lem:thedec}. Let $h = \omega(M) \times \omega(N)$. We let
\[
  \begin{array}{ll}
    y_q  =  y_ez_e u_q x_fy_f, & y_r  = y_fz_f (u_ru_eu_qu_f)^{h-1} u_rx_ey_e, \\
    y_t = y_fz_f u_t  x_ey_e, & y_s  =  y_ez_e u_s (u_fu_tu_eu_s)^{h-1} x_fy_f.
  \end{array}
\]
Let $\wh{x} = \alpha(y_x)$ for $x \in \{q,r,s,t,e,f\}$. Note that $\wh{e},\wh{f} \in E(M)$ by hypothesis on $y_e$ and $y_f$ in \autoref{lem:thedec}. To apply~\eqref{eq:knastgen}, we need a "\Cs-set". We now prove that  $\{\wh{q},\wh{r},\wh{s},\wh{t},\wh{e},\wh{f}\}$ is such a "\Cs-set".

\begin{lemma} \label{lem:itsacset}
  The set $\{\wh{q},\wh{r},\wh{s},\wh{t},\wh{e},\wh{f}\}$ is a "\Cs-set" for $\alpha$.
\end{lemma}

\begin{proof}
  By definition of $\eta$ in \autoref{lem:morbp}, we know that $\alpha(\eta\inv(g'))$ is a "\Cs-set" for $\alpha$. Hence, in view of \autoref{fct:setinc}, it suffices to prove that $\{\wh{q},\wh{r},\wh{s},\wh{t},\wh{e},\wh{f}\}$ is included in $\alpha(\eta\inv(g'))$. By definition, this boils down to proving that for $y \in \{y_q,y_r,y_s,y_t,y_e,y_f\}$, we have $\eta(y) = g'$. We already know that $\eta(y_e) = \eta(y_f) = g'$ from \autoref{lem:thedec}. We now prove that $\eta(y_q) = g'$ and $\eta(y_r) = g'$. The arguments for proving that $\eta(y_t) = g'$ and $\eta(y_s) = g'$ are symmetric and left to the reader. We use the following fact.

  \begin{fact} \label{fct:itsacset}
    Let $y \in A^*$ such that $g'\eta(y) = \eta(y)$, $\eta(y) \Hrel g'$ and $g' \leq \eta(y)$. Then, $\eta(y) = g'$.
  \end{fact}

  \begin{proof}
    Since $g' \in E(N)$, \autoref{lem:htogroup} and $\eta(y) \Hrel g'$ imply $(\eta(y))^\omega = g'$. Moreover, since $g' \leq \eta(y)$, we have $g' \leq (\eta(y))^{2\omega-1}$. Multiplying on the right by $\eta(y)$ yields $g'\eta(y) \leq (\eta(y))^{\omega} = g'$. Since $g'\eta(y) = \eta(y)$, we get $\eta(y) \leq g'$. Altogether, we obtain $g' = \eta(y)$, as desired.
  \end{proof}

  In view of    \autoref{fct:itsacset}, it now suffices to show that for $y \in \{y_q,y_r\}$, we have $g'\eta(y) = \eta(y)$, $\eta(y) \Hrel g'$ and $g' \leq \eta(y)$. That $g'\eta(y) = \eta(y)$ is immediate by definition of $y_q,y_r$ since $\eta(y_e)=\eta(y_f) = g' \in E(N)$. We have to prove the other two properties.

  We first show that $\eta(y_q) \Hrel g'$ and $g' \leq \eta(y_q)$. We know that $y_q =  y_ez_e u_q x_fy_f$ and \autoref{lem:thedec} yields $g_f \leq  \eta(x_f)$ and $g_fp_tg_e \leq \eta(z_e)$. We get $g'g_fp_tg_ep_qg_fg' \leq \eta(y_q)$. Thus, since $g_fp_tg_ep_qg_f = g_f$ by \autoref{fct:etaprop} and $g'g_fg' = g'$ by \autoref{lem:thedec}, we get $g' \leq \eta(y_q)$. Moreover, since $g' = \eta(y_e) = \eta(y_f)$, it is clear that $\eta(y_q) \Hord g'$. We now show that $g' \Jord \eta(y_q)$. This will imply $\eta(y_q) \Hrel g'$ by \autoref{lem:jlr}. By definition, $y_q = y_ez_e u_q x_fy_f$. Hence, \autoref{lem:thedec} yields:
  \[
    \eta(x_ey_qz_f)=\eta(x_e(y_ez_e u_q x_fy_f)z_f)=\eta(u_eu_qu_f) = g_ep_qg_f.
  \]
  Since $g_fp_tg_ep_qg_f =g_f$ by  \autoref{fct:etaprop}, we get $g_f \Jord \eta(y_q)$. Also, $g' \Jord g_f$ since $g'=g'g_f g'$. We get $g' \Jord \eta(y_q)$ as desired.

  We now prove that $\eta(y_r) \Hrel g'$ and $g' \leq \eta(y_r)$. We have $y_r = y_fz_f (u_ru_eu_qu_f)^{h-1} u_rx_ey_e$. \autoref{lem:thedec} yields $g_f \leq  \eta(z_f)$ and $g_ep_qg_f \leq \eta(x_e)$. Thus, $g'(g_fp_rg_ep_qg_f)^{h}g' \leq \eta(y_r)$. Since $h$ is a multiple of $\omega(N)$, this yields $g'g_fg' \leq \eta(y_r)$ by \autoref{fct:etaprop}. Thus, $g' \leq \eta(y_r)$ by \autoref{lem:thedec}. Also, the definition of $y_r$ and the fact that $g' = \eta(y_e) = \eta(y_f)$ yield $\eta(y_r) \Hord g'$. Thus, it suffices to show that $g' \Jord \eta(y_r)$. This implies $\eta(y_r) \Hrel g'$ by \autoref{lem:jlr}. By definition, $y_r = y_fz_f (u_ru_eu_qu_f)^{h-1} u_rx_ey_e$. Thus, \autoref{lem:thedec} yields:
  \[
    \eta(x_fy_rz_e)= g_f(g_fp_rg_ep_qg_f)^{h-1} p_rg_e.
  \]
  Moreover, $(g_fp_rg_ep_qg_f)^h = g_f$ by \autoref{fct:etaprop}. Thus,  $g_f\Jord\eta(y_r)$. Finally, since  $g'=g'g_fg'$, we also have $g' \Jord g_f$. We get $g' \Jord \eta(y_r)$, which completes the proof.
\end{proof}

We may now prove that $(eqfre)^\omega (esfte)^\omega = (eqfre)^\omega qft (esfte)^\omega$. By \autoref{lem:thedec}, we know that $\alpha(y_f),\alpha(y_e) \in E(M)$ and $\alpha(x_fy_fz_f) = \alpha(u_f) = f$. One can verify from these hypotheses and the definitions that:
\[
  \wh{e}\wh{q}\wh{f}\wh{r}\wh{e}  =  \alpha(y_ez_e)qf (reqf)^{h-1} r \alpha(x_ey_e)=  \alpha(y_ez_e) (qfre)^{h-1} qfr\alpha(x_ey_e).
\]
Symmetrically:
\[
  \wh{e}\wh{s}\wh{f}\wh{t}\wh{e} = \alpha(y_ez_e) s(ftes)^{h-1} ft\alpha(x_ey_e) = \alpha(y_ez_e) sft(esft)^{h-1}\alpha(x_ey_e).
\]
Since $\alpha(x_ey_ez_e) = e$ by \autoref{lem:thedec}, it follows that
\[
  \alpha(x_e) (\wh{e}\wh{q}\wh{f}\wh{r}\wh{e})^\omega (\wh{e}\wh{s}\wh{f}\wh{t}\wh{e})^\omega \alpha(z_e) =  (eqfre)^\omega (esfte)^\omega.
\]
Moreover, the definitions yield $\wh{q}\wh{f}\wh{t} = \alpha(y_ez_e)qft\alpha(x_ey_e)$. Hence, using again the equality  $\alpha(x_ey_ez_e) = e$ of \autoref{lem:thedec}, we get
\[
  \alpha(x_e) (\wh{e}\wh{q}\wh{f}\wh{r}\wh{e})^\omega \wh{q}\wh{f}\wh{t} (\wh{e}\wh{s}\wh{f}\wh{t}\wh{e})^\omega \alpha(z_e)  =  (eqfre)^\omega qft (esfte)^\omega.
\]
Since $\alpha$ satisfies~\eqref{eq:knastgen} and $\{\wh{q},\wh{r},\wh{s},\wh{t},\wh{e},\wh{f}\}$ is a "\Cs-set" for $\alpha$ by \autoref{lem:itsacset}, we obtain the following equality: $(\wh{e}\wh{q}\wh{f}\wh{r}\wh{e})^\omega (\wh{e}\wh{s}\wh{f}\wh{t}\wh{e})^\omega = (\wh{e}\wh{q}\wh{f}\wh{r}\wh{e})^\omega \wh{q}\wh{f}\wh{t} (\wh{e}\wh{s}\wh{f}\wh{t}\wh{e})^\omega$. In view of the above, we obtain that $(eqfre)^\omega (esfte)^\omega = (eqfre)^\omega qft (esfte)^\omega$, which completes the proof of \autoref{prop:simpeq}.

\subsection{Classes that are not of the form \bpol\bDs}

The proof that \eqref{eq:genswap} implies \eqref{eq:knastgen} is valid for every "\vari"~\Cs. Therefore, for any arbitrary "\vari"~\Cs, Equations~\eqref{eq:bpolcapol} and~\eqref{eq:knastgen} are necessary for a morphism to be a "\bpol\Cs-morphism". It is natural to ask whether they remain sufficient even in the case where \Cs is not itself of the form \bpol\Ds. This is not the case.

A counterexample is provided by $\Cs=\md$. When \Cs is a "\vari" \Gs of group languages, \eqref{eq:bpolcapol} and~\eqref{eq:knastgen} can be reformulated using the notion of \intro{\Gs-kernel} of a morphism $\alpha:A^*\to M$: it is the set $N_\alpha$ of all $s\in M$ such that $(1_M,s)$ is a "\Gs-pair" for~$\alpha$. The "\Gs-kernel" of $\alpha$ is a submonoid of $M$: since $(1_M,1_M)$ is a "\Gs-pair", $1_M\in N_\alpha$. By \autoref{cor:pairmult}, $N_\alpha$ is stable under multiplication. The following lemma used for $\Gs=\md$ will simplify the verification of our counterexample.

\begin{lemma}\label{lem:bp-kernel}
  Let \Gs be a group "\vari" and $\alpha:A^*\to M$ be a surjective morphism. Then, the following conditions are equivalent:
  \begin{enumerate}[ref=\arabic*]
    \item \label{item:bpcknast} $\alpha$ satisfies~\eqref{eq:bpolcapol} and~\eqref{eq:knastgen}.

    \item \label{item:bpolgknast} $\alpha$ satisfies~\eqref{eq:knastgen}.

    \item\label{item:kerjtriv} The "\Gs-kernel" $N_\alpha$ of $\alpha$ is \Jrel-trivial.
  \end{enumerate}
\end{lemma}

Before proving \autoref{lem:bp-kernel}, let us explain how it helps for verifying that satisfying~\eqref{eq:bpolcapol} and~\eqref{eq:knastgen} for $\Cs=\md$ does not imply being a "\bpol\md-morphism". Using this lemma, this verification amounts to exhibiting a morphism $\alpha$ that is not a \bpol\md-morphism and whose \md-kernel is \Jrel-trivial. The \md-kernel of $\alpha$ coincides with its \emph{stable monoid}~\cite{bookstraub}, defined as $\{\alpha(\veps)\}\cup\alpha(A^d)$, where $d\geq 1$ is such that $\alpha(A^d)=\alpha(A^{2d})$ (it exists, as $2^M$ is finite).

Computing the \md-kernel of the syntactic morphism $\alpha$ of the language $L=(bb)^* (c+ba)c^*$ of \autoref{ex:notbpolmod} is easy: $\alpha(A^2)=\{a^2,ba,a,b^2,c\}=\alpha(A^4)$. Hence, the \md-kernel of $\alpha$ is $\{1,a^2,ba,a,b^2,c\}$. In the syntactic monoid of $L$, the only nontrivial \Jrel-classes are $\{b,b^2\}$ and the \Lrel-class $\{a,ba\}$ (since $a=b\cdot ba$). In the \md-kernel $\alpha(A^2)$ however, $a$ and $ba$ are not \Lrel-equivalent anymore, since for all $s\in \alpha(A^2)$, we have $s\cdot ba\neq a$. Hence, the \md-kernel of $\alpha$ is \Jrel-trivial. Thus, by \autoref{lem:bp-kernel}, $\alpha$ satisfies \eqref{eq:bpolcapol} and~\eqref{eq:knastgen}. However, \autoref{ex:notbpolmod} shows that it is not a "\bpol\md-morphism", so that \autoref{thm:carbbpol} fails for $\Cs=\md$.

In fact, we can reach the same conclusion without using the stable monoid. Indeed, the preimage of the element $b$ of the syntactic monoid of  is $b(bb)^*\subseteq A(AA)^*$, and the language $A(AA)^*$ belongs to~\md and does not intersect $\alpha\inv(1_M)=\{\veps\}$. Therefore, $(1_M,b)$ is not a \md-pair, hence $b$ does not belong to the \md-kernel of~$\alpha$. Thus, the \md-kernel is a submonoid of $\{1_M,a^2,ba,a,b^2,c\}$, and we can then argue as above.

\begin{remark}
  \autoref{thm:carbbpol} does hold for some classes \Cs that are \emph{not} of the form \bpol{\Ds}. For example, this is the case when $\Cs = "\at"$, as shown in \autoref{thm:bpolat}. It also holds for $\Cs = \stzer$ by Simon's theorem~\cite{simonthm} (since the \stzer-kernel of $\alpha:A^*\to M$ is clearly $M$ itself) and also for $\Cs = \grp$, the class of all group languages (this follows indirectly from~\cite[Theorem~3.12]{hmpr}).
\end{remark}

\begin{proof}[Proof of \autoref{lem:bp-kernel}]
  The implication $ \ref{item:bpcknast}\Rightarrow \ref{item:bpolgknast}$ is trivial. We show that $\ref{item:bpolgknast}\Rightarrow \ref{item:kerjtriv}$ and $\ref{item:kerjtriv}\Rightarrow \ref{item:bpcknast}$. Let $\eta:A^*\to G$ be a "\Gs-morphism" given by Lemma~\ref{lem:setmor} such that the "$\eta$-sets" are exactly the "\Gs-sets". By~\cite[Lemma~9]{pzcsr22}, $G$ is a group.

  For $\ref{item:bpolgknast}\Rightarrow \ref{item:kerjtriv}$, let $s\in N_\alpha$. Since $\eta$ is a "\Gs-morphism", Lemma~\ref{lem:pairmor} gives $u,v\in A^*$ with $\eta(u)=\eta(v)$, $\alpha(u)=1_M$ and $\alpha(v)=s$, so that $\eta(u^{\omega(G)-1}v)=1_G$ and $\alpha(u^{\omega(G)-1}v)=s$. Thus, $N_\alpha\subseteq \alpha(\eta\inv(1_{G}))$, hence $N_\alpha$ is a "\Gs-set" by choice of~$\eta$. Assume now that $\alpha$ satisfies ~\eqref{eq:knastgen}. Let $q,r,s,t\in N_\alpha$. Thus, $\{q,r,s,t,1_M\}\subseteq N_\alpha$ is a "\Gs-set". Now, \eqref{eq:knastgen} with $e=f=1$ and either $s=t=1_M$ or $q=r=1_M$ gives $(qr)^\omega=(qr)^\omega q$ and $(st)^\omega=t(st)^\omega$, the equations characterizing \Jrel-triviality~\cite{simonthm}.

  We turn to $\ref{item:kerjtriv}\Rightarrow \ref{item:bpcknast}$. Assume that $N_\alpha$ is \Jrel-trivial. We show~\eqref{eq:knastgen} and \eqref{eq:bpolcapol}, starting with~\eqref{eq:knastgen}. Let $\{q,r,s,t,e,f\}$ be a "\Gs-set". We have to show that $ (eqfre)^\omega (esfte)^\omega = (eqfre)^\omega qft (esfte)^\omega$. By Lemma~\ref{lem:setmor}, since $\eta$ is a "\Gs-morphism", there exist $g\in G$ and, for $p\in\{q,r,s,t,e,f\}$, a word $u_p$ such that $\eta(u_p)=g$ and $\alpha(u_p)=p$. Let $k=3\omega(G)$ (so that $k-2\geq 1)$ and $v_q=u_e^{k-2}u_qu_f$. Then, $\eta(v_q)=g^k=1_G=\eta(\veps)$. By choice of $\eta$, this yields the "\Gs-set" $\{\alpha(\veps),\alpha(v_q)\}=\{1_M,eqf\}$, hence the "\Gs-pair" $(1_M,eqf)$. Therefore, $eqf\in N_\alpha$. In the same way, $fre\in N_\alpha$. Since $N_\alpha$ is \Jrel-trivial, we obtain $(eqfre)^\omega=((eqf)(fre))^\omega=((eqf)(fre))^\omega eqf$. Since $e,f$ are idempotent, this simplifies to $(eqfre)^\omega=(eqfre)^\omega qf$. Symmetrically, $(esfte)^\omega = ft (esfte)^\omega$. Multiplying these two equalities gives the desired one, $(eqfre)^\omega (esfte)^\omega = (eqfre)^\omega qft (esfte)^\omega$.

  To complete the proof that $\ref{item:kerjtriv}\Rightarrow \ref{item:bpcknast}$, it remains to show \eqref{eq:bpolcapol} assuming that $N_\alpha$ is \Jrel-trivial. Let $e,s,t\in M$ such that $e$ is idempotent and $(e,s)$ is a "\Gs-pair".
 Since $\eta$ is a "\Gs-morphism", we obtain an element $g\in G$ and words $u_p$ for $p\in \{e,s\}$ such that $\eta(u_p)=g$ and $\alpha(u_p)=p$. Let $u_t\in A^*$ such that $\alpha(u_t)=t$, $\ell=3\omega(M)\omega(G)$ (so that $\ell-2\geq 1$), $v_e=u_e^\ell$ and $v_{ese}=u_e^{\ell-2}u_su_e$.
  We have $\eta(v_e)=1_G=\eta(v_{ese})$. In particular, by choice of $\eta$, $\alpha(v_{ese})=ese$ belongs to $N_\alpha$.
  We also compute $\eta(u_t(v_{ese}u_tv_e)^{\ell-1})=\eta(u_t^{\ell})=1_G$, which implies that $\alpha(u_t(v_{ese}u_tv_e)^{\ell-1})\in N_\alpha$, that is, $t(esete)^{\ell-1}\in N_\alpha$. Since $N_\alpha$ is \Jrel-trivial, we obtain:
  \[
    (esete)^\omega=(ese\cdot t(esete)^{\ell-1})^\omega=t(esete)^{\ell-1}\cdot (ese\cdot t(esete)^{\ell-1})^\omega=t(esete)^{\ell-1}\cdot(esete)^\omega.
  \]
  Multiplying this equality on the left by $(esete)^\omega$ and on the right by $esete$, yields~\eqref{eq:bpolcapol}.
\end{proof}

\section{Conclusion}
\label{sec:conc}
We have studied the \bpolo\ operator used in the construction of concatenation hierarchies. We have proved a generic characterization of the class \bpol\Cs. It depends on an \emph{ad hoc} property of~\Cs, namely the computability of "\Cs-swaps". {The notion of "\Cs-swaps" is tailored to our framework, but its computability is connected to similar properties that have already been considered. They are expressed as decision problems for equation systems in a monoid with regular constraints, modulo a class of languages. Inspired by Ash's work~\cite{Ash91}, Almeida formulated the question for specific systems, leading to the notion of hyperdecidability~\cite{Almeida1999Hyperdecidable}. It was later generalized, see~\cite{almeidacosta-handbook} for a survey.} It is not known whether "\Cs-swaps" can be computed in general. Hence, this characterization does not yield a general decidability result.

However, it still yields corollaries for all prominent concatenation hierarchies appearing in the literature. First, we have shown that if \Gs is a group "\vari"\ with decidable separation, then level one in the hierarchies with bases \Gs and $\Gs^+$ has decidable membership. Moreover, we have obtained a new effective characterization of level two in the Straubing--Thérien hierarchy, thereby reproving the decidability of membership for this~level.

Finally, when \Cs is itself of the form \bpol{\Ds}, our characterization simplifies and reduces \bpol\Cs-membership to \Cs-covering. Since covering is known to be decidable at level one of the group, modulo and alphabetic modulo hierarchies~\cite{pzconcagroup,PlaceZ22}, and at level two of the Straubing–Thérien and dot-depth hierarchies~\cite{pzbpolcj}, we obtain decidable membership at level two of the former and at level three of the latter. Our techniques do not directly yield decidability of membership at level four. However, decidability of covering at level three would \mbox{immediately imply it}.

\raggedbottom
\bibliographystyle{alphaurl-author}

\end{document}